%% file: main.tex
\newif\ifreading
\readingtrue
\ifreading
  \documentclass{JFM-FLM_Au}
\else
  \documentclass[lineno]{JFM-FLM_Au}
\fi
\usepackage{etoolbox}
\renewcommand{\email}[1]{\href{mailto:#1}{#1}}
\ifreading
  \input{reading}
  \ifdefined\ReviewLines
    \usepackage{lineno}
    
    \AtBeginDocument{\linenumbers}
  \fi
\fi
\hypersetup{hidelinks,bookmarksnumbered=true,pdfauthor={Andrei A. Osiptsov and Alexander N. Osiptsov},
 pdftitle={The drag on a circular disk at small Reynolds numbers. Part 1. Broadside motion}}
\lefttitle{A. A. Osiptsov and A. N. Osiptsov}
\righttitle{The drag on a circular disk. Part 1. Broadside motion}
\renewcommand{\titlefont}{\fontseries{b}\fontsize{16bp}{19bp}\selectfont}
\title{The drag on a circular disk at small Reynolds numbers.\\Part 1. Broadside motion}
\author{Andrei A. Osiptsov\aff{1} and Alexander N. Osiptsov\aff{2}}
\affiliation{\aff{1}Multiphase Systems Lab, Petroleum Center, Skolkovo Institute of Science and Technology, Moscow,~Russia
\aff{2}Institute of Mechanics, Lomonosov Moscow State University, Moscow, Russia}

\corresau{Andrei A. Osiptsov, \email{a.osiptsov@skoltech.ru}}

\newcommand{\vc}[1]{\boldsymbol{#1}}
\newcommand{\vlin}{\vc v}
\newcommand{\vnl}{\vc v_{\rm nl}}
\newcommand{\prj}{\mathcal T_{\rm S}}
\newcommand{\Ldr}{\mathcal L}
\newcommand{\vz}{\vc z}
\newcommand{\ve}{\vc e}
\newcommand{\er}{\ve_r}
\newcommand{\et}{\ve_\theta}
\newcommand{\ep}{\ve_\varphi}
\newcommand{\xx}{\vc x}
\newcommand{\qq}{\vc q}
\newcommand{\uu}{\vc u}
\newcommand{\ww}{\vc w}
\newcommand{\om}{\vc\omega}
\newcommand{\SSS}{\vc S}
\newcommand{\OR}{\vc O_R}
\newcommand{\AR}{\vc A_R}
\newcommand{\WR}{\vc A_{R,\mathrm{o}}}
\newcommand{\gos}{\vc g_R^{\mathrm{Os}}}
\newcommand{\godd}{\vc g_{1,\mathrm{o}}}
\newcommand{\grest}{\vc g_{2,R}^{\mathrm{Os}}}
\newcommand{\qout}{\vc q_R^{\mathrm{out}}}
\newcommand{\Bilin}{\mathcal B}
\newcommand{\Aone}{\mathcal A^{[1]}}
\newcommand{\nsl}{\mathrm{NS}}
\newcommand{\BR}{\vc B_R}
\newcommand{\VV}{\vc V}
\newcommand{\ZZ}{\vc Z}
\newcommand{\MR}{\mathcal L_R}
\newcommand{\NN}{\mathcal N}
\newcommand{\HH}{\mathcal H}
\newcommand{\KK}{\mathcal K}
\newcommand{\LL}{\mathcal L_{\rm ax}}
\newcommand{\RR}{\mathbb R}
\newcommand{\dd}{\,\mathrm d}
\newcommand{\ii}{\mathrm i}
\newcommand{\ee}{\mathrm e}
\newcommand{\vol}{\dd V}
\newcommand{\Div}{\operatorname{div}}
\newcommand{\curl}{\operatorname{curl}}
\newcommand{\FP}{\operatorname{FP}}
\newcommand{\Red}{\mathit{Re}_d}
\newcommand{\sph}{\mathrm{sph}}
\newcommand{\oddpart}{\mathrm{o}}
\newcommand{\ang}{\mathrm d\Omega}
\newcommand{\eql}[1]{(\ref{#1})}
\newcommand{\sect}[1]{\S\,\ref{#1}}
\begin{document}
\maketitle

\begin{abstract}
We determine the drag $D$ on an infinitely thin circular disk of radius $a$
moving normally to its plane at speed $U$ through a viscous incompressible
Newtonian fluid of dynamic viscosity $\mu$ and kinematic viscosity $\nu$.
Let $F=F_\perp=D/(16\mu Ua)$ be the drag in units of the Stokes drag.
As the Reynolds number $R=Ua/\nu$ tends to zero, we obtain
\[
 F=1+\lambda R+(c_{2L}\ln R+c_2)R^2+(c_{3L}\ln R+c_3)R^3+o(R^3),
\]
where $h=2/\pi$, $\lambda=h/2$, $c_{2L}=2h^2/5$ and $c_{3L}=4h^3/5$.
We find
\[
 \begin{aligned}
 c_2={}&\frac{19}{36}
 +\frac{1}{\pi^2}\left(\frac{8}{5}\gamma_E-\frac{13829}{1350}
 -\frac{286}{45}\ln 2-4\ln^2 2\right)
 +\frac{1}{\pi^4}\left(48+56\zeta(3)\right),\\[3pt]
 c_3={}&\frac{35}{18\pi}
 +\frac{1}{\pi^3}\left(\frac{32}{5}\gamma_E-\frac{72398}{1575}
 -\frac{1264}{45}\ln2-16\ln^2 2+\frac{1024}{27}\Gamma\right)\\
 &+\frac{1}{\pi^5}\left(192+224\zeta(3)\right).
 \end{aligned}
\]
Here $\gamma_E$ denotes Euler's constant and $\zeta$ the Riemann zeta function. The constant
$\Gamma=0.000428826253743633\ldots$ is the convergent radial integral
that enters the drag on a sphere at third order.
The excess dissipation determines $c_2$. To find $c_3$ we compare the disk
with a sphere of equal Stokes resistance. The work due to mutual convection
of the first two Oseen disturbances is common to the two bodies.
Two Stokes flows determine the remaining dependence on shape, one uniform
at infinity and the other a pure straining motion. At equal speeds the disk
experiences the greater drag and the difference first appears at order $U^3$.
Under equal forces the speed ratio $U_{\sph}/U_{\rm d}$ contains no
logarithm through third order. It is also the factor by which the sphere
radius must be increased to give the same drag at the speed of the disk.
The fractional increase begins with a positive term in $R^2$ followed by
a negative term in $R^3$. Numerical solutions of the Navier--Stokes equations
indicate that the third-order expansion is more accurate than all preceding
partial sums for $0<R<R^*\simeq0.3037$. At $R^*$ the absolute errors of
the third and sixth partial sums first become equal.
\end{abstract}

\section{Introduction}
\label{sec:intro}

We consider steady flow of a viscous incompressible Newtonian fluid
past an infinitely thin rigid circular disk of radius $a$. The fluid
is unbounded, the flow at infinity is uniform and normal to the disk,
and there is no slip on either face. Let $U$ be the speed of the
undisturbed flow, $\mu$ the viscosity and $\nu$ the kinematic viscosity.
For broadside motion we omit the orientation subscript $\perp$ from the
drag $D$, the normalised drag $F$ and the coefficients in its expansion.
In units of the Stokes drag $16\mu Ua$ we have
\begin{equation}
 F=\frac{D}{16\mu Ua}
 =1+\frac R\pi+c_{2L}R^2\ln R+c_2R^2+c_{3L}R^3\ln R+c_3R^3+o(R^3),
 \label{eq:drag}
\end{equation}
where $R=Ua/\nu$. With $h=2/\pi$ the coefficient of $R$ is
$\lambda=h/2$ and $c_{2L}=2h^2/5$, $c_{3L}=4h^3/5$.
In the limit in which an oblate spheroid becomes
a disk, \citet[p.~314, equation (7.3)]{B61} obtained the first three
terms of \eql{eq:drag}, with $c_{2L}=8/(5\pi^2)$. The value
$c_{3L}=32/(5\pi^3)$ follows from the general expression of
\citet*[equation (37)]{RSB08}. We derive it independently for a disk
with a sharp edge in \sect{sec:log3}.

For the two remaining coefficients in \eql{eq:drag} we find in the
present work
\begin{equation}
 c_2=\frac{19}{36}
 +\frac{1}{\pi^2}\left(\frac{8}{5}\gamma_E-\frac{13829}{1350}
 -\frac{286}{45}\ln 2-4\ln^2 2\right)
 +\frac{1}{\pi^4}\left(48+56\zeta(3)\right),
 \label{eq:c2}
\end{equation}
and
\begin{equation}
 \begin{aligned}
 c_3={}&\frac{35}{18\pi}
 +\frac{1}{\pi^3}\left(\frac{32}{5}\gamma_E-\frac{72398}{1575}
 -\frac{1264}{45}\ln2-16\ln^2 2+\frac{1024}{27}\Gamma\right)\\
 &+\frac{1}{\pi^5}\left(192+224\zeta(3)\right).
 \end{aligned}
 \label{eq:c3}
\end{equation}
In these expressions $\gamma_E$ denotes Euler's constant and $\zeta$
the Riemann zeta function. The constant
$\Gamma$ was evaluated in terms of classical
polylogarithms by \citet[equations (33)--(35) and appendix A]{O26}
in the corresponding calculation for a sphere. We first determine
the difference of the drags for equal Stokes resistance. The
spherical coefficient of third order is required only to recover
\eql{eq:c3} from this difference.

For a plane lamina moving normally to its plane in Stokes flow,
\citet[equations (5) and (6)]{R49} related the pressure difference
across the lamina to the surface charge on a conductor of the same
shape. The drag is $8\pi\mu U C_{\rm cap}$, where the capacity $C_{\rm cap}$ is $2a/\pi$
for a circular disk. The sphere of equal Stokes resistance therefore
has radius $b_0=4C_{\rm cap}/3=\kappa a$, where $\kappa=8/(3\pi)$
\citep[pp.~222--224]{HB83}. Although the flows near the two bodies
are quite different, the leading terms in the disturbances at large
distances are the same.

For a sphere, \citet{PP57} employed the method of matched asymptotic
expansions, matching a Stokes expansion near the body to an Oseen
expansion at large distances. \citet{CB69} carried the
calculation of the drag through the logarithmic term of third order,
and \citet{O26} determined the accompanying cubic term.
For the disk the linear Oseen equations give the correction $R/\pi$
\citep[equation (43)]{A55}. The subsequent terms obtained from these
equations by \citet{H59} are powers of $R$. Convection by the
disturbance first affects the drag at order $R^2\ln R$. By matching the
Stokes and Oseen expansions, \citet{B61} determined the drag up
to and including this term.

For a body of arbitrary shape in translation, \citet[\S\,10]{BC63}
expressed the coefficient of $R^2\ln R$ in terms of the Stokes
resistance tensor. \citet{C65} included rotation and determined
the corresponding couple. The analysis simplifies for a body
with a centre of symmetry \citep{C90}. \citet[p.~1507, following
equation (3.42)]{N75} gave the principal Stokes resistances to be
used for a disk in his equation (3.39). For motion along the normal
this gives the result of \citet{B61}, with a remainder of order $R^2$.
The reason for the indeterminacy at this order is worth noting.
A multiple of the leading Stokes velocity can be added to the
second-order inner solution without altering the no-slip condition
or the coefficient of $\ln r$ at large distances $r$ from the centre.
Matching the constant terms fixes the multiple.

The same difficulty arises in comparing the drags on different bodies.
\citet[equations (234), (240) and (241)]{HB66} described a correlation
in which the drag divided by its Stokes value is plotted against a
Reynolds number based on the Stokes drag. For the disk and its
equivalent sphere this number is $Ub_0/\nu=\kappa R$.
Since $3\kappa/8=1/\pi$ and $9\kappa^2/40=8/(5\pi^2)$, the first
three terms agree to within $O(R^2)$. As \citet[equation (10.21)]{BC63}
pointed out, the two terms of second order may be combined, here as
$c_{2L}R^2\ln(k_2 R)$ with $\ln k_2=c_2/c_{2L}$. The distinction between
$\ln(\kappa R)$ and $\ln R$ first matters in the coefficient of $R^2$.
It is this coefficient that is needed to decide whether the two
drag curves separate at second order.

The drag on a disk can be calculated from the pressure difference
between its faces (\citealt{NA93}, equation (4.18)), or from the
rate of dissipation of energy, as in the numerical calculation of
\citet{M66}. The latter course has a particular advantage here.
In their investigation of separation at the edge, \citet{MK83}
found the first correction to the velocity near the disk. The part
of this correction which is odd under reflection in the origin
makes no contribution to the term of order $R$ in the drag. Its
vorticity suffices to determine the dependence of $c_2$ on shape.

\citet{PHD96} measured the drag on a thin disk settling along the
axis of a tube. On extrapolating to infinite tube diameter they
reported agreement with the expansion of \citet{B61} for $\Red<1$,
where $\Red=2R$ is based on the diameter. Their measurements do
not resolve the constant of second order. In their study of the
effect of reversing the direction of motion of a body of revolution,
\citet{RSB08} expressed this constant in terms of coefficients in
the expansion of the stream function at large distances. They did
not evaluate the required combination for the disk. Their expression
gives the term in $R^3\ln R$ of \eql{eq:drag} but leaves a remainder
of order $R^3$. We have found no previous determination of either
$c_2$ or $c_3$ for a circular disk normal to the flow.

Our objective is to determine $c_2$ and $c_3$ in \eql{eq:drag} from
the steady Navier--Stokes equations, imposing no slip on both faces
of the disk and retaining the sharp edge. We seek the
first two terms in the difference between the drags on the disk
and on the sphere of radius $b_0$ at the same speed $U$. We also
ask how the radius of the sphere must vary with $U$ for the drags
to remain equal, and how the speeds of the two bodies of fixed radii
differ when the same force is applied to each.

In Part~2 we consider a disk moving in its own plane. We compare the two
orientations at the same speed, first at equal Stokes resistance and then
at equal radii.

\section{The drag in terms of the excess dissipation}
\label{sec:work}
Take the origin at the centre of the disk and the $x$-axis in the
direction $\ve$ of the undisturbed flow. With $a$, $U$ and $\mu U/a$
as units of length, velocity and pressure, write $\uu=\ve+\ww$.
The disturbance velocity $\ww$ satisfies the Navier--Stokes equations
\begin{equation}
 \nabla^2\ww-\nabla p=R\{\partial_x\ww+(\ww\bcdot\nabla)\ww\},
 \qquad \nabla\bcdot\ww=0,
 \label{eq:NS}
\end{equation}
with $\ww=-\ve$ on the disk and $\ww\to0$ at infinity. The subscript $0$
denotes the corresponding quantity in Stokes flow. For two solenoidal
velocity fields vanishing at infinity we write
\begin{equation}
 (\vc f,\vc g)=\int_{\RR^3}\partial_j f_i\,\partial_j g_i\vol
 =\int_{\RR^3}\om_f\bcdot\om_g\vol,\qquad
 \om_f=\curl\vc f,\qquad \|\vc f\|^2=(\vc f,\vc f).
 \label{eq:norm}
\end{equation}
The summation convention is used for repeated Cartesian indices.
The equality holds for fields of
finite dissipation continued across the disk with the same velocity on its
two sides. By the load we shall mean the distribution of force
exerted by the body on the fluid, including the contributions from both faces.

Multiplication of \eql{eq:NS} by $\ww$ and integration over the fluid
give $16F=\|\ww\|^2$. The inertial terms make no contribution to
this integral, and $\ww=-\ve$ on both faces of the disk. Thus the drag
is given by the integral of the square of the vorticity.
\citet{M66} used this integral to calculate the drag on a disk from
numerical solutions of the Navier--Stokes equations.

For our purpose it is advantageous to subtract the rate of dissipation
in Stokes flow. On multiplying the Stokes equations by $\ww-\ww_0$,
which vanishes on the disk, we obtain $(\ww_0,\ww-\ww_0)=0$.
Hence, since $\|\ww_0\|^2=16$,
\begin{equation}
 16(F-1)=\|\ww-\ww_0\|^2
        =\int_{\RR^3}|\om-\om_0|^2\vol,\qquad \om=\curl\uu .
 \label{eq:square}
\end{equation}
This is the identity underlying the minimum dissipation theorem
(\citealt{Bat67}, \S\,4.8). It is the magnitude of the excess over the
minimum which is of interest here.
Thus \eql{eq:square} expresses the change in drag entirely in terms of the change in vorticity.

\begin{figure}
 \centering
 \includegraphics[width=\linewidth]{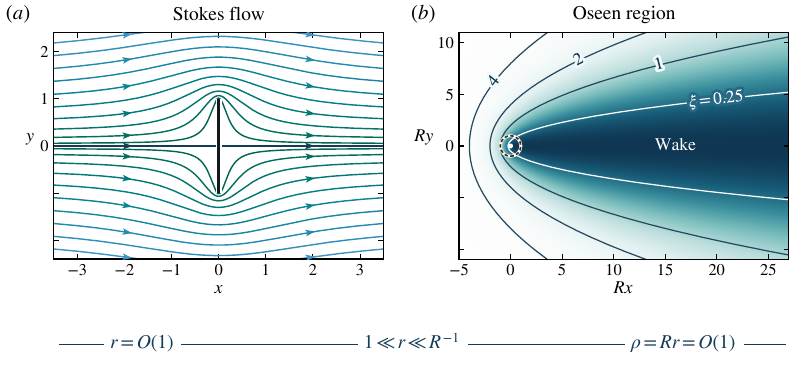}
 \caption{(\textit{a}) Streamlines of the Stokes flow in a meridian
 plane, from \eql{eq:base}. The disk is shown edge on. The distance
 $y$ from the axis and the distance $x$ along it are in units of the
 disk radius. (\textit{b}) The Oseen region. The shading shows
 $X=\exp(-\xi)$ in \eql{eq:point}. The curves are labelled by
 $\xi=R(r-x)/2$ and the dashed circle is $\rho=Rr=1$.
 Far downstream the wake occupies the region $\xi=O(1)$.
 The two expansions have the same leading disturbance in
 $1\ll r\ll R^{-1}$.
 Drawn with AI-assisted plotting code.}
 \label{fig:regions}
\end{figure}

At any fixed distance from the disk the change in velocity is of order $R$.
Were it permissible to substitute the first approximation to this change in
\eql{eq:square} and integrate over the whole fluid, the first correction to
$F$ would thus be of order $R^2$. To see what is amiss, consider a spherical
shell of radius $r=|\xx|$ and thickness $\dd r$ with $1\ll r\ll R^{-1}$.
The change in vorticity is of order $R/r$, as will appear presently.
The contribution of the shell is consequently of order $R^2\dd r$.
An interval of radii of order $R^{-1}$ can in this way account for a term
of order $R$ in the drag. The product of this change in vorticity
and the next term, of order $R/r^2$, gives equal contributions from
successive intervals of equal length in $\ln r$.

\subsection{The first-order drag from the Oseenlet}
\label{sec:point}
The part of the disturbance which accounts for the term of order $R$
in the drag can be separated off at once. Put $d_0=16$ and
$h=d_0/(8\pi)=2/\pi$. Let $\SSS$ and $\OR$ be respectively the
Stokeslet and the Oseenlet due to a point force $-d_0\ve$ exerted on the fluid at the origin. With $\eta=\cos\theta=x/r$,
$n=\sin\theta$, $\rho=Rr$, $\xi=\rho(1-\eta)/2$ and $X=\exp(-\xi)$ we have
\begin{equation}
 \begin{aligned}
 \SSS&=\frac{h}{r}(-2\eta\er+n\et),\qquad
 \OR=Rh(u\er+nv\et),\\
 u&=\frac{2(1-X)}{\rho^2}-\frac{(1+\eta)X}{\rho},\qquad
 v=\frac{X}{\rho}.
 \end{aligned}
 \label{eq:point}
\end{equation}
Here $\theta$ is measured from the downstream axis. The Oseenlet
gives the first disturbance in the Oseen expansion (\citealt{MK83},
equation (4.2)). In the overlap domain $1\ll r\ll R^{-1}$
(figure~\ref{fig:regions}), the leading term of $\ww_0$ for large $r$
and that of $\OR$ for small $\rho$ are both $\SSS$. Far downstream
$X$ is appreciable only within an angle of order $\rho^{-1/2}$ of the
axis. Outside this wake it is the term $2/\rho^2$ in $u$ that persists.
Put
\begin{equation}
 \frac{\ww-\ww_0}{R}=\AR+\BR,\qquad \AR=\frac{\OR-\SSS}{R}.
 \label{eq:split}
\end{equation}
Although the Stokeslet and the Oseenlet each have infinite dissipation
at the origin, their difference has finite dissipation for $R>0$.

Denote a Fourier transform with kernel $\exp(-\ii\qq\bcdot\xx)$ by a
circumflex, write $q=|\qq|$, $c=q_x/q$, and let $\Pi$ project perpendicular
to $\qq$. Then $\widehat{\SSS}=-d_0\Pi\ve/q^2$ and $\OR=\MR\SSS$, where
$\MR$ has multiplier $q^2/(q^2+\ii Rq_x)$. By Parseval's relation,
\begin{equation}
 \|\AR\|^2=\frac{d_0^2}{(2\pi)^3}\int_{S^2}(1-c^2)c^2
 \left(\int_0^\infty\frac{\dd q}{q^2+R^2c^2}\right)\ang
 =\frac{d_0h}{2R}.
 \label{eq:nA}
\end{equation}
The contribution of this square to $F$ is therefore just $R/\pi$.
Combining \eql{eq:square}, \eql{eq:split} and \eql{eq:nA} gives the exact relation
\[
 F=1+\frac R\pi+\frac{R^2}{16}
 \{2(\AR,\BR)+\|\BR\|^2\}.
\]
It remains to determine the behaviour of the two terms in braces as $R\to0$.

\subsection{A work integral for the higher-order terms}
Let $\vc g_R$ be the Stokes velocity due to the actual distribution of
force exerted by the disk on the fluid, so that $\vc g_0=\ww_0$.
In defining $\vc g_R$ we keep the force distribution at the given
speed and suppress inertia in the fluid. The velocity so obtained
need not satisfy the no-slip condition. The projection $\Pi$ eliminates
the pressure, and $\MR$ accounts for convection by the uniform stream.
Writing the quadratic term in the form $\Div(\ww\ww)$, we have from \eql{eq:NS}
\begin{equation}
 \ww=\MR\{\vc g_R-R\NN(\ww)\},\qquad
 \NN(\ww)=(-\nabla^2)^{-1}\Pi\Div(\ww\ww).
 \label{eq:res}
\end{equation}
Subtract $\OR=\MR\SSS$ and then remove the Stokes difference
$\ww_0-\SSS$. Using
$\MR-I=-R\MR(-\nabla^2)^{-1}\partial_x$ on this difference gives
\begin{equation}
 \BR=\MR\{\vc b_R-\NN(\ww)\},\qquad
 \vc b_R=\frac{\vc g_R-\ww_0}{R}
       -(-\nabla^2)^{-1}\partial_x(\ww_0-\SSS).
 \label{eq:B}
\end{equation}
On the steady branch issuing from Stokes flow, $\vc b_R\to\vc b$ and
$\BR\to\vc B=\vc b+\ZZ$ in the norm \eql{eq:norm}, where
$\ZZ=-\NN(\ww_0)$. The justification of these limits is given in
appendix~\ref{app:limits}.

In particular $\|\BR\|^2\to\|\vc B\|^2$. In the mixed term, however,
the bound
\[
 |(\AR,\BR-\vc B)|\leqslant(d_0h/2R)^{1/2}\|\BR-\vc B\|
\]
does not by itself imply convergence to zero. Transfer $\MR$ to the
first factor instead. For $m_R=q^2/(q^2+\ii Rq_x)$ we have
$\overline m_R(m_R-1)=(m_R-\overline m_R)/2$.
Since $\SSS$ is even, this identity gives
\begin{equation}
 \MR^*\AR=\WR=\frac{\OR-\vc O_{-R}}{2R},\qquad
 \vc O_{-R}(\xx)=\OR(-\xx),
 \label{eq:W}
\end{equation}
the components being Cartesian. The subscripts $\mathrm{o}$ and
$\mathrm{e}$ denote the odd and even parts under $\xx\mapsto-\xx$. The adjoint operator thus corresponds
to reversal of the uniform flow. In calculating the drag on a sphere,
\citet[\S\S\,4.2--4.3]{O26} used the reflected fundamental solution
to find the uniform flow required for matching without calculating the
third Oseen disturbance throughout the fluid. Here we require the
contribution of the quadratic term in \eql{eq:NS} to \eql{eq:square}.
The test velocity for the work of the quadratic force is therefore
the odd part of the change due to the point force. In the scalar
product the Laplacian cancels its inverse and $\Pi$ acts as the
identity on the test field. Hence
\[
 -(\WR,\NN(\ww))=-\int \WR\bcdot\Div(\ww\ww)\vol
 =\int\partial_j(A_{R,\mathrm{o}})_i\,w_iw_j\vol .
\]
The traces of $\ww$ agree on the two faces. The boundary terms there
cancel, and the flux at infinity vanishes by decay. It follows that
\begin{equation}
 \frac{d_0(F-1-hR/2)}{R^2}=\|\BR\|^2+2(\WR,\vc b_R)+2I_R,
 \qquad I_R=\int_{\RR^3}\partial_j(A_{R,\mathrm{o}})_i\,w_iw_j\vol .
 \label{eq:work}
\end{equation}
The right-hand side has the form $d_0c_{2L}\ln R+d_0c_2+o(1)$.
We shall obtain the logarithmic term and then the limit after its
subtraction. The work integral supplies the required contribution of
the second Oseen disturbance without our having to find the whole field.

\section{The outer contribution to the drag at second order}
\label{sec:distant}
We first isolate the part of the work which would be lost on
taking the limit at a fixed distance. Expansion of \eql{eq:point} gives
\[
 u=-\frac{2\eta}{\rho}+\frac{(1-\eta)(1+3\eta)}4+O(\rho),\qquad
 v=\frac1\rho-\frac{1-\eta}2+O(\rho).
\]
This expansion ceases to apply at distances of order $R^{-1}$.
For fixed $r>0$ it gives
\begin{equation}
 \AR\to\tfrac12 h\ve+\vc A,\qquad \WR\to\vc A,\qquad
 \vc A=\tfrac14 h\{(1-3\eta^2)\er+2\eta n\et\}.
 \label{eq:A}
\end{equation}
In particular $\om_A=-h\eta n\ep/r$. The coefficient of $R$ in the Stokes
expansion of $\uu$ is $\uu_1=h\ve/2+\vc A+\vc B$. Since $\uu_0$ is even
in $\xx$, the right-hand side of
\begin{equation}
 \nabla^2\uu_1-\nabla p_1=(\uu_0\bcdot\nabla)\uu_0
 \label{eq:first}
\end{equation}
is odd. The even part solves the homogeneous Stokes equations, with
zero velocity on the disk and $h\ve/2$ at infinity. By uniqueness,
\[
 \uu_{1,\rm e}=\tfrac12 h\uu_0,\qquad
 \vc B_{\rm e}=\tfrac12 h\ww_0,\qquad
 \|\vc B_{\rm e}\|^2=d_0h^2/4=2\pi h^3 .
\]
Denoting the odd part of $\vc b$ by $\vc b_{\oddpart}$, we have
\begin{equation}
 \uu_1=\tfrac12 h\uu_0+\VV,\qquad \VV=\vc A+\vc b_{\oddpart}+\ZZ .
 \label{eq:V}
\end{equation}
In \eql{eq:first}, $p_1$ is the full pressure correction of order $R$.
Up to an additive constant $p_1=\lambda p_0+p_V$, where $p_V$ is
the pressure associated with $\VV$.
For axial flow the two parts $\vc Q_{11}$ and $\vc Q_{12}$ of
\citet[equations (3.18)--(3.24)]{N75} are $\VV$ and $h\uu_0/2$,
respectively. Reversing the uniform flow replaces $\uu(\xx)$ by
$-\uu(-\xx)$, so that the part unchanged by reversal is odd in $\xx$.
It is this part which gives rise to the two divergent integrals
anticipated in \sect{sec:work}.

\subsection{The logarithmic term in the drag}
Use the notation $\nabla\vc f:\vc g\vc g=\partial_j f_i\,g_i g_j$.
Add and subtract $\int_{r>1}\nabla\WR:\OR\OR\vol$ in $I_R$.
The subtraction is confined to $r>1$ to avoid the singularity of the
point force. In the overlap, differentiation of the spherical unit
vectors as well as the components in \eql{eq:A} gives
\[
 \nabla\vc A:\SSS\SSS=-\frac{h^3}{4r^3}(1-\eta^2)(1+7\eta^2).
\]
Thus equal intervals of $\ln r$ contribute equally. Since
\begin{equation}
 K=\int_{r=1}\nabla\vc A:\SSS\SSS\,\ang=-\frac{8\pi h^3}{5},
 \label{eq:K}
\end{equation}
the integral of this last product over $1<r<L_0$ is $K\ln L_0$. Thus
\begin{equation}
 I_R=\lim_{L_0\to\infty}\left\{\int_{r<L_0}\nabla\vc A:\ww_0\ww_0\vol
     -K\ln L_0\right\}+\int_{r>1}\nabla\WR:\OR\OR\vol+o(1).
 \label{eq:IR}
\end{equation}
For the difference just mentioned the limit in $R$ is taken first on a
fixed sphere. Indeed $\ww=\MR\ww_0+O(R)$ in $L^4$ (appendix~\ref{app:limits}),
so replacement of $\ww$ by $\MR\ww_0$ in $I_R$ costs $O(R^{1/2})$
by \eql{eq:nA}. Write $\MR\ww_0=\OR+\vc E_R$. Since
$\ww_0-\SSS=O(r^{-3})$ at infinity, $\|\vc E_R\|_{L^2}$ is bounded
uniformly. Also $|\OR|+|\nabla\WR|\leqslant C/r$ by \eql{eq:point}.
The terms containing $\vc E_R$ outside $r=L_0$ are thus bounded by
$C(L_0^{-1/2}+L_0^{-1})$. This permits $L_0$ to tend to infinity.
Changing the lower radius of the subtraction from 1 to $b>0$
adds $K\ln b$ to the inner finite part and subtracts $K\ln b+o(1)$
from the outer integral. Hereafter we use $b=1$.

Under inversion, $\er$ changes sign and $\et$ is unchanged.
This accounts for the different parities in the radial integrand of
\eql{eq:IR}. Put $\eta_*=(1-\eta)/2$, $a_*=\{u(\eta)+u(-\eta)\}/2$ and
$b_*=\{v(\eta)-v(-\eta)\}/2$, with $\rho$ held fixed. Subscripts $\eta$ below denote differentiation
with respect to $\eta$, before the substitution $\eta=1-2\eta_*$. Then
$\WR=h(a_*\er+nb_*\et)$ and the integral is $4\pi h^3\int_R^\infty f_{\rm o}(\rho)\dd\rho$,
since $\dd V=R^{-3}\rho^2\dd\rho\,\ang$, $\nabla_{\xx}=R\nabla_{R\xx}$
and $r=1$ corresponds to $\rho=R$. Here
\begin{equation}
 \begin{aligned}
 f_{\rm o}=\int_0^1\big\{&\rho^2(u^2a_{*,\rho}+n^2uvb_{*,\rho})
   -\rho n^2uv(a_{*,\eta}+b_*)\\
   &+\rho n^2v^2(a_*+\eta b_*-n^2b_{*,\eta})\big\}\dd \eta_* .
 \end{aligned}
 \label{eq:angular}
\end{equation}
On expanding the products, the angular integrals reduce to
$(-\partial_z)^j\{(1-\ee^{-z})/z\}$ for the factor
$\eta_*^j\ee^{-z\eta_*}$, with the value at $z=0$ taken by continuity.
We obtain
\begin{equation}
 \begin{aligned}
 \rho^6 f_{\rm o}={}&\tfrac43\rho^3-\tfrac{25}3\rho^2+\tfrac{517}{27}\rho-\tfrac{176}{27}\\
 &+\ee^{-\rho}(-\tfrac23\rho^4-\tfrac43\rho^3-6\rho^2-16\rho+8)\\
 &+\ee^{-2\rho}(\rho^2+\rho)
   +\ee^{-3\rho}(\tfrac29\rho^2-\tfrac{16}{27}\rho-\tfrac{40}{27}).
 \end{aligned}
 \label{eq:density}
\end{equation}
On expanding the exponentials in \eql{eq:density}, the terms in
$\rho^{-6},\ldots,\rho^{-2}$ cancel, leaving
\[
 f_{\rm o}(\rho)=-\frac{2}{5\rho}+\frac{19}{30}
                   -\frac{317}{630}\rho+O(\rho^2).
\]
At infinity $f_{\rm o}=4/(3\rho^3)+O(\rho^{-4})$.
The constant term in the integral of $\rho^{-j-1}\ee^{-\lambda_{\rm e}\rho}$
from $R$ to infinity is $(-\lambda_{\rm e})^j(H_j-\gamma_E-\ln\lambda_{\rm e})/j!$ for
$\lambda_{\rm e}>0$, where $H_j=\sum_{i=1}^j1/i$ and $H_0=0$. This follows by
successive integrations by parts. Keeping a common lower limit $R$,
the coefficients of the residual integrals of
$\ee^{-\lambda_{\rm e}\rho}/\rho$ for $\lambda_{\rm e}=1,2,3$ are
$4/15,-2/3,0$, respectively. The boundary terms contribute the
constant $-37/150$ before multiplication by $4\pi h^3$. Hence
\begin{equation}
 I_{\rm o}=\lim_{R\rightarrow0}\left(4\pi h^3\int_R^\infty f_{\rm o}\dd\rho+K\ln R\right)
 =\pi h^3\left(-\frac{74}{75}+\frac85\gamma_E+\frac83\ln2\right).
 \label{eq:Io}
\end{equation}

\subsection{The surface term in the finite part of the dissipation}
It remains to combine the first integral in \eql{eq:IR} with the other
terms in \eql{eq:work}. We have $\nabla^2\ZZ-\nabla p_Z=\Div(\ww_0\ww_0)$
in all space. Since $\curl\om_Z=-\nabla^2\ZZ$, we have
\[
 \om_A\bcdot\om_Z-\nabla\vc A:\ww_0\ww_0
 =\Div\{\vc A\times\om_Z-p_Z\vc A-(\vc A\bcdot\ww_0)\ww_0\}.
\]
There is no surface load in the equation for $\ZZ$. Integrating
with the actual Stokes field before taking its far-field limit gives
\begin{equation}
 \begin{aligned}
 \int_{r<L_0}\om_A\bcdot\om_Z\vol
   &=\int_{r<L_0}\nabla\vc A:\ww_0\ww_0\vol+J_{L_0},\\
 J_{L_0}&=\int_{r=L_0}\{\er\bcdot(\vc A\times\om_Z)-p_Z A_r
                       -(\vc A\bcdot\ww_0)w_{0r}\}\dd S .
 \end{aligned}
 \label{eq:JL}
\end{equation}
The area of this sphere increases just sufficiently rapidly to compensate
for the diminution of the integrand. To find the limit of $J_{L_0}$ we may
replace $\ww_0$ by $\SSS$ in the leading term. The resulting source
is $h^2\{(1-5\eta^2)\er+\eta n\et\}/r^3$. Seek a solenoidal velocity
$h^2 a_Z\{(3\eta^2-1)\er-\eta n\et\}/r$ and a pressure
$h^2(b_Z+c_Z\eta^2)/r^2$. The two components of the Stokes equations
give $6a_Z+2b_Z=1$, $-18a_Z+2c_Z=-5$ and $-6a_Z+2c_Z=1$. Thus
\begin{equation}
 \ZZ_\infty=\frac{h^2}{2r}\{(3\eta^2-1)\er-\eta n\et\},\qquad
 p_{Z,\infty}=\frac{h^2(2\eta^2-1)}{r^2},\qquad
 \om_{Z,\infty}=\frac{3h^2\eta n}{r^2}\ep .
 \label{eq:Zfar}
\end{equation}
These expressions satisfy the equation with source $\Div(\SSS\SSS)$
by substitution. A point force at the origin is excluded by oddness.
The difference $\ww_0\ww_0-\SSS\SSS$ is integrable and is $O(r^{-4})$
at infinity. Convolution with the derivative of the Stokeslet therefore
gives $\ZZ-\ZZ_\infty=O(r^{-2})$ and errors $O(r^{-3})$ in the pressure
and vorticity. For the latter estimates one transfers a derivative to
the source within a distance $r/2$ of the point of observation.
In units of $h^3/L_0^2$ the three terms in the surface integrand
of \eql{eq:JL} tend, in order, to
\[
 \tfrac32\eta^2(1-\eta^2),\qquad
 -\tfrac14(2\eta^2-1)(1-3\eta^2),\qquad 2\eta^4 .
\]
Their integrals give $J_{\rm s}=\pi h^3(4/5+8/15+8/5)=44\pi h^3/15
=-11K/6$. The error at finite $L_0$ is $O(L_0^{-1})$.

For axial flow the first two terms in the expansion of $\vc Q_{11}$
at large distances (\citealt{N75}, equation (3.28)) are precisely
$\vc A$ and $\ZZ_\infty$. From \eql{eq:A} and \eql{eq:Zfar},
\[
 \om_V=\left(-\frac{h\eta n}{r}+\frac{3h^2\eta n}{r^2}\right)\ep+O(r^{-3}),
 \qquad
 r^2\int_{S^2}|\om_V|^2\ang=\frac{8\pi h^2}{15}+\frac{2K}{r}
 +O(r^{-2}).
\]
Thus the first two terms of the far-field expansion determine both
subtractions, whereas the finite part depends on the vorticity
distribution throughout the fluid.

Now $(\WR,\vc b_R)\to\int\om_A\bcdot\om_{b_{\oddpart}}\vol$
(appendix~\ref{app:limits}) and $\int_{r<L_0}|\om_A|^2\vol=8\pi h^2L_0/15$.
Let $I_{\rm in}$ denote the limit in braces in \eql{eq:IR}.
On forming the square in \eql{eq:V}, the finite part is
\[
 E=\|\vc B_{\rm o}\|^2+2\int\om_A\bcdot\om_{b_{\oddpart}}\vol
       +2I_{\rm in}+2J_{\rm s}.
\]
Solving for the first three terms and inserting them in \eql{eq:work} gives
\begin{equation}
 \begin{aligned}
 E&=\lim_{L_0\to\infty}\left\{\int_{r<L_0}|\om_V|^2\vol
              -\frac{8\pi h^2L_0}{15}-2K\ln L_0\right\},\\
 d_0 c_2&=E+2\pi h^3+2(I_{\rm o}-J_{\rm s}).
 \end{aligned}
 \label{eq:balance}
\end{equation}
The product of $\om_A$ and $\om_Z$ occurs twice in the square. This
accounts for the subtraction of $2J_{\rm s}$. A finite surface integral
occurs likewise in the calculation for a sphere (\citealt{O26}, \S\,4.2),
there on a small sphere in the outer variables. The coefficient of
$R^2\ln R$ is $-2K/d_0=8/(5\pi^2)$, as found by \citet{B61}.
The rational terms in the accompanying constant combine as
$1/4-37/150-11/15=-73/100$. Thus
\begin{equation}
 c_2=\frac{E}{d_0}
       +h^2\left(\frac25\gamma_E+\frac23\ln2-\frac{73}{100}\right).
 \label{eq:universal}
\end{equation}
Equivalently, the subtractions in \eql{eq:balance} may be made
inside a single absolutely convergent integral,
\[
 E=\int_{\RR^3}\{|\om_V|^2-|\om_A|^2
     -2{\bf1}_{\{r>1\}}\om_A\bcdot\om_{Z,\infty}\}\vol .
\]
Indeed the remainder is $O(r^{-4})$ at infinity. The two local
representations of the logarithmic density differ by
\[
 \om_A\bcdot\om_{Z,\infty}-\nabla\vc A:\SSS\SSS
 =\frac{h^3}{4r^3}\frac{\dd}{\dd\eta}\{\eta(1-\eta^2)^2\},
\]
whose angular integral vanishes.
The only property of the body occurring in the second term of \eql{eq:universal} is its
Stokes drag. To determine $E$ we need the odd part $\VV$ of
the first velocity correction near the disk.

\section{The inner flow and the no-slip condition on the disk}
\label{sec:disk}
The second-order drag requires only the first correction to the
Stokes velocity. We seek the stream function for its odd part $\VV$
with the behaviour at infinity given by \eql{eq:A} and \eql{eq:Zfar}.

\subsection{A particular integral in oblate spheroidal coordinates}
Let $y$ be the distance from the flow axis $x$. For an axisymmetric velocity $\vc f$ without swirl we
define its stream function $\psi[\vc f]$ by
$f_x=y^{-1}\partial_y\psi[\vc f]$ and
$f_y=-y^{-1}\partial_x\psi[\vc f]$, with zero value on the axis. In oblate spheroidal coordinates
\begin{equation}
 x=st,\qquad y^2=D_s e,\qquad D_s=1+s^2,\quad e=1-t^2,\quad
 H=s^2+t^2 ,
 \label{eq:coord}
\end{equation}
where $s\geqslant0$ and $-1\leqslant t\leqslant1$. The two faces
correspond to $s=0$ with opposite signs of $t$, the fluid in the
plane outside the disk to $t=0$, and the rim to $s=t=0$. In fact,
\[
 r^2=s^2+e,\qquad H^2=\{x^2+(y-1)^2\}\{x^2+(y+1)^2\}.
\]
Inverting the coordinate differentials gives
\[
 \partial_x=\frac{tD_s\partial_s+se\partial_t}{H},\qquad
 \partial_y=\frac{y(s\partial_s-t\partial_t)}H,\qquad
 \frac{\partial(x,y)}{\partial(s,t)}=-\frac H y .
\]
These formulae also give the area element in \sect{sec:eval}. We put
$\alpha=\arctan s$, $\beta=\pi/2-\alpha$. The azimuthal vorticity is
$-\LL\psi/y$, where
\begin{equation}
 \LL=\partial_x^2+\partial_y^2-y^{-1}\partial_y
    =\frac{D_s\partial_s^2+e\partial_t^2}{H}.
 \label{eq:L}
\end{equation}
For the Stokes flow take $\psi_0=ef(s)$. Then
$\LL(ef)=e(D_sf''-2f)/H$, and $\LL(se/H)=0$. The solution of
$D_sf''-2f=C_0s$ with $f(0)=f'(0)=0$ is proportional to
$D_s\alpha-s$. Matching $f\sim s^2/2$ gives $C_0=4/\pi$.
The corresponding stream function and pressure are
\begin{equation}
 \psi_0=e(D_s\alpha-s)/\pi,\qquad p_0=-4t/(\pi H).
 \label{eq:base}
\end{equation}
Indeed,
\[
 u_{0x}=\frac2\pi\left(\alpha-\frac{st^2}H\right),\qquad
 u_{0y}=-\frac{2ys^2t}{\pi D_sH},\qquad
 \frac{\omega_{0\varphi}}y=-\frac{4s}{\pi D_sH}.
\]
These velocities vanish on both faces and satisfy
$\nabla^2\uu_0=\nabla p_0$.
The two values of $t$ on the disk are $\pm(1-y^2)^{1/2}$. The normal
viscous stress vanishes there by continuity, and integration of the
pressure over the two faces gives $d_0=2\pi\int_0^1 8y\dd y/(\pi\sqrt{1-y^2})=16$.

The stream function $\psi=\psi[\VV]$ is odd in $x$.
Taking the curl of \eql{eq:first} eliminates $p_1$. In axisymmetric
flow the factor $1/y$ in the quantity convected accounts for vortex
stretching. Thus
\[
 \LL^2\psi=-y^2(\uu_0\bcdot\nabla)(\omega_{0\varphi}/y),\qquad
 \uu_0\bcdot\nabla=\frac{2}{\pi H}
 \{t(D_s\alpha-s)\partial_s+se\alpha\partial_t\}.
\]
If $\LL G_h=0$, then $\LL(xG_h)=2\partial_xG_h$ is harmonic
with respect to $\LL$. This supplies a second boundary value
in addition to that of a solution of $\LL F_h=0$.
It will suffice to consider the half-space $x>0$. The solution of
\citet[equation (5.28)]{MK83} contains an elementary part which provides
both a particular integral of \eql{eq:first} and the requisite behaviour
at large distances. Separating this part, denoted by $P$, we write
\begin{equation}
 \psi=P+F_h+xG_h,\qquad \LL F_h=\LL G_h=0 ,
 \label{eq:hom}
\end{equation}
where, in the present notation,
\begin{equation}
 \begin{aligned}
 \pi^2P={}&te\{-2sD_s\alpha^2-5D_s\alpha-s+6sD_s\\
     &\hspace{27mm}+(\pi-12/\pi)(s^2+sD_s\alpha)\}\\
   &-2\{(s^2-t^2)\arctan(t/s)+t(s^2-1)\alpha+st\ln(H/D_s)\}\\
   &+\pi t(s^2-1).
 \end{aligned}
 \label{eq:P}
\end{equation}
In fact, on writing $q_0=\arctan(t/s)-t\beta$ and
$M_{\rm p}=(s^2+2)\alpha-2s+3\pi/2-12/\pi$, differentiation gives
\begin{equation}
 \LL P=\frac4{\pi^2}\left(\frac{teM_{\rm p}}{H}-q_0\right),\qquad
 \LL^2P=-y^2(\uu_0\bcdot\nabla)(\omega_{0\varphi}/y),
 \label{eq:LP}
\end{equation}
where $\omega_{0\varphi}$ is the vorticity in Stokes flow.
To see how the constants in \eql{eq:P} arise put $W_0=te/H$. Then
\[
 \LL W_0=0,\qquad \partial_s q_0=-W_0/D_s,\quad
 \LL q_0=2sW_0/(HD_s).
\]
For a function $M$ of $s$ alone,
\[
 \LL(W_0 M)=\frac{teD_s}{H^3}(HM''-4sM').
\]
Substitution of $4(W_0 M+b_q q_0)/\pi^2$ for $\LL P$ in the
vorticity equation gives $b_q=-1$ and $M'=2s\alpha-s^2/D_s$.
To integrate once more put
\[
 Q_0=(s^2-t^2)\arctan(t/s)-t(s^2-1)\beta+st\ln(H/D_s).
\]
Since $Q_{0,ss}=2q_0$ and $Q_{0,tt}=-2\arctan(t/s)$, we have
$\LL Q_0=2q_0-2W_0\beta$. Useful forms at large $s$ are
\[
 (q_0,Q_0)=te\int_s^\infty
       \frac{(1,(z-s)^2)}{(1+z^2)(z^2+t^2)}\dd z .
\]
Writing $\pi^2P=te\,U_{\rm p}(s)-2Q_0$ reduces the last step to
$D_sU_{\rm p}''-6U_{\rm p}=4(M-\beta)$. In the first two lines
of \eql{eq:P} replace $6$ and $\pi-12/\pi$ by $k_{\rm p}$ and
$b_{\rm p}$, respectively. This solves the equation with
$M=(s^2+2)\alpha-2s+\pi/2+b_{\rm p}$. The coefficient of $s^3$
in $U_{\rm p}$ must vanish, so that
$k_{\rm p}+\pi b_{\rm p}/2=\pi^2/2$. On the upper face,
$\pi^2P_x=(k_{\rm p}-6)y^2-2\ln(t^2)$. The choice $k_{\rm p}=6$
therefore leaves only the logarithm. It gives
\[
 P=te\left\{-\frac{s^2}{2\pi}+\frac{2s}{\pi^2}
     +\frac8{\pi^3}-\frac{11}{6\pi}+\frac2{\pi^2s}\right\}+O(s^{-2}).
\]
The first two terms give $\vc A+\ZZ_\infty$ to the requisite
orders. The freedom left by matching is examined in
appendix~\ref{app:integrals}.

\subsection{Determination of the complementary solution on the plane of the disk}
It would be possible to use the series of spheroidal functions in the
solution of Miyagi \& Kamei for the remainder of $\psi$. We require,
however, an integral of the square of the vorticity, for which a
representation by Hankel integrals is particularly convenient.
On the disk $\psi=\psi_x=0$. In the rest of the plane the odd
continuation of $\psi$ requires $\psi=\LL\psi=0$. There $P$ and
$\LL P$ already vanish, so that the second condition reduces to
$\partial_xG_h=0$.
At $s=0$ and $0<t<1$ we find
$P=(t^2-t)/\pi$ and $P_x=-2\ln(t^2)/\pi^2$. Hence at $x=0$
\begin{equation}
 \begin{aligned}
 F_h&=-P,\qquad G_h=2\pi^{-2}\ln(1-y^2)-\partial_x F_h &&(0<y<1),\\
 F_h&=0,\qquad\ \partial_xG_h=0 &&(y>1).
 \end{aligned}
 \label{eq:traces}
\end{equation}
The second line ensures continuity of the vorticity across the part of
the plane occupied by fluid.

Dividing a solution of $\LL F_h=0$ by $y$ gives the equation for
an azimuthal component of a harmonic vector. The regular radial
functions are therefore $J_1(ky)$, with $\ee^{-kx}$ selected by
decay. We write
\begin{equation}
 \frac{(F_h,G_h)}{y}
 =\int_0^\infty (a_h(k),c_h(k))\ee^{-kx}J_1(ky)\dd k,\qquad
 a_h(k)=\frac{2J_1(k)-\sin k}{\pi k},
 \label{eq:hankel}
\end{equation}
where inversion of the first boundary value and an integration
by parts give
\[
 a_h(k)=k\int_0^1F_h(0,y)J_1(ky)\dd y
 =\frac1\pi\int_0^1\left(2y-\frac y{\sqrt{1-y^2}}\right)J_0(ky)\dd y .
\]
To satisfy the condition on $G_h$ outside the disk take
\begin{equation}
 c_h(k)=\int_0^1\sigma(u)\sin(ku)\dd u,\qquad
 G_h(0,y)=\int_0^{\min(y,1)}\frac{u\sigma(u)}{\sqrt{y^2-u^2}}\dd u.
 \label{eq:abel}
\end{equation}
Both the second equality and the vanishing of $\partial_xG_h$ for $y>1$
follow from the Laplace transform of $J_0(ky)$ at $x-\ii u$ on using
$kJ_1(ky)=-\partial_yJ_0(ky)$ and letting $x\rightarrow0$.
More explicitly the imaginary part of
$\{(x-\ii u)^2+y^2\}^{-1/2}$ tends to
$(u^2-y^2)^{-1/2}$ for $u>y$ and to zero for $u<y$. Hence
\[
 \partial_xG_h(0^+,y)=y\frac{\mathrm d}{\mathrm dy}
       \int_y^1\frac{\sigma(u)}{\sqrt{u^2-y^2}}\dd u\quad(0<y<1)
\]
and it vanishes for $y>1$. Inside the disk one can evaluate the
first trace separately. Using the sine transform of $J_1$ gives
\[
 -\partial_xF_h(0^+,y)=\frac4{\pi^2}\int_0^y
 \frac{u^2\dd u}{\sqrt{1-u^2}\sqrt{y^2-u^2}}
 =\frac4{\pi^2}\{\mathbb K(y)-\mathbb E(y)\},
\]
where the complete elliptic integrals have modulus $y$. Accordingly
$G_h(0,y)=4\{\mathbb K(y)-\mathbb E(y)+\ln t\}/\pi^2$ tends to
$4(\ln4-1)/\pi^2$ at the rim, although the two contributions
in \eql{eq:traces} separately diverge. Inverting \eql{eq:abel}
uses $\int_v^u y\{(u^2-y^2)(y^2-v^2)\}^{-1/2}\dd y=\pi/2$ and gives
\begin{equation}
 \sigma(u)=\frac{2}{\pi u}\frac{\mathrm d}{\mathrm du}
 \int_0^u\frac{yG_h(0,y)}{\sqrt{u^2-y^2}}\dd y
 =\frac{4\{\pi u-2\arcsin u\}}{\pi^3\sqrt{1-u^2}}.
 \label{eq:sigma}
\end{equation}
For the logarithmic term in \eql{eq:traces} the integral required is
\[
 \int_0^u\frac{y\ln(1-y^2)}{\sqrt{u^2-y^2}}\dd y
 =2\sqrt{1-u^2}\arcsin u-2u ,
\]
which accounts for the term in $\arcsin u$ in \eql{eq:sigma}.
The other term is the inverse sine transform of $2J_1(k)/\pi$.
The part of $ka_h(k)$ proportional to $\sin k$ has its inverse concentrated
at $u=1$ and makes no contribution for $u<1$.
Either term in the numerator of \eql{eq:sigma} taken alone would give
an infinite integral of $\sigma^2$. Together they give
$\sigma(1-)=8/\pi^3$. An arbitrary mass at the end point is excluded by
the same requirement of finite dissipation near the edge.
Indeed, with $q_{\rm e}=\sqrt{1-u^2}$,
\[
 \sigma=\frac4{\pi^3}\left(\frac{2\arcsin q_{\rm e}}{q_{\rm e}}
       -\frac{\pi q_{\rm e}}{1+u}\right)
 =\frac8{\pi^3}-\frac{2q_{\rm e}}{\pi^2}+O(q_{\rm e}^2).
\]
The continuous density gives $c_h(k)=-8\cos k/(\pi^3 k)+O(k^{-3/2})$
at infinity. An end mass would add an undamped multiple of $\sin k$.
We return to the shear on the faces in appendix~\ref{app:edge}.

\section{The drag on the disk to second order}
\label{sec:eval}
To complete the calculation of $c_2$ we require the finite part $E$
in \eql{eq:balance}. The boundary values just found suffice to evaluate
the contribution of the complementary solution. Put
$\vc\Psi_V=(\psi/y)\ep$ and $\vc\Psi_G=(G_h/y)\ep$. Then
\begin{equation}
 \nabla^2\vc\Psi_V=\frac{\LL P}{y}\ep+2\partial_x\vc\Psi_G .
 \label{eq:ortho}
\end{equation}
Here $\VV=\curl\vc\Psi_V$ and $-\nabla^2\vc\Psi_V=\om_V$.
The field $2\partial_x\vc\Psi_G$ is harmonic. Its integral against
$\nabla^2\vc\Psi_V$ vanishes by Green's second identity, since
$\vc\Psi_V$ vanishes on the whole plane, $\partial_x\vc\Psi_V$
vanishes on the disk and $\partial_x\vc\Psi_G$ vanishes outside it.
The integral over the remote hemisphere is $O(L_0^{-1})$. The limiting
operation at the edge is discussed in appendix~\ref{app:edge}.
Indeed, on the hemisphere $\vc\Psi_V=O(r)$ and
$\partial_x\vc\Psi_G=O(r^{-3})$, with one further inverse power in
their radial derivatives. The divergent squares must be taken over
the same ball before subtraction. For the harmonic term the two
half-spaces, the azimuthal integral and the factor $2$ in
\eql{eq:ortho} give
$16\pi\int_0^\infty\int_0^\infty k\,c_h(k)^2\ee^{-2kx}\dd k\dd x$.

We may therefore transpose the last term of \eql{eq:ortho}, square and
integrate. Parseval's relations for the Hankel and sine transforms give
\begin{equation}
 \begin{aligned}
 E&=E_{\rm p}-E_{\rm h},\qquad
 E_{\rm p}=\FP\,4\pi\int_{x,y>0}(\LL P)^2\,\frac{\dd x\dd y}{y},\\
 E_{\rm h}&=8\pi\int_0^\infty c_h(k)^2\dd k
           =4\pi^2\int_0^1\sigma(u)^2\dd u .
 \end{aligned}
 \label{eq:Eh}
\end{equation}
Here $\FP$ signifies that the two terms displayed in \eql{eq:balance}
are to be deducted before the upper limit is made infinite. The minus
sign in \eql{eq:Eh} is worth observing. Satisfaction of the conditions
at the disk reduces the integral of the square of the vorticity of the
particular integral.

With $u=\sin v$ define $\mathcal J_{\rm h}$ by the integral below. We find
\begin{equation}
 E_{\rm h}=\frac{256}{\pi^4}\mathcal J_{\rm h},\quad
 \mathcal J_{\rm h}=\int_0^{\pi/2}\frac{(v-\tfrac12\pi\sin v)^2}{\cos v}\dd v
 =\pi^2\ln 2-\frac{\pi^2}4-\frac72\zeta(3).
 \label{eq:edge}
\end{equation}
To evaluate $\mathcal J_{\rm h}$ put $a_v=\pi/2$ and
$T(v)=\ln(\sec v+\tan v)$. Integration by parts, with
$(v-a_v\sin v)^2 T(v)$ zero at both ends, gives
\[
 \mathcal J_{\rm h}
 =-2\int_0^{a_v}(v-a_v\sin v)(1-a_v\cos v)T(v)\dd v
 =4a_v^2\ln2-a_v^2-2\int_0^{a_v}vT(v)\dd v .
\]
Here the integrals of $T(v)$ times $\sin v,\sin v\cos v,v\cos v$
are $a_v,1/2,2a_v\ln2-a_v$, respectively, by parts. We use
\[
 \ln(\sec v+\tan v)
 =2\sum_{n=0}^{\infty}\frac{(-1)^n\sin\{(2n+1)v\}}{2n+1},
 \qquad 0<v<\tfrac12\pi .
\]
The series converges in $L^2(0,\pi/2)$, so that we may integrate
it against $v$. Since the integral of $v\sin\{(2n+1)v\}$ from $0$ to $\pi/2$ is
$(-1)^n/(2n+1)^2$, we have
\[
 -2\int_0^{\pi/2}v\ln(\sec v+\tan v)\dd v
 =-4\sum_{n=0}^{\infty}\frac{1}{(2n+1)^3}
 =-\tfrac72\zeta(3).
\]
It is the subtraction of $E_{\rm h}$ in \eql{eq:Eh} and division by
$d_0=16$ that give the term $56\zeta(3)/\pi^4$ in \eql{eq:c2}.

For $E_{\rm p}$ the appropriate element of area is
$\dd x\dd y/y=(1/e-1/D_s)\dd s\dd t$. Substitution of \eql{eq:LP} gives
\begin{equation}
 \begin{aligned}
 E_{\rm p}&=\frac{64}{\pi^3}(V_{\rm p}+Q_{\rm p}-Y_{\rm p}),\qquad
 (Q_{\rm p},Y_{\rm p})=\int_0^1\int_0^\infty q_0^2
                  \left(\frac1e,\frac1{D_s}\right)\dd s\dd t,\\
 V_{\rm p}&=\FP\int_0^{\pi/2}(I_{\rm p}M_{\rm p}^2-2J_{\rm p}M_{\rm p})_{s=\cot\beta}\dd\beta,\\
 I_{\rm p}&=\int_0^1\frac{t^2e}{H}\dd t=\tfrac23+s^2-sD_s\beta,\qquad
 J_{\rm p}=\int_0^1tq_0\dd t=\tfrac16(1+3s^2)\beta-\tfrac12s .
 \end{aligned}
 \label{eq:Ep}
\end{equation}
Indeed, after removing $64/\pi^3$ the integrand in $s,t$ is
\[
 \frac{t^2e M_{\rm p}^2}{HD_s}
 -\frac{2tq_0M_{\rm p}}{D_s}
 +q_0^2\left(\frac1e-\frac1{D_s}\right).
\]
Differentiating the expression for $I_{\rm p}$ gives
$I_{\rm p}'=-6J_{\rm p}$. In the first two terms the change of
variable gives $\dd s/D_s=-\dd\beta$.
Since $r^2=s^2+e$, replacing the sphere $r=L_0$ by $s=L_0$ makes a
difference of order $L_0^{-1}$. At a lower limit $\epsilon$ in the
integral for $V_{\rm p}$ the terms to be deducted are consequently
$\pi^2/(30\epsilon)+(2\pi/5)\ln\epsilon$.

The details of the three integrations are given in appendix~\ref{app:integrals}.
Their values are
\begin{equation}
 \begin{aligned}
 V_{\rm p}&=\frac{3\pi^3}{16}+\frac{11\pi\ln 2}{45}
                          -\frac{15287\pi}{5400}+\frac{12}{\pi},\\
 Q_{\rm p}/\pi&=\ln 2-\pi^2/24-\ln^2 2/2,\qquad
 Y_{\rm p}/\pi=\pi^2/72-\ln 2/2+\ln^2 2/2 .
 \end{aligned}
 \label{eq:values}
\end{equation}
For clarity, the separate contributions to \eql{eq:universal} are
\[
 \begin{aligned}
 E_{\rm p}/16&=\frac{19}{36}+\frac1{\pi^2}
 \left(-\frac{15287}{1350}+\frac{314}{45}\ln2-4\ln^22\right)+\frac{48}{\pi^4},\\
 E_{\rm h}/16&=\frac1{\pi^2}(16\ln2-4)-\frac{56}{\pi^4}\zeta(3).
 \end{aligned}
\]
Substitution of their difference gives \eql{eq:c2}. The term in $\zeta(3)$
comes entirely from the correction required to satisfy the boundary
conditions on the disk, and the term in Euler's constant entirely from
the outer region.

\section{Comparison with a sphere of equal Stokes resistance}
\label{sec:comparison}
The separation in \eql{eq:universal} suggests comparing two bodies
for which the outer contributions are equal. We first verify the
formula for a sphere, using its own radius as unit of length. The Stokes disturbance is even and
differs from its Stokeslet by a potential doublet. Thus the argument of
\S\S\,\ref{sec:work} and \ref{sec:distant} applies with $d_0=6\pi$ and
$h=3/4$, on continuing the fluid velocity by zero inside the sphere.
In these units put $g_{\rm s}=1-3/(2r)+1/(2r^3)$, so that the
Stokes stream function is $r^2n^2g_{\rm s}/2$. For the odd correction
write $\psi=\eta n^2 f_{\rm s}(r)$. Applying the vorticity equation of
\S\,4.1 in spherical coordinates gives
\[
 \mathcal D_2^2 f_{\rm s}=-9g_{\rm s}/(2r^2),\qquad
 \mathcal D_2=\frac{\mathrm d^2}{\mathrm dr^2}-\frac6{r^2}.
\]
Since $\mathcal D_2^2 r^j=(j-3)(j+2)(j-5)j\,r^{j-4}$, the particular
powers are $r^2,r,r^{-1}$. Matching excludes $r^3,r^5$ and the two
wall conditions determine the constant and the term in $r^{-2}$.
This gives the solution of \citet[equation (3.3)]{CB69}
(see also \citealt[\S\,3]{O26}),
\[
 f_{\rm s}=-\frac3{32}\frac{(r-1)^2(2r^2+r+1)}{r^2},\qquad
 \omega_{V,\varphi}=-\frac{3\eta n}{r}\frac{(r-2)(4r^2-r+1)}{16r^3}.
\]
The angular integral of $\eta^2 n^2$ is $8\pi/15$. Consequently
\begin{equation}
 \frac{E_{\sph}}{6\pi}=\FP\,\frac45\int_1^{L_0}
 \left(\frac14-\frac9{16r}+\frac3{16r^2}-\frac1{8r^3}\right)^2\dd r
 =\frac{167}{800}.
 \label{eq:Esph}
\end{equation}
Before subtraction the integral on the right is exactly
\[
 \frac{L_0}{20}-\frac9{40}\ln L_0+\frac{167}{800}
 -\frac{21}{64L_0}+\frac7{64L_0^2}-\frac3{64L_0^3}
 +\frac3{320L_0^4}-\frac1{400L_0^5}.
\]
The first two terms are removed in taking the finite part. Equation \eql{eq:universal}
now gives $c_{2,\sph}=(9/40)(\gamma_E+\tfrac53\ln2-323/360)$, the
result of \citet{CB69}. Thus the same term proportional to $h^2$ accounts
for the contribution from the outer region in the two calculations.

We now take the radius of the sphere to be $b_0=\kappa a$, as in
the definition of the equivalent sphere by
\citet[equations (5-11.14), (5-11.15) and (5-11.21)]{HB83}.
The Stokeslets are identical. Both distributions of force have
zero first moment by symmetry, so the first difference in the
Stokes velocities at large distances is of order $r^{-3}$.
In units of $a$ the sphere is at Reynolds number $\kappa R$.
Since $3\kappa/8=1/\pi$ and $(9/40)\kappa^2=c_{2L}$, the linear
and logarithmic terms agree after using $\ln(\kappa R)=\ln R+\ln\kappa$.
Thus
\begin{equation}
 \frac{D-D_{\sph}}{16\mu Ua}
 =\delta c_2 R^2+o(R^2),\qquad
 \delta c_2=c_2-\kappa^2\left(c_{2,\sph}+\frac9{40}\ln\kappa\right).
 \label{eq:comparison}
\end{equation}
The shift $c_{2L}\ln\kappa=-0.02657057\ldots$ changes the
spherical constant from $\kappa^2c_{2,\sph}=0.13540381\ldots$ to
$0.10883324\ldots$. Omitting it would reverse the sign of the difference.

There is a direct interpretation in terms of the two vorticities.
In common units $\VV_{\sph}^{(a)}(\xx)=\kappa\VV_{\sph}(\xx/\kappa)$.
The factor $\kappa$ disappears on taking the curl. The volume
element acquires the factor $\kappa^3$, and the upper limit in
\eql{eq:Esph} becomes $L_0/\kappa$. Thus
\[
 \begin{aligned}
 \mathcal I(L_0)&=\frac1{16}\int_{r<L_0}
  (|\om_{V,\rm d}|^2-|\om_{V,\sph}^{(a)}|^2)\vol,\\
 \lim_{L_0\to\infty}\mathcal I(L_0)&=
 \frac{E-\kappa^3 E_{\sph}+2K\ln\kappa}{16}
 =\delta c_2=0.01736462580\ldots .
 \end{aligned}
\]
The two vorticities agree through $r^{-2}$, by \eql{eq:Zfar} in
common units. Their squared magnitudes differ by $O(r^{-4})$.
Inside the sphere only the disk term remains. The convergence at the
rim is discussed in appendix~\ref{app:edge}.
For later use, let $\widetilde c_{j,i}$ denote the coefficient of
the pure power $R^j$ when the disk radius is used for both bodies.
Changing the argument of the logarithm gives, for $j=2,3$,
\[
 \widetilde c_{j,\mathrm d}=c_j,\qquad
 \widetilde c_{j,\sph}=\kappa^j(c_{j,\sph}+c_{jL,\sph}\ln\kappa).
\]
Here $c_{j,\sph}$ and $c_{jL,\sph}$ refer to the sphere in its own
units. Thus $\delta c_2=\widetilde c_{2,\mathrm d}-\widetilde c_{2,\sph}$.
At third order we shall first establish the existence of the
difference without assuming a value of $c_{3,\sph}$.

The sign can be established even without evaluating the integral in
\eql{eq:edge}. Put $a_v=\pi/2$, $p_\sigma=\pi^3\sigma/8$ and
$u=\sin v$. Then $p_\sigma=(a_v\sin v-v)/\cos v$ and
$M_\sigma=\int_0^1u p_\sigma\dd u=\pi^2/8-1$.
The inequalities $(a_v-1)u<p_\sigma<u$ follow on multiplying by
$\cos v$. Each positive difference vanishes at both ends and its
derivative changes sign once, from positive to negative. Cauchy's
inequality and integration of
$\{p_\sigma-(a_v-1)u\}(p_\sigma-u)<0$ give
\[
 3M_\sigma^2<\int_0^1p_\sigma^2\dd u<a_vM_\sigma-(a_v-1)/3 .
\]
Inserting these bounds in
$\delta c_2=E_{\rm p}/16-(167/800)\kappa^2-c_{2L}\ln\kappa
 -(16/\pi^4)\int_0^1p_\sigma^2\dd u$ gives
$0.01566584<\delta c_2<0.01779833$.
In dimensional terms $D-D_{\sph}=16\delta c_2\mu a^3U^3/\nu^2+o(U^3)$.
The disk therefore experiences the greater drag at sufficiently small speeds.

\input{cubic}

\section{Numerical verification of the drag expansion}
\label{sec:numerics}
\begin{figure}
 \centering
 \includegraphics[width=\linewidth]{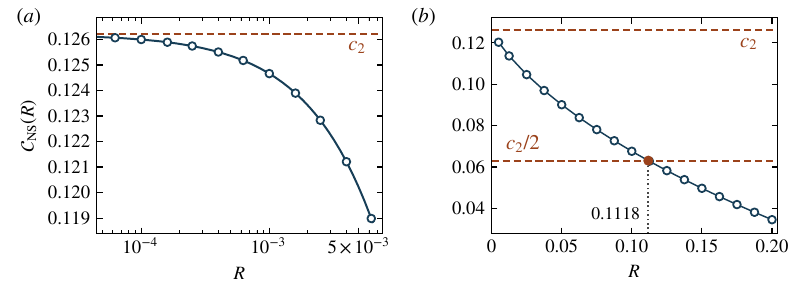}
 \caption{The quantity $\mathcal C_{\nsl}(R)$ in \eql{eq:reduced}, on two
 scales. Circles represent solutions of the Navier--Stokes equations.
 In (\textit{a}) the abscissa is logarithmic and the curve is the fitted
 expression with the term $\epsilon_1/R$ omitted. In (\textit{b}) the straight
 lines joining the points are for convenience in following their course.
 The filled circle marks $\mathcal C_{\nsl}=c_2/2$, where the partial sums
 through $R^2\ln R$ and $R^2$ have equal absolute errors.
 Drawn with AI-assisted plotting code.}
 \label{fig:drag}
\end{figure}

To test \eql{eq:c2} and \eql{eq:c3} we have solved the Navier--Stokes equations
numerically for steady axisymmetric flow past the disk. We
subtract from the stream function its value in Stokes flow and the
difference between the stream functions of the Oseenlet and Stokeslet
multiplied by a smooth cut-off function which vanishes near the disk.
The remainder is represented by B-splines of degree six or seven in
$\operatorname{arsinh}s$ and $t$, with closer spacing in $t$ near the
edge and the axis. The quadratic term is recalculated at
each iteration. The drag is found by taking a test velocity equal to
$-\ve$ on the disk in the weak form of the equations. At $s=\Lambda/R$
the disturbance is an Oseenlet whose strength is adjusted at each
iteration to the calculated drag. None of the coefficients sought enters the
calculation. Further tests using the dissipation integral, the linear
Oseen equations and the outer flow past the sphere are given in
appendix~\ref{app:checks}. We used GPT-6.3 Astra (OpenAI) to assist in
writing and verifying the Python programs for the flow calculations
and the least-squares fits. The supplementary material gives the
programs and the numerical data used in the comparisons.

\subsection{Determination of the constant at second order}
Write $S_j$ for the sum of the first $j$ terms of \eql{eq:drag},
counting the Stokes term as the first, and $F_{\rm NS}$ for the
calculated drag in units of $16\mu Ua$. We distinguish the exact
remainder from its numerical estimate in figure~\ref{fig:drag} by writing
\begin{equation}
 \mathcal C(R)=\frac{F(R)-S_3(R)}{R^2},\qquad
 \mathcal C_{\nsl}(R)=\frac{F_{\rm NS}(R)-S_3(R)}{R^2}.
 \label{eq:reduced}
\end{equation}
For the eleven values in figure~\ref{fig:drag}(\textit{a}) we fitted
\[
 \mathcal C_{\rm fit}=\epsilon_1/R+\widehat c_2
 +R(\widehat c_{3L}\ln R+\widehat c_3)+R^2(\widehat c_{4L}\ln R+\widehat c_4)
\]
by least squares. A hat denotes a fitted coefficient. The first
term allows for a small error $\epsilon_1$ in the coefficient of $R$
in the calculated drag. We doubled $\Lambda$
and refined the mesh. We also imposed uniform flow at the outer boundary.
For each of the two values $\Lambda=512$ and $1024$, we fitted the drag at
the eight Reynolds numbers $R=2^{-j}$, $j=7,\ldots,14$. We then extrapolated
the fitted intercept linearly in $\Lambda^{-2}$ to $\Lambda^{-2}=0$.
This separate series of eight-point fits gives the estimate
$\{4\widehat c_2(1024)-\widehat c_2(512)\}/3$.
The two boundary conditions and the several meshes give
$\widehat c_2=0.126198$ with an estimated uncertainty of $2\times10^{-6}$.
This uncertainty describes sensitivity to the numerical choices.
The fitted value differs from \eql{eq:c2} by $1.39\times10^{-7}$.

\subsection{Accuracy of the expansion through second order}
\label{sec:accuracy}
How far do the successive terms in \eql{eq:drag} improve the approximation to
the drag? A comparison of successive approximations for a sphere was
made by \citet[figure~1 and table~6]{DW71}. Following
\citet[\S\,6]{O26}, for the exact drag put $e_j=|S_j-F|$ and define
\begin{equation}
 \begin{aligned}
 \chi_j(R)&=\frac{e_j(R)}{\min_{i<j} e_i(R)},\qquad j=2,\ldots,6,\\
 R_j^*&=\sup\{s_*>0:e_j(R)<\min_{i<j} e_i(R)\text{ for all }0<R<s_*\}.
 \end{aligned}
 \label{eq:errors}
\end{equation}
The ratio is used where its denominator is positive. In computing
these quantities we use $F_{\rm NS}$ for $F$.
We estimate $R^*=R_6^*$ from the first value of $R$ at which
$e_6=\min_{i<6}e_i$. A subsequent interval on which $S_6$ is again
the most accurate partial sum does not enter the definition.

\begin{figure}
 \centering
 \includegraphics[width=\linewidth]{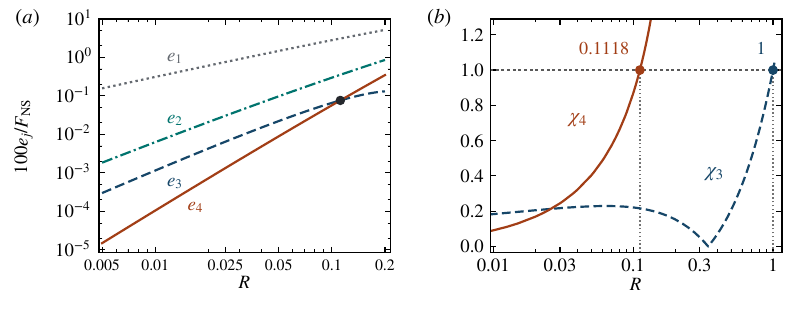}
 \caption{Accuracy of the first four partial sums of \eql{eq:drag}.
 (\textit{a}) Absolute percentage errors relative to the numerical
 solution of the Navier--Stokes equations. The dot marks $e_4=e_3$.
 (\textit{b}) For $j=3,4$, the absolute error of $S_j$ divided by the
 least absolute error among the preceding partial sums. The dots mark the first intersections with
 $\chi_j=1$. The lines join values calculated at successive $R$.
 Drawn with AI-assisted plotting code.}
 \label{fig:accuracy}
\end{figure}

For $0<R<1$ the partial sum $S_3$ of \citet{B61} lies between $S_1$ and $S_2$.
Indeed $S_3-S_1=R(1/\pi+c_{2L}R\ln R)>0$ since
$-R\ln R\leqslant1/\mathrm e$, while $S_3-S_2<0$.
At every point examined from $R=6.25\times10^{-5}$ to $0.999$ we found
\[
 \tfrac12(S_1+S_3)<F_{\rm NS}<\tfrac12(S_2+S_3).
\]
Thus $S_3$ is the closest of the three to the calculated drag
(figure~\ref{fig:accuracy}). Since $S_4-S_3=c_2R^2$, the errors of
$S_3$ and $S_4$ are equal when $F_{\rm NS}$ is midway between them.
In fact,
\begin{equation}
 S_3-F_{\rm NS}=-R^2\mathcal C_{\nsl},\qquad
 S_4-F_{\rm NS}=R^2(c_2-\mathcal C_{\nsl}).
 \label{eq:midpoint}
\end{equation}
The crossing occurs at $\mathcal C_{\nsl}=c_2/2$ (figure~\ref{fig:drag}(\textit{b})).
The bracket for this root was unchanged on three meshes and
on extrapolation from uniform flow at the outer boundary.
The minimum of $\chi_3$ in figure~\ref{fig:accuracy}(\textit{b})
occurs where $S_3-F_{\rm NS}$ changes sign. These comparisons
place the first equality of $e_3$ and $e_2$ at $R=1$, where
$S_3=S_2$ identically.

A different question is how far a prescribed accuracy is attained.
Let $R_j(\epsilon)$ be the first value at which $e_j/F=\epsilon$.
Interpolation between successive values gives
\[
 \begin{array}{c|cccc}
 \epsilon & R_3(\epsilon)&R_4(\epsilon)&R_5(\epsilon)&R_6(\epsilon)\\ \hline
 10^{-4}&0.03172&0.05220&0.09753&0.20006\\
 10^{-3}&0.13987&0.12383&0.20275&0.32512
 \end{array}
\]
Thus $S_4$ meets the more stringent tolerance over a longer interval
than $S_3$. The order is reversed for the larger tolerance.
In both comparisons the last constant at third order more than
doubles the interval of prescribed accuracy relative to $S_4$.

\input{numerical3}

\subsection{Comparison with earlier calculations and experiments}
For comparison with earlier work we use the Reynolds number based on the
diameter, $\Red=2Ua/\nu=2R$.
With $\rho_f$ denoting the fluid density, the drag coefficient
based on the projected area is
\begin{equation}
 C_D=\frac{D}{\tfrac12\rho_f U^2\pi a^2}
     =\frac{64}{\pi\Red}\,F .
 \label{eq:CD}
\end{equation}
The drag coefficient used by \citet{B61} and \citet{MK83} is
$16F/R$, so that their values have to be multiplied by $2/\pi$ to
give $C_D$ as defined in \eql{eq:CD}.

\begin{table}
\centering
\setlength{\tabcolsep}{4.5pt}
\begin{tabular}{@{}lcrrrr@{}}
\hline
 & & & \multicolumn{2}{c}{Present $C_D$} & \\
\cline{4-5}
Source & $\Red$ & Published $C_D$ & Oseenlet & Uniform flow & Difference (\%)\\
\hline
\citet{M66}, calculation & 1.50 & 17.2 & 15.97220 & 15.97233 & $-7.1$\\
                         & 2.00 & 13.6 & 12.47901 & 12.47915 & $-8.2$\\
\citet{RW71}, experiment & 5.06 & 6.22 & 5.997 & --- & $-3.6$\\
                         & 5.76 & 5.44 & 5.463 & --- & $+0.4$\\
\hline
\end{tabular}
\caption{Drag coefficients at the two smallest Reynolds numbers
tabulated for the disk in each investigation. The two present
calculations differ in the representation of the velocity and the
condition at the outer boundary. The percentage difference refers
to the Oseenlet calculation relative to the published value.}
\label{tab:finite}
\end{table}

For the first two entries in table~\ref{tab:finite} we repeated the
calculation with two different outer boundary conditions. With an
Oseenlet at the boundary, increasing the number of intervals in $t$
from 64 to 76 and $\Lambda$ from 1024 to 2048 changed $C_D$ by less
than $4\times10^{-7}$. In the second calculation we used Hermite
elements of degree eight and prescribed uniform flow at $s=\Lambda/R$.
On increasing $\Lambda$ from 384 to 768 in this calculation, the
larger of the two differences from the Oseenlet results fell from
$5.8\times10^{-4}$ to $1.4\times10^{-4}$ in $C_D$. The extra figures
show the sensitivity to the outer boundary.

The differences from the calculations of \citet{M66} are considerably
larger. In that work there were 20 mesh points along a radius of the
disk and the drag was obtained by integrating the square of the
vorticity. The available results do not establish the cause of the
discrepancy. The differences from the measurements of
\citet[table~2]{RW71} have opposite signs. \citet{SK08} studied the wake
of a disk of finite thickness for Reynolds numbers from 10 to 300.
All these Reynolds numbers are too large for an estimate of $c_2$
by the extrapolation used in figure~\ref{fig:drag}(\textit{a}).

\begin{figure}
\centering
\includegraphics[width=\linewidth]{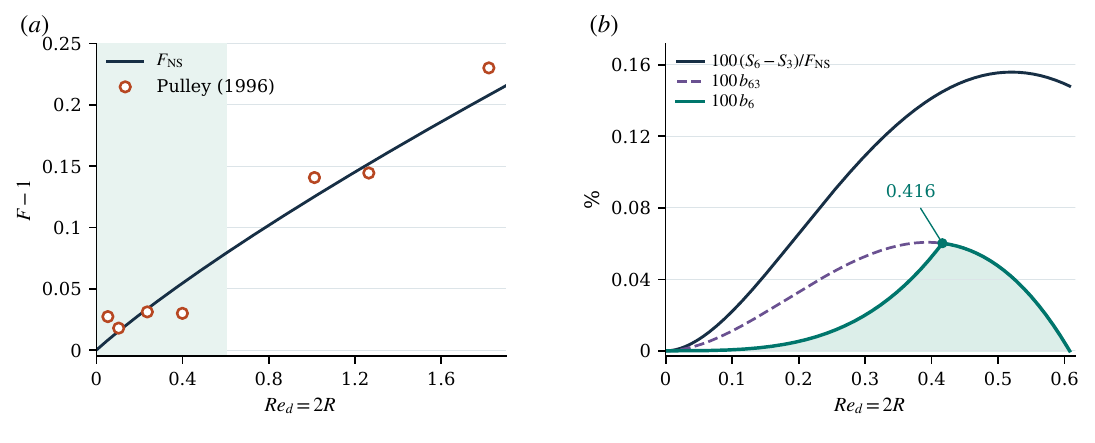}
\caption{(\textit{a}) Drag in excess of the Stokes value, in units of
the Stokes drag. Circles show the extrapolations of \citet{PulleyThesis96}
and the curve shows the numerical solution for a disk of zero thickness.
Shading marks $0<\Red<2R^*$. (\textit{b}) Separation of $S_6$ and
$S_3$ relative to the calculated drag and the tolerable changes in
drag for comparison with $S_3$ alone ($b_{63}$) and with all five
preceding partial sums ($b_6$), expressed as percentages. The dot
marks the maximum of $b_6$. Drawn with AI-assisted plotting code.}
\label{fig:diskexp}
\end{figure}

At smaller Reynolds numbers \citet{PHD96} measured the drag on disks
settling along the axis of a circular tube. Figure~\ref{fig:diskexp}%
(\textit{a}) shows all seven values $F_{\rm exp}$ extrapolated to
infinite tube diameter, read from \citet[figure~3.5]{PulleyThesis96}.
The disks were of finite thickness and had bevelled edges. At all
seven points the calculated drag is closer to the extrapolated value
than is the Stokes drag. The mean of $|F_{\rm NS}-F_{\rm exp}|/F_{\rm exp}$
is about $1.2\,\%$, compared with $7.7\,\%$ for Stokes flow.
The differences include the effects of the geometry of the disks
and of the extrapolation.

Four of the seven values lie in the interval $0<\Red<2R^*$.
At each of these four Reynolds numbers the discrepancy between the
extrapolated and calculated drags exceeds $|S_6-S_3|$. How accurately
would the drag have to be measured to distinguish the partial sums?
Put $M_{6j}=(S_6+S_j)/2$. In this interval
\[
 S_1<S_3<S_6<S_5<S_4<S_2 .
\]
Indeed, $S_1<S_3$ by \sect{sec:accuracy}, $p_6>0$ in \eql{eq:pj} and
$c_{2L}\ln R+c_2<0$. The other two inequalities follow from
$c_3<0$ and $\ln R<0$. Thus a measured drag is closer to $S_6$
than to any of its predecessors if and only if it lies strictly
between $M_{63}$ and $M_{65}$. For fixed $\Red$ we define
\[
 b_{63}=1-\frac{M_{63}}{F_{\rm NS}},\qquad
 b_6=\min\left(b_{63},\frac{M_{65}}{F_{\rm NS}}-1\right).
\]
A relative change in $F_{\rm NS}$ of magnitude less than $b_6$
leaves $S_6$ the closest partial sum. The largest value of $b_6$
on this interval is about $6.0\times10^{-4}$, at $\Red\simeq0.416$
(figure~\ref{fig:diskexp}\textit{b}), where the two distances are
equal. The available measurements allow a comparison of the total
drag but give no clear evidence of the gain in accuracy at third order.

\input{discussion}

\section{Conclusions}
\label{sec:conclusions}
We have determined the drag $D$ on an infinitely thin rigid circular
disk of radius $a$ held normal to a steady uniform flow of speed $U$
in an unbounded incompressible Newtonian fluid. There is no slip on
either face. With $\mu$ and $\nu$ the dynamic and kinematic viscosities
and $R=Ua/\nu$, we find, as $R\rightarrow0$,
\begin{equation}
 \frac{D}{16\mu Ua}
 =1+\frac{R}{\pi}
 +R^2\left(\frac{8}{5\pi^2}\ln R+c_2\right)
 +R^3\left(\frac{32}{5\pi^3}\ln R+c_3\right)+o(R^3),
 \label{eq:finaldrag}
\end{equation}
where
\begin{equation}
 c_2=\frac{19}{36}
 +\frac{1}{\pi^2}\left(\frac{8}{5}\gamma_E-\frac{13829}{1350}
 -\frac{286}{45}\ln 2-4\ln^2 2\right)
 +\frac{1}{\pi^4}\left(48+56\zeta(3)\right),
 \label{eq:finalc2}
\end{equation}
\begin{equation}
 \begin{aligned}
 c_3={}&\frac{35}{18\pi}
 +\frac{1}{\pi^3}\left(\frac{32}{5}\gamma_E-\frac{72398}{1575}
 -\frac{1264}{45}\ln2-16\ln^2 2+\frac{1024}{27}\Gamma\right)\\
 &+\frac{1}{\pi^5}\left(192+224\zeta(3)\right).
 \end{aligned}
 \label{eq:finalc3}
\end{equation}
Here $\gamma_E$ denotes Euler's constant, $\zeta$ the Riemann zeta
function and $\Gamma$ the integral for the sphere evaluated by
\citet{O26}. The excess dissipation determines $c_2$ from the first
velocity correction. The same integral over the Oseen region enters
the cubic terms of both drags when the Stokes resistances are equal.
The coefficient $c_{3,\sph}$ for a sphere enters $c_3$ with
multiplier $\kappa^3$, where $\kappa=8/(3\pi)$.

Take the sphere to have radius $\kappa a$.
At the same speed $U$ the two logarithms cancel on subtraction, giving
\begin{equation}
 \begin{aligned}
 \frac{D-D_{\sph}}{16\mu Ua}
 &=\delta c_2 R^2\left(1+\frac{4R}{\pi}\right)+K_* R^3+o(R^3),\\
 \delta c_2&=c_2-\frac{1}{\pi^2}\left(
 \frac85\gamma_E+\frac83\ln2-\frac{323}{225}+\frac85\ln\kappa\right),\\
 K_*&=\frac{1}{\pi^3}\left(\frac{32-9\pi^2}{54}\right).
 \end{aligned}
 \label{eq:finaldiff}
\end{equation}
Equation \eql{eq:finaldiff} follows from the difference of the work
integrals alone. It is independent of $c_{3,\sph}$ and hence of
$\Gamma$. The disk has the greater drag at small $R$. The leading difference
in dimensional forces is proportional to $U^3$. The distribution of
the force first enters through $\delta c_2$ and then through the two
moments in $K_*$. For $\ell_{j,i}=a_i\exp(c_{j,i}/c_{jL,i})$, the
length in the logarithm at order $j$ for body $i$, we have
\begin{equation}
 \ln\frac{(\ell_3/\ell_2)_{\rm d}}{(\ell_3/\ell_2)_{\sph}}
 =\frac{K_*}{c_{3L}}=\frac{5(32-9\pi^2)}{1728}.
 \label{eq:finalshape}
\end{equation}
If instead the same force $D$ is applied to the two bodies, then
\begin{equation}
 \frac{U_{\sph}}{U_{\rm d}}-1
 =\delta c_2\mathcal T^2+K_*\mathcal T^3+o(\mathcal T^3),
 \qquad \mathcal T=\frac{D}{16\mu\nu}.
 \label{eq:finalspeed}
\end{equation}
Thus the change in the ratio of the two lengths can be found from
the speeds alone. Convection by the disturbance reduces the magnitude
of both coefficients in \eql{eq:finalspeed} relative to the linear
Oseen approximation.

Equivalently, let $b(U)$ be the radius of a sphere which has the
same drag as the disk at speed $U$. With $U_{\rm d}=U$ and
$\mathcal T=R F(R)$ in \eql{eq:finalspeed}, we find
\[
 \frac{b(U)}{\kappa a}=\frac{U_{\sph}}{U_{\rm d}}
 =1+\delta c_2 R^2+\left(K_*+\frac{2}{\pi}\delta c_2\right)R^3
 +o(R^3).
\]
The first correction to the radius of the equivalent sphere is
positive and the next is negative. Both follow from the same
difference \eql{eq:finaldiff}, without evaluating the common integral
over the Oseen region.

The numerical comparisons for the disk place the first loss of
accuracy of $S_6$ relative to the best of its predecessors at
$R^*\simeq0.3037$. There the numerical drag lies midway between
$S_3$ and $S_6$. The sums themselves first coincide at
$R\simeq0.4715$. With a prescribed relative error of $10^{-4}$,
the estimated upper limit increases from $0.0522$ for $S_4$
to $0.2001$ for $S_6$.

\begin{bmhead}[Data availability.]
The supplementary material includes the calculated forces and
speeds, the values read from \citet[figure~3.5]{PulleyThesis96},
the programs for figures~\ref{fig:regions}--\ref{fig:speeds}
and tables~\ref{tab:fit3}--\ref{tab:checks}, and tests of the
integrals and extrapolations.
\end{bmhead}
\begin{bmhead}[Use of artificial intelligence.]
We used GPT-6.3 Astra (OpenAI) to assist in deriving and
verifying the expansions, preparing the symbolic, numerical and
plotting programs, and drafting and revising the text. The inputs
included the manuscript, the equations, the computed forces and
the cited literature. The figures were drawn from the analytical
expressions, numerical solutions and published experimental data
using the programs supplied.
\end{bmhead}
\begin{bmhead}[Declaration of interests.]
The authors report no conflict of interest.
\end{bmhead}

\begin{appen}
\ifreading
  \advance\abovedisplayskip by -0.5pt
  \advance\belowdisplayskip by -0.5pt
\fi
\ifreading
\makeatletter
\let\disk@contentsline\addcontentsline
\renewcommand{\addcontentsline}[3]{%
  \ifstrequal{#2}{section}%
    {\disk@contentsline{#1}{#2}{\appendixname~\thesection.\space\apphe@d}}%
    {\disk@contentsline{#1}{#2}{#3}}}
\makeatother
\fi
\patchcmd{\subsection}{\normalsize}{\footnotesize}{}{\PackageError{disk}{Appendix heading size}{}}
\patchcmd{\subsubsection}{\normalsize}{\footnotesize}{}{\PackageError{disk}{Appendix heading size}{}}
\renewcommand*{\theHsection}{appendix.\Alph{section}}
\renewcommand*{\theHequation}{\theHsection.\arabic{equation}}
\section{The limit of small Reynolds number in the work integral}
\label{app:limits}
\subsection{The force on the fluid and its Fourier transform}
The disk has two faces and an edge. The hypothesis of a closed
surface of class $C^2$ used, for example, by \citet[\S\,2.3]{S11}
in treating the exterior Oseen problem does not hold here. We give
the argument for the disk. Let $\HH=\dot H^1_\sigma(\RR^3)$ be
the completion of smooth solenoidal fields of compact support in the norm
\eql{eq:norm}, $\KK$ the corresponding closure for fields supported off
the closed disk, and $\prj$ the orthogonal projection onto $\KK^\perp$.
For the comparison with a sphere the closed ball replaces the disk.
The disturbance in the ball is $-\ve$, so that $\uu$ and its
vorticity vanish there.
Choose a smooth solenoidal $\vc\eta$ of compact support equal to $-\ve$
near the disk. No slip requires $\ww-\vc\eta\in\KK$, so that
$\prj\ww=\prj\vc\eta=\ww_0$. In \eql{eq:res}, $\vc g_R\in\KK^\perp$ represents
the work of the force exerted by the disk on the fluid.

For $\vc g\in\KK^\perp$ this work depends only on the velocity in a
neighbourhood of the disk. A transverse plane wave of amplitude $\vc a_\perp$
can there be replaced by
\[
 \curl\left\{\chi(\xx)\int_0^1 t(\vc a_\perp\times\xx)
             \ee^{-\ii t\qq\bcdot\xx}\dd t\right\},
\]
where $\chi$ is smooth, of compact support and equal to unity near the
disk. Expansion at small $q$, and estimation of the norm at arbitrary
$q$, give
\begin{equation}
 q^2\widehat{\vc g}=\Pi\vc F_g+O(q\|\vc g\|),\qquad
 \sup_{q>0}\frac{q^2|\widehat{\vc g}|}{(1+q)^2}\leqslant C\|\vc g\|.
 \label{eq:bounds}
\end{equation}
Here $\vc F_g$ is the resultant force, defined by constant test velocities
near the disk. For even $\vc g$ the first error is quadratic in $q$.
In $(\vc f,(\MR-I)\vc g)$, for $\vc f,\vc g\in\KK^\perp$, the imaginary
part of the multiplier times the two leading terms integrates to zero.
The radial integral of the real part of the multiplier of $\MR-I$ on
$0<q<1$ is $-R|c|\arctan(1/(R|c|))$. Every remaining product on that
interval contains an extra factor $q$, which permits division by $R$
and passage to the limit uniformly on the two unit balls. For $q>1$ this
follows directly from the multiplier. Thus
$\mathcal A_R=\prj\MR|_{\KK^\perp}=I+R\Aone+o(R)$ in operator norm.

\subsection{The branch issuing from Stokes flow}
Adjoin to the norm of $\HH$ the essential supremum in \eql{eq:bounds}
and denote the resulting space by $\mathcal X$. For $0<\epsilon\leqslant1$
the integrals of $|\widehat{\vc f}|^{4/3}$ below and above $\epsilon$
are bounded by $C\epsilon^{1/3}\|\vc f\|_{\mathcal X}^{4/3}$ and
$C\epsilon^{-1/3}\|\vc f\|^{4/3}$, respectively, the latter by
H\"older's inequality. Taking
$\epsilon=(\|\vc f\|/\|\vc f\|_{\mathcal X})^2$ for $\vc f\ne0$
and applying the Hausdorff--Young inequality gives
\[
 \|\vc f\|_4^2\leqslant C\|\vc f\|\,\|\vc f\|_{\mathcal X}.
\]
Also $|m_R-1|\leqslant\min(1,R/q)$ for the multiplier $m_R$ of $\MR$.
For $q<1$ the contribution to $\|(\MR-I)\vc f\|^2$ is bounded by
$C\|\vc f\|_{\mathcal X}^2\int_0^1\min(1,R^2/q^2)\dd q$ and for $q>1$
by $R^2\|\vc f\|^2$. Thus, with the operators in \eql{eq:operators3},
\begin{equation}
 \|(\MR-I)\vc f\|+
 \|(\mathcal K_R-I+\prj)\vc f\|\leqslant C\sqrt R\|\vc f\|_{\mathcal X}.
 \label{eq:multbound}
\end{equation}
For the second estimate use $\mathcal A_R^{-1}=I+O(R)$ on $\KK^\perp$
and $\|\prj\vc f\|_{\mathcal X}\leqslant C\|\vc f\|$ by \eql{eq:bounds}.
Both $\MR$ and $\mathcal K_R$ are uniformly bounded on $\mathcal X$.

The bilinear map $\Bilin$ in \eql{eq:tri} is bounded from
$\mathcal X\times\mathcal X$ to $\mathcal X$. Its Dirichlet norm
is at most $\|\,|\vc f||\vc g|\,\|_2$ for arguments $\vc f,\vc g$.
For the Fourier bound at small $q$ the convolution of two singularities
$q^{-2}$ is $O(q^{-1})$ by scaling. For $q>1/2$ use the $L^1$ bound on
each ball of radius $1/4$ about a singularity and the supremum bound
on the other factor, and apply Schwarz's inequality elsewhere.
Consequently the map
\[
 \vc f\longmapsto \vlin+R\mathcal K_R \Bilin(\vc f,\vc f)
\]
takes a fixed ball of radius $M_{\rm ball}>2\sup_{0<R<R_{\rm loc}}\|\vlin\|_{\mathcal X}$
into itself for sufficiently small $R$ and has Lipschitz constant
at most $2CRM_{\rm ball}$. Here $R_{\rm loc}$ is chosen so that $\mathcal A_R$ has
a uniformly bounded inverse. This specifies the solution used throughout.
Uniqueness is required only in this ball. We have
$\ww=\MR\ww_0+O_{\mathcal X}(R)$, $\ww\rightarrow\ww_0$ in $\HH$ and
$L^4$, and, on projecting \eql{eq:res},
\[
 (\vc g_R-\ww_0)/R\longrightarrow \prj\NN(\ww_0)-\Aone\ww_0
 \quad\hbox{in }\HH .
\]
Since $\ww_0-\SSS\in L^2$ and $\MR$ tends strongly to $I$ in
$\HH$, this proves the limits in \eql{eq:B}.

\subsection{Estimates for the work integral}
The fields $\ww,\vlin,\vnl,\vz_R,\vc t_R$ in \sect{sec:cubic} are
uniformly bounded in $\mathcal X$ by the preceding bounds and their
expressions in terms of $\Bilin$. To estimate a product with either
$\vc f_1=\ww_0$ or $\vc f_1=\vz$, we use
\[
 \|\,|\vc f_1||\vc f|\,\|_2\leqslant C\|\vc f\|.
\]
Indeed $\vc f_1\in L^3$ on a fixed ball, where $\|\vc f\|_6\leqslant C\|\vc f\|$.
Outside the ball $\vc f_1=O(r^{-1})$ and Hardy's inequality applies.
For $\vz$ this decay follows from \eql{eq:Zfar}, since $\prj\ZZ$ is due to
an odd distribution of force with zero resultant. By \eql{eq:multbound} both $\ww-\ww_0$
and $\vlin-\ww_0$ are $O(\sqrt R)$ in $\HH$ and hence $O(R^{1/4})$
in $L^4$. In expanding $\Bilin(\ww,\ww)-\Bilin(\ww_0,\ww_0)$ the mixed
products are therefore $O(\sqrt R)$ in $L^2$, as is the square
of the change. The same holds for $\vlin$. Applying \eql{eq:multbound}
to $\ZZ$ gives
\[
 \|\vnl-\vz\|+\|\vz_R-\vz\|=O(\sqrt R).
\]
In particular $\|\vnl-\vz\|_4=O(R^{1/4})$. Repeating the product
estimate for $\Bilin(\vlin,\vnl)-\Bilin(\ww_0,\vz)$, and applying
\eql{eq:multbound} to $\Bilin(\ww_0,\vz)$, gives
$\|\vc t_R-\vc t_0\|=O(\sqrt R)$ as used in \eql{eq:four}.

In taking the scalar product of \eql{eq:res} with $\ww$ after inversion
of $\MR$, the term in $\partial_x\ww$ vanishes by skew symmetry
since $\partial_x\ww\in\dot H^{-1}$. A smooth cut-off at $L_0$ bounds the
flux due to the quadratic term by
$CL_0^{-1/4}\|\ww\|_4^3$. Thus
$(\vc g_R,\ww)=(\vc g_R,\vc\eta)=\|\ww\|^2$, as used in \eql{eq:square}.
Finally, only the odd part of $\vc b_R$ enters $(\WR,\vc b_R)$.
Its transform is uniformly $O(q^{-1})$ at zero by \eql{eq:bounds} and
evenness of $\ww_0$. Since $|\widehat{\WR}|\leqslant Cq^{-3}$, the part
$q<\epsilon$ is $O(\epsilon)$. Away from zero strong convergence permits
replacement of $\vc b_R$ by $\vc b$. The limit quoted before
\eql{eq:balance} follows from $|\nabla\WR|\leqslant C/r$ and
$\om_{b_{\oddpart}}=O(r^{-3})$ by \eql{eq:V}, \eql{eq:Zfar} and \eql{eq:LP}.

\subsection{Dependence of the force on the speed}
\label{sec:monotone}
For the inversion in \sect{sec:force} we need only the first change
in the slope of the drag law. For either body use $a$ as unit of
length and write a dot for $R\,\mathrm d/\mathrm dR$. For $R>0$
the multiplier is differentiable in operator norm and
$|\dot m_R|\leqslant|m_R-1|$. Also
$\mathrm d\mathcal A_R/\mathrm dR\rightarrow \Aone$ in operator norm.
Indeed the leading radial integral following \eql{eq:bounds} can
be differentiated explicitly. The factor $q$ in the other terms
for $q<1$ absorbs the bound $1/q$ for the differentiated multiplier.
Since $D_{\rm lin}=(\ww_0,\mathcal A_R^{-1}\ww_0)$ we have
$D_{\rm lin}'\rightarrow-(\ww_0,\Aone\ww_0)=d_0\lambda$ by the first
correction to $\gos$ in appendix~\ref{app:outer3}.

Differentiation of the fixed point equation is permissible for $R>0$
since the derivative of the map with respect to the field has norm
less than one. Thus $\dot{\ww}$ and $\dot{\vnl}$ are bounded in
$\mathcal X$, and $\|\dot{\vlin}\|=O(\sqrt R)$ by the proof of
\eql{eq:multbound}. From the exact identity preceding \eql{eq:four},
$d_0\dot{\mathcal F}_i-\dot D_{\rm lin}=O(R^{3/2})$. Consequently
\[
 \frac{\mathrm d}{\mathrm dR}\{R\mathcal F_i(R)\}=1+2\lambda R+o(R).
\]
Both drag laws are therefore locally invertible at small positive
speeds. No differentiation of an asymptotic remainder is needed.

\section{The no-slip condition and the work at the edge}
\label{app:edge}
The transforms $a_h,c_h$ are square integrable, so that $(F_h/y)\ep$ and
$\vc\Psi_G$ have finite Dirichlet integrals in the half-space. As the edge of the disk
is approached, $H$ is asymptotic to twice the distance from it.
The gradient of $P$ satisfies $|\nabla P|\leqslant C(1+|\ln H|)/\sqrt H$. Hence $\vc\Psi_V$ is locally
in $H^1$, and \eql{eq:LP} with the area element in \sect{sec:eval}
gives $\nabla^2\vc\Psi_V\in L^2_{\rm loc}$. Odd reflection of its zero
trace on the plane gives $\vc\Psi_V\in H^2_{\rm loc}$ across the plane.
To apply Green's identity one may first use
$\partial_x\vc\Psi_G(x+\epsilon_x,y)$, $\epsilon_x>0$, with a smooth cut-off
on $\vc\Psi_V$ at large distance. By the Poisson representation the
harmonic field converges in $L^2$ and its trace in $H^{-1/2}$ as
$\epsilon_x\rightarrow0$. The trace of $\partial_x\vc\Psi_G$ belongs to $H^{-1/2}$
and is supported on the closed disk. Write this trace as $\vc h$ and
let $\vc h_\alpha$ be its push-forward under $\vc y\mapsto\alpha\vc y$
in the plane, $0<\alpha<1$. Dilation is strongly continuous on
$H^{-1/2}$ by density, so $\vc h_\alpha\rightarrow\vc h$ as
$\alpha\rightarrow1$. At fixed $\alpha$ smooth $\vc h_\alpha$ with
a mollifier of radius less than $1-\alpha$. The result pairs to zero
with the $H^{1/2}$ trace of $\partial_x\vc\Psi_V$, which vanishes in the
open disk. Letting the mollifier radius tend to zero first proves
the same for $\vc h$. This argument on either face requires no value of
$\partial_x\vc\Psi_V$ at the edge. There is no line contribution to
\eql{eq:Eh}.

To enforce the boundary condition in the space $\KK$, first dilate
the transverse dimensions of $\vc\Psi$ by $1+\epsilon$. The potential
and its normal derivative now have zero traces on a larger disk.
Take a smooth transverse cut-off equal to one near the original disk
and supported inside the larger disk. For the potential $\vc P$ so
localised and $S_{b_{\rm cut}}=\{|x|<b_{\rm cut}\}$, integration along normals on both
sides gives
\[
 b_{\rm cut}^{-2}\|\vc P\|_{L^2(S_{b_{\rm cut}})}+
 b_{\rm cut}^{-1}\|\nabla\vc P\|_{L^2(S_{b_{\rm cut}})}
 \leqslant C\sum_{i,j}\|\partial_i\partial_j\vc P\|_{L^2(S_{b_{\rm cut}})}=o(1).
\]
Thus cutting out $|x|<b_{\rm cut}/2$ with a smooth transition in $S_{b_{\rm cut}}$ costs
$o(1)$ in $H^2$ at fixed $\epsilon$. Smoothing away from the disk
and then letting $\epsilon\rightarrow0$ gives the desired local
approximation on taking the curl. The same argument applies to the
potential $(\psi_0/y)\ep$ of the Stokes flow. At infinity
$F_h=O(r^{-2})$ and $G_h=O(r^{-1})$ by the compact first trace and
$c_h(k)=O(k)$ at zero. The difference $\vc V_{\rm diff}$ between the constructed
velocity and the odd part of the local limit consequently belongs to
$\HH$, vanishes on the disk and satisfies the homogeneous Stokes equations.
Cutting off its stream function in $L_0<r<2L_0$ costs at most
$C\int_{L_0<r<2L_0}(|\nabla\vc V_{\rm diff}|^2+|\vc V_{\rm diff}|^2/L_0^2)\vol=o(1)$ in squared
norm, by Hardy's inequality on each hemisphere and $\vc V_{\rm diff}\in L^6$.
Testing by the difference gives $\|\vc V_{\rm diff}\|=0$.

\subsection{The shear on the faces and the contribution of the rim}
Let $\tau(y)=\omega_{V,\varphi}(0^+,y)$ and $t=\sqrt{1-y^2}$.
No slip makes this vorticity equal to $\partial_x V_y$ there.
Put
\[
 B_\sigma(t)=\int_y^1\frac{\sigma(u)\dd u}{\sqrt{u^2-y^2}},
 \qquad M_0=M_{\rm p}(0),\qquad m_j=\int_0^1u^j\sigma(u)\dd u .
\]
The normal derivative following \eql{eq:abel} and \eql{eq:LP} give
\[
 \tau(y)=\frac y t g_\tau(t),\qquad
 g_\tau=-\frac{4M_0}{\pi^2}+\frac{2t}{\pi(1+t)}+2B_\sigma'(t).
\]
In $B_\sigma$ put $u^2=1-t^2\sin^2 v$ and use
$\arccos z/\sqrt{1-z^2}=\int_0^{\pi/2}(1+z\sin w)^{-1}\dd w$.
With $b=\sin v\sin w$ this yields
\[
 \pi^3g_\tau=48-6\pi^2+\frac{2\pi^2 t}{1+t}
       +16\int_0^{\pi/2}\!\int_0^{\pi/2}\frac{b\dd v\dd w}{(1+tb)^2}.
\]
In particular $g_\tau(0)=C_\tau=(64-6\pi^2)/\pi^3$. The shear is
positive and increases towards the rim. Indeed, differentiation
and $b\leqslant1$ give
\[
 \pi^3(g_\tau-tg_\tau')\geqslant48-6\pi^2+
 \frac{2\pi^2t^2}{(1+t)^2}+\frac{16(1+3t)}{(1+t)^3}
 \geqslant56-11\pi^2/2>0 .
\]
The middle expression decreases on $[0,1]$. Hence $g_\tau/t$
decreases with $t$ and is positive at $t=1$.

The moment of this shear gives a second evaluation of
\eql{eq:strainintegral}. Integrating the derivative of $B_\sigma$
by parts and reversing the two integrations gives
\[
 \int_0^1 y^2\tau(y)\dd y
 =-\frac{8M_0}{3\pi^2}+\frac1{3\pi}+4m_1=\frac1{3\pi},
 \qquad m_1=\frac{\pi^2-8}{\pi^3}.
\]
Indeed $M_0=3\pi^2m_1/2$. By reciprocity between $\VV$ and $\vc W$,
the integral $I_{\rm str,d}$ equals the work of the traction of $\VV$
on $\vc W$ with the normal directed out of the fluid. On either
face the tangential components are $-\tau$ and $-y/2$, respectively.
Thus $I_{\rm str,d}=2\pi\int_0^1 y^2\tau(y)\dd y=2/3$. The far
boundary term is $O(1/r)$. The identity can be used in weak form
by the approximation above. Equivalently, a cut-off in a tube of
radius $\epsilon$ incurs a term bounded by a constant times the
local $L^2$ norm of the stress of $\VV$, since $\vc W$ is bounded.
The pressure is locally square integrable on the two half-neighbourhoods
by testing the Stokes equation with a right inverse of divergence
there. For the other term use the zero trace of $\VV$ to bound its
$L^2$ norm in the tube by $C\epsilon$ times the norm of its gradient.

A spherical cut passing through the edge requires care. In
\eql{eq:sigma} separate $8u/\pi^3$ from the density. Its contribution
to $-2\partial_xG_h/y$ is $16te/(\pi^3 yH)$, by the harmonic
function $X_h$ below. The remainder vanishes as $\sqrt{1-u}$.
In the differentiated kernel
$\operatorname{Im}\{(x-\ii u)^2+y^2\}^{-3/2}$ one may integrate by
parts once near $u=1$. The remaining integral is bounded by a
constant times $1+|\ln H|$ by splitting at $1-u=O(H)$.
Combining with \eql{eq:LP} gives
$\omega_{V,\varphi}=C_\tau t/H+O(1+|\ln H|)$.
On $r=L$ write $\epsilon=L^2-1$. As $H^2=\epsilon^2+4L^2\eta^2$
and $2t^2=H-\epsilon$,
\[
 \int_0^1\frac{t^2}{H^2}\dd\eta
 =\frac1{4L}\left\{\operatorname{arsinh}\frac{2L}{|\epsilon|}
 -\operatorname{sgn}(\epsilon)\arctan\frac{2L}{|\epsilon|}\right\}.
\]
All remaining terms in the square have an integrable majorant
$C\eta^{-1/2}(1+|\ln\eta|^2)$ near the equator. Thus $\mathcal I$
in \sect{sec:comparison} is continuous at $L=1$, although
$\mathcal I'(1\pm d)=(\pi C_\tau^2/16)\ln(1/d)+O(1)$ as $d\to0^+$.

\section{The dissipation due to the particular integral}
\label{app:integrals}
We give here the details of the evaluation of $V_{\rm p},Q_{\rm p}$ and $Y_{\rm p}$ in \eql{eq:Ep}.
Let $T_{nj}$ be the finite part of $\int_\epsilon^{\pi/2}\beta^j\cot^n\beta\dd\beta$.
For $n\geqslant2$, integration by parts gives
\begin{equation}
 T_{nj}=\frac{[\epsilon^0](\epsilon^j\cot^{n-1}\epsilon)+jT_{n-1,j-1}}{n-1}
          -T_{n-2,j} ,
 \label{eq:T}
\end{equation}
where $[\epsilon^0]$ selects the constant term and the term with $j-1$
is absent when $j=0$. In applying \eql{eq:T} to $I_{\rm p}M_{\rm p}^2-2J_{\rm p}M_{\rm p}$ it is useful to collect the
end-point terms before taking the finite part. With $s=\cot\beta$,
each power $\alpha_j(\beta)s^j$, $j\geqslant2$, may be removed in turn,
starting with the highest, by subtracting the total derivative of
$-\alpha_j(\beta)s^{j-1}/(j-1)$. Denoting the sum of the primitives by
$B_{\rm p}$, we obtain
\[
 \begin{aligned}
 I_{\rm p}M_{\rm p}^2-2J_{\rm p}M_{\rm p}={}&\frac{\mathrm d B_{\rm p}}{\mathrm d\beta}
  +\left(\frac{22\beta}{45}-\frac{2\pi}5\right)\cot\beta
  +\frac52\beta^2+\left(\frac{20}\pi-\frac{25\pi}6\right)\beta\\
  &-\frac{1909}{180}+\frac{24}{\pi^2}+\frac{29\pi^2}{24}.
 \end{aligned}
\]
Here $B_{\rm p}(\pi/2)=0$ and
$B_{\rm p}(\epsilon)=-\pi^2/(30\epsilon)+19\pi/675+O(\epsilon)$.
The constant $19\pi/675$ must be retained. The only integrals
involving $\cot\beta$ which remain are $T_{10}=0$ and
$T_{11}=\pi\ln 2/2$, giving $V_{\rm p}$ in \eql{eq:values}.

For the two other integrals use
$q_0=\int_0^1(\mathbf 1_{\xi<t}-t)s\dd\xi/(s^2+\xi^2)$.
On squaring and integrating first with respect to $s$, the kernel is
$\pi/\{2(\xi+\xi^{\prime})\}$ for $Q_{\rm p}$, and the same divided by
$(1+\xi)(1+\xi^{\prime})$ for $Y_{\rm p}$, by partial fractions. Integration over the
unit square in the first case, and over $t$ in the second, gives
\begin{equation}
 \begin{aligned}
 Q_{\rm p}/\pi&=\int_0^1\left(\frac{t}{1-t}\ln\frac{2}{1+t}
                  +\frac{t^2\ln t}{1-t^2}\right)\dd t,\\
 Y_{\rm p}/\pi&=\int_0^1\int_0^\xi
       \frac{1/3-\xi+(\xi^2+(\xi^{\prime})^2)/2}
            {(1+\xi)(1+\xi^{\prime})(\xi+\xi^{\prime})}\dd\xi^{\prime}\dd\xi .
 \end{aligned}
 \label{eq:QY}
\end{equation}
The inner integral in the second line is
\[
 \frac{\xi}{2(1+\xi)}+\frac12\ln(1+\xi)-\ln 2+
 \left\{\frac7{6(1+\xi)}+\frac1{6(1-\xi)}\right\}
                  \{\ln 2-\ln(1+\xi)\}.
\]
The integral of $\{\ln 2-\ln(1+\xi)\}/(1-\xi)$ is thus required
in both calculations. Putting $v=(1-\xi)/2$ gives
$-\int_0^{1/2}v^{-1}\ln(1-v)\dd v=\pi^2/12-\ln^2 2/2$.
The remaining integrals follow on resolving $1/(1-t^2)$ into partial
fractions and using $\int_0^1t^j\ln t\dd t=-(j+1)^{-2}$.

An alternative verification of the angular integration is obtained
by setting $z=(1-t)/(1+t)$ and taking the imaginary part of the
power series for $\ln(1+z\ee^{-2\ii\beta})$. This gives
\[
 q_0(\cot\beta,t)=\sum_{j=1}^\infty
   \frac{(-1)^{j+1}}j(1-t-z^j)\sin(2j\beta).
\]
Squaring and integrating in $\beta$ gives
$\pi\sum_{j\geqslant1}(1-t-z^j)^2/(4j^2)$.
Integration over $t$ gives $Y_{\rm p}$, while the sum in
\eql{eq:values} is $Q_{\rm p}+Y_{\rm p}=\pi(\ln2-\pi^2/18)/2$.

\subsection{Changing the particular integral}
Matching in \S\,4.1 fixes only one combination of the two constants.
Put $X_h=e(s-D_s\beta)$. Direct differentiation gives
$\LL X_h=0$, $\partial_x X_h=2te/H$ and $\LL(xX_h)=4te/H$.
For any real $b$ the replacements
\[
 P\mapsto P+b xX_h/\pi^2,\qquad G_h\mapsto G_h-bX_h/\pi^2
\]
leave $\psi$ unchanged. They send $M_{\rm p}$ to $M_{\rm p}+b$ and
$\sigma$ to $\sigma+2bu/\pi^2$, since $X_h=-\pi y^2/2$ on the disk.
Consequently the increase in $E_{\rm h}$ is
$16m_1 b+16b^2/(3\pi^2)$. The same change in $E_{\rm p}$ follows
independently on integrating the square in \eql{eq:Ep}. Indeed,
\[
 \int_0^{\pi/2}I_{\rm p}\dd\beta=\frac\pi{12},\qquad
 \int_0^{\pi/2}(I_{\rm p}M_{\rm p}-J_{\rm p})\dd\beta=\frac{\pi M_0}{12}.
\]
The first follows by interchanging the $s,t$ integrals, the second
by the recurrence \eql{eq:T}. Thus
\[
 V_{\rm p}(b)=\frac{11\pi}{5400}(83+120\ln2)+\frac{\pi}{12}(M_0+b)^2 .
\]
At $b=-M_0$ both squares are minimised, the first moment of
the transformed density vanishes and $\LL P$ for the new particular
integral is bounded at the rim. The physical edge singularity is
unchanged.

There is also an error identity for approximating the density with
$P$ fixed. Let $\vc H_\sigma=2\partial_x\vc\Psi_G$ and replace
$\sigma$ by a smooth trial density $p$ in this harmonic term alone.
Green's identity used in \sect{sec:eval} holds also with
$\vc H_p-\vc H_\sigma$ as the test field. It follows that
\[
 \FP\int\left|\frac{\LL P}{y}\ep+\vc H_p\right|^2\vol
 =E+4\pi^2\int_0^1(p-\sigma)^2\dd u .
\]
Here the fields in $x>0$ are reflected to the other half-space as
in \eql{eq:Eh}. The formula extends by density in the last integral.
In particular the best odd polynomial of degree $2N-1$ is the
orthogonal projection onto $P_1,P_3,\ldots,P_{2N-1}$, where $P_j$
here denotes a Legendre polynomial. The squared error is bounded by
\[
 \frac{D_\sigma-\sum_{j<N}d_j(4j+3)b_j^2}{d_N},\quad
 b_j=\int_0^1\sigma P_{2j+1}\dd u,\quad d_j=(2j+1)(2j+2)+\tfrac12 ,
\]
since integration by parts in the Legendre equation gives
$\sum_{j\geqslant0}d_j(4j+3)b_j^2
=\int_0^1\{(1-u^2)\sigma'^2+\sigma^2/2\}\dd u=D_\sigma$.
From \eql{eq:sigma} the latter integral is
$(8/\pi^3)^2\{(\pi^2/4)(2\ln2-1)-1/2\}$.

\subsection{Finite outer radii}
To quantify the change of surface in \eql{eq:Ep}, the radial density
at fixed $t$ is $(16/\pi)t^2e\{1-12/(\pi s)+O(s^{-2})\}$.
Integrating from $\sqrt{L^2-e}$ to $L$ gives
\[
 E_{{\rm p},s}(L)-E_{{\rm p},r}(L)
 =\frac{64}{105\pi L}\left(1-\frac{12}{\pi L}\right)+O(L^{-3}).
\]
Here the subscripts denote the coordinate held fixed on the outer
surface. With $\beta=\epsilon$ the radius $s=\cot\epsilon$ differs
from $1/\epsilon$ by $O(\epsilon)$, so neither change adds a constant.

For a common spherical cut, let $E(L)$ denote the expression in
braces in \eql{eq:balance} and use the same subtractions for
$E_{{\rm p},r}(L)$. Expanding the differentiated kernel in
appendix~\ref{app:edge} gives
$H_{\sigma,\varphi}=-6m_1\eta n/r^3+O(r^{-5})$.
Thus the part of the Green identity still outside the ball gives
\[
 E(L)-E_{{\rm p},r}(L)+E_{\rm h}
 =\frac{32\pi h m_1}{5L}-\frac{48\pi h^2m_1}{5L^2}+O(L^{-3}).
\]
For the full field, use $s^2=r^2-e$, $st=r\eta$ in \eql{eq:LP}
and add the harmonic contribution. With $T=\eta^2$ the result is
\[
 \begin{aligned}
 \frac{\omega_{V,\varphi}}{\eta n}
 &=-\frac h r+\frac{3h^2}{r^2}-\frac{5(1-T)}{\pi r^3}
   +\frac{4(5-9T)}{\pi^2 r^4}\\
 &\quad+\frac1{r^5}\left\{-\frac{63T^2-77T+18}{4\pi}
                    +\frac{64(7T-3)}{9\pi^3}\right\}+O(r^{-6}).
 \end{aligned}
\]
In particular $E-E(L)=\{384/(5\pi^3)+128/(21\pi)\}/L+O(L^{-2})$.
Squaring, integrating in angle and using the finite-radius formula
following \eql{eq:Esph} yields
\[
 \begin{aligned}
 \delta c_2-\mathcal I(L)
 &=\frac{8(15\pi^2-56)}{315\pi^3L}
 -\frac{8(513\pi^2-1960)}{2835\pi^4L^2}\\
 &\qquad+\frac{4(75\pi^4+864\pi^2-4480)}{2835\pi^5 L^3}
 +O(L^{-4}).
 \end{aligned}
\]
\input{limits3}
\input{checks}
\end{appen}
\ifreading\pdfbookmark[1]{References}{diskreferences}\fi
\bibliographystyle{jfm}
\bibliography{references}
\end{document}

%% file: cubic.tex
\section{The drag on the disk to third order}
\label{sec:cubic}
The comparison just made serves a further purpose. At the next order
the mutual convection of the first two Oseen disturbances contributes
to the drag. For the sphere this contribution involves an integral over
the whole of the outer region, including the wake \citep{O26}. If we
keep the Stokes drag fixed and change the shape of the body, how much
of the integral has to be calculated afresh?

\subsection{A reciprocal relation with the linear Oseen flow}
We retain convection by the uniform stream in the auxiliary
problem. Convection by the disturbance then appears as a volume
force. Reciprocity will express its contribution to the drag in
terms of a velocity whose behaviour in the wake is known.
In the following calculation the unit of length is the radius of the
disk for \emph{both} bodies. We distinguish the two drag functions
in these units by writing
\[
 \mathcal F_{\rm d}(R)=F(R),\qquad
 \mathcal F_{\sph}(R)=F_{\sph}(\kappa R).
\]
Here $F_{\sph}$ is the drag divided by its Stokes value as a
function of the Reynolds number based on the sphere radius.
We use $i=\mathrm d,\sph$ to specify the body, omitting the index
on fields when the argument applies to both. In particular $d_0=16$, $h=2/\pi$ and we
write $\lambda=h/2$. All volume integrals extend over the whole
space, with $\ww=-\ve$ inside the sphere. Denote by $\vlin$ the
disturbance in the solution of
the linear Oseen equations with the actual boundary condition on the
body. Its reflection $\vlin^-(\xx)=\vlin(-\xx)$ satisfies the adjoint
equations, since reflection changes the sign of $\partial_x$.
The components are Cartesian, as in \eql{eq:W}. Put
$\vlin_{\mathrm{o}}=(\vlin-\vlin^-)/2$,
$\vlin_{\mathrm{e}}=(\vlin+\vlin^-)/2$ and introduce
\[
 \Bilin(\vc b,\vc c)=-\tfrac12(-\nabla^2)^{-1}\Pi
       \Div(\vc b\vc c+\vc c\vc b).
\]
By integration by parts the work of this force is
\begin{equation}
 J(\vc a;\vc b,\vc c)=(\vc a,\Bilin(\vc b,\vc c))
 =\tfrac12\int\partial_j a_i(b_ic_j+c_ib_j)\vol ,
 \qquad \Bilin(\ww,\ww)=-\NN(\ww).
 \label{eq:tri}
\end{equation}
Integration of a divergence gives
$J(\vc a;\vc b,\vc c)+J(\vc b;\vc c,\vc a)+J(\vc c;\vc a,\vc b)=0$,
in particular $J(\ww;\ww,\ww)=0$. Let $D_{\rm lin}$ denote the
Oseen drag in units of $\mu Ua$. Test the equation for $\ww-\vlin$
by $\vlin^-$. The adjoint surface load does no work on the difference,
which vanishes on the body. The remaining work is
$d_0\mathcal F_i-D_{\rm lin}+RJ(\vlin^-;\ww,\ww)=0$.
It follows that
\begin{equation}
 d_0\mathcal F_i=D_{\rm lin}-RJ(\vlin^-;\ww,\ww)=D_{\rm lin}+RJ(\ww-\vlin^-;\ww,\ww).
 \label{eq:recip}
\end{equation}
Thus $D_{\rm lin}/d_0$ is the Oseen approximation to $\mathcal F_i$.

The projection $\Pi$ removes gradients. A second projection, $\prj$,
imposes the boundary condition. It takes a velocity into the Stokes
field with the same trace on the body (appendix~\ref{app:limits}).
Thus $\mathcal A_R$ below gives the projected response to a load,
its inverse finds the load from the trace, and $\mathcal K_R$ removes
the trace from the response to a volume force. Put
\begin{equation}
 \mathcal A_R=\prj\MR|_{\KK^\perp},\quad
 \mathcal K_R=\MR-\MR\mathcal A_R^{-1}\prj\MR,\quad
 \gos=\mathcal A_R^{-1}\ww_0,\quad \vlin=\MR\gos .
 \label{eq:operators3}
\end{equation}
Then $D_{\rm lin}=(\ww_0,\gos)$. The fields $\vc g_R$ and $\gos$ represent
the force distributions in the Navier--Stokes and Oseen problems,
respectively. Applying $\prj$ to \eql{eq:res} and using $\prj\ww=\ww_0$
gives
\[
 \vc g_R-\gos=R\mathcal A_R^{-1}\prj\MR\NN(\ww).
\]
Taking the product with $\ww_0$ and using
$\MR^*=\mathcal L_{-R}$ gives \eql{eq:recip} again.
Elimination of $\vc g_R$ gives
$\ww=\vlin+R\mathcal K_R \Bilin(\ww,\ww)$.
Write $\vnl=(\ww-\vlin)/R=\mathcal K_R \Bilin(\ww,\ww)$. For
$\vc j=\mathcal K_R\vc f$ we have $\prj\vc j=0$ and
$(I+R\Ldr)\vc j-\vc f\in\KK^\perp$, where $\Ldr=(-\nabla^2)^{-1}\partial_x$.
Taking the scalar product with $\vc j$ and using the skew symmetry
of $\Ldr$ gives $(\vc j,\vc f)=\|\vc j\|^2$. Since
$\ww-\vlin^-=2\vlin_{\mathrm{o}}+R\vnl$, \eql{eq:recip} now gives the exact relation
\[
 d_0\mathcal F_i=D_{\rm lin}+2R J(\vlin_{\mathrm{o}};\ww,\ww)+R^2\|\vnl\|^2 .
\]
There has been no expansion in $R$ so far. The two terms added
to $D_{\rm lin}$ are the work against the odd part of the linear
velocity and the dissipation of the difference between the two flows.
The identities $\mathcal K_R^*=\mathcal K_{-R}$ and
$\mathcal K_R^*\vlin=\vlin_{\rm o}$ give the same separation directly.
For the latter, apply $I-R\Ldr$ to $(\vlin-\vlin^-)/2$ modulo
$\KK^\perp$ and use the zero trace of the difference.

Put $\ZZ_R=\Bilin(\vlin,\vlin)$, $\vz_R=\mathcal K_R\ZZ_R$ and $\vz=(I-\prj)\ZZ$.
In particular $\vz_R$ is the solution with zero boundary velocity
of the Oseen problem forced by $-\Div(\vlin\vlin)$.
Substitute $\ww=\vlin+R\vnl$ into $\Bilin(\ww,\ww)$ and set
$\vc t_R=(\vnl-\vz_R)/R$. Then
\[
 \vc t_R=\mathcal K_R\{2\Bilin(\vlin,\vnl)+R\Bilin(\vnl,\vnl)\},
 \qquad \vc t_0=2(I-\prj)\Bilin(\ww_0,\vz).
\]
Appendix~\ref{app:limits} gives
$\|\vnl-\vz\|+\|\vz_R-\vz\|+\|\vc t_R-\vc t_0\|=O(\sqrt R)$.
The projection commutes with reflection. Thus $\vz$ is odd and
$\vc t_0$ even, so that
\[
 \|\vnl\|^2-\|\vz_R\|^2
 =R(\vnl+\vz_R,\vc t_R)=O(R^{3/2}).
\]
Indeed the term of order one in the product is $2(\vz,\vc t_0)=0$.
Expanding the two occurrences of $\ww$ in $J$ gives equal cross
terms, hence the factor 4 below. Also
$J(\vlin_{\rm o};\vlin,\vlin)=J(\vlin_{\rm o};\vlin_{\rm e},\vlin_{\rm e})$
by parity and the zero work of self-convection.
The other terms to be discarded are
$2R^3\{2J(\vlin_{\mathrm{o}};\vlin,\vc t_R)+J(\vlin_{\mathrm{o}};\vnl,\vnl)\}$.
Each trilinear form is $O(\sqrt R)$, since
$|J(\vc f;\vc f_1,\vc f_2)|\leqslant\|\vc f\|\|\vc f_1\|_4\|\vc f_2\|_4$,
$\|\vlin_{\mathrm{o}}\|=O(\sqrt R)$ and the remaining fields are bounded in $L^4$.
For either body separately we therefore obtain
\begin{equation}
 d_0\mathcal F_i=D_{\rm lin}+2R J(\vlin_{\mathrm{o}};\vlin,\vlin)
 +R^2\{\|\vz_R\|^2+4J(\vlin_{\mathrm{o}};\vlin,\vz_R)\}+O(R^{7/2}).
 \label{eq:four}
\end{equation}
In the braces in \eql{eq:four} it would be premature to replace
$\vz_R$ by $\vz$. The square of the norm of their difference can itself
contribute at order $R^3$ to the drag.

An exact identity indicates the size of the odd field. Temporarily
write $\vlin_R$ and $\vlin_b$ for the two linear solutions at parameters
$R,b>0$. Testing each equation against the other solution and
eliminating the skew product gives
\[
 (\vlin_R,\vlin_b)=\frac{bD_{\rm lin}(R)+RD_{\rm lin}(b)}{R+b},
 \qquad
 (\vlin_{R,\rm o},\vlin_{b,\rm o})=
 Rb\,\frac{D_{\rm lin}(R)-D_{\rm lin}(b)}{R^2-b^2}.
\]
For the second equality reflect the solution at $b$ and subtract.
Taking $b\to R$ and using \sect{sec:monotone}, we find
\[
 \|\vlin_{\rm o}\|^2=\tfrac12 R D_{\rm lin}'(R),\qquad
 \|\vlin_{\rm e}-\ww_0\|^2=D_{\rm lin}(R)-d_0-\tfrac12 R D_{\rm lin}'(R).
\]
Each accounts for half the leading increase $d_0\lambda R$.
The radial distributions are given in appendix~\ref{app:outer3}. In particular the locally
uniform change in the even field alone would not give its norm.
A related minimum principle is
\[
 D_{\rm lin}(R)=\min_{\vc a}
   \{\|\vc a\|^2+R^2\|(I-\prj)\Ldr\vc a\|^2\},
\]
over even fields $\vc a\in\HH$ with $\prj\vc a=\ww_0$ and
$\Ldr\vc a\in\HH$. Indeed the odd equation gives
$\vlin_{\rm o}=-R(I-\prj)\Ldr\vlin_{\rm e}$. The cross terms on
writing $\vc a=\vlin_{\rm e}+\vc d$ vanish by skew symmetry and
the even equation $(I-\prj)\vlin_{\rm e}=-R(I-\prj)\Ldr\vlin_{\rm o}$.
The minimum equals $\|\vlin\|^2$. Thus the linear drag is non-decreasing
and concave as a function of $R^2$.

\subsection{The logarithmic term at third order}
\label{sec:log3}
We first identify the terms whose radial integrals contain
$\dd r/r$. The work integral in \eql{eq:four} contains three
linear velocities. A further contribution comes from the change
in the forcing of $\vz_R$.
At a fixed distance from the body we have
\begin{equation}
 \begin{aligned}
 \vlin_{\mathrm{e}}&=\ww_0+\lambda R\uu_0+O(R^2),\\
 \vlin_{\mathrm{o}}&=R\vc Y+R^2(\lambda\vc Y+\vc U_0)+O(R^3),\\
 \vc Y&=-\Ldr\ww_0+\godd,\qquad \godd=\prj\Ldr\ww_0 .
 \end{aligned}
 \label{eq:linnear}
\end{equation}
Here $-\Ldr\SSS=\vc A$ is taken odd, and $\prj$ on a field defined only
locally is evaluated after a solenoidal extension from a neighbourhood
of the body to a field of compact support. Thus $\vc Y$ and
$\vc U_0$ have zero trace. For example
$\gos=\ww_0+R(\lambda\ww_0+\godd)+O(R^2)$, and the projected
part cancels the boundary value of $-\Ldr\ww_0$.
The stream function of the point force, expanded for $Rr\ll1$, is
\[
 \psi[\OR]=-\frac{hy^2}r+\frac{Rhy^2}4(1-\eta)
 -\frac{R^2hry^2}{24}(1-\eta)^2+O(R^3r^4).
\]
The odd part in $x$ at second order is $R^2hxy^2/12$.
It gives the velocity $R^2\vc U$, where
\begin{equation}
 \vc U=\tfrac{h}{6}\mathsf E\xx,\qquad
 \mathsf E=\tfrac12(3\ve\ve-\mathsf I),\qquad \vc U_0=(I-\prj)\vc U .
 \label{eq:strain}
\end{equation}
Thus $\vc U_0$ is the Stokes flow due to a uniform rate of strain at
infinity. The first odd correction $\VV$ of \eql{eq:V} is $\vc Y+\vz$.
In particular $\vc Y=\vc A+O(r^{-2})$ and
$\vz=\ZZ_\infty+O(r^{-2})$ at large $r$.

In the first integral in \eql{eq:four} replace $\vlin$ outside a fixed
sphere by $(1+\lambda R)\OR$. The error makes no contribution to
either logarithm (appendix~\ref{app:outer3}). The odd part of $\OR$
is $R\WR$, so the logarithmic terms in this integral, including its
factor $2R$, are $-2K R^2(1+3\lambda R)\ln R$ by \eql{eq:K}.
More precisely, with the lower radius $L$ fixed, the removed
integral including its prefactor is, by \eql{eq:density},
\[
 2R^2(1+\lambda R)^3\left\{-K\ln(RL)+I_{\rm o}
           -\frac{38\pi h^3}{15}RL+O((RL)^2)\right\}.
\]
The term linear in $RL$ is needed for the constant at third order.
An angular integration of $\nabla\vc U:\SSS\SSS$ and
$\lambda\nabla\vc A:(\ve\SSS+\SSS\ve)$ on $r=1$ gives, in units
of $4\pi h^3$, $3/10$ and $1/3$, respectively. Their sum is the
constant $19/30$ in the expansion of $f_{\rm o}$.

For the second contribution put $\vc f_R=\ZZ_R-\ZZ$ and
$\vc q_R=\vz_R-\vz$. From $(\vz_R,\ZZ_R)=\|\vz_R\|^2$ and
the zero trace of $\vc q_R$,
\[
 \|\vz_R\|^2=\|\vz\|^2+2(\vz,\vc f_R)
      +2(\vc q_R,\vc f_R)-\|\vc q_R\|^2 .
\]
The last two terms are $O(R)$ by appendix~\ref{app:outer3}.
In $2(\vz,\vc f_R)$ the uniform term $\lambda R\ve$ in
$\vlin_{\rm e}-\ww_0$ pairs with the Stokeslet. This gives the
integrand $2\lambda R\nabla\ZZ_\infty:(\SSS\ve+\ve\SSS)$
in the overlap. By \eql{eq:Zfar},
\begin{equation}
 \int_{r=1}\partial_x\ZZ_\infty\bcdot\SSS\,\ang=K,\qquad
 \int_{r=1}\ve\bcdot(\SSS\bcdot\nabla)\ZZ_\infty\,\ang=0 .
 \label{eq:angles3}
\end{equation}
Indeed the two integrands, divided by $h^3$, are
$\eta^2(8\eta^2-6)$ and $\eta^2(5\eta^2-3)$, respectively, with measure
$2\pi\dd \eta$. The second integral vanishes also by constancy of
the corresponding flux through concentric spheres.
The recurrence of $K$ follows independently by integrating by
parts on any concentric spherical shell $B$. Since
$\nabla^2\vc A=\partial_x\SSS$ and
$\nabla^2\ZZ_\infty-\nabla p_{Z,\infty}=\Div(\SSS\SSS)$ there,
\[
 \int_B\nabla\vc A:\SSS\SSS\vol
 =-\int_B\ZZ_\infty\bcdot\nabla^2\vc A\vol
 =\int_B\partial_x\ZZ_\infty\bcdot\SSS\vol .
\]
Each surface density has degree $-2$, so the two boundary integrals
cancel. The radial integral from order unity to order $R^{-1}$
gives $-2\lambda K R\ln R$ in $\|\vz_R\|^2$. The remaining
mixed work in \eql{eq:four} has a finite coefficient at order
$R^3$ by appendix~\ref{app:outer3}. Hence
$d_0c_{3L}=-6\lambda K-2\lambda K$, or
\begin{equation}
 c_{2L}=-2K/d_0,\qquad c_{3L}=-8\lambda K/d_0
 =4\lambda c_{2L}=\frac{32}{5\pi^3}.
 \label{eq:log3}
\end{equation}
Three quarters of $c_{3L}$ come from the change of strength of the
Oseenlet in the trilinear integral. The remainder comes from the
change of the quadratic response to the uniform part of the first
correction. For the sphere in its own units $\lambda_{\sph}=3/8$ and
$c_{3L,\sph}=27/80$, in agreement with \citet{CB69}.
Thus $\kappa^3 c_{3L,\sph}=c_{3L}$ in the common units, just
as $\kappa^2c_{2L,\sph}=c_{2L}$.

In the notation of \citet[equation (37)]{RSB08}, $D_0^{\rm RSB}=d_0/(2\pi)$.
Their coefficient $(D_0^{\rm RSB})^3/80$ gives precisely \eql{eq:log3}. The length
used in their optimisation of bodies of prescribed volume would vanish
for a disk. We have used the disk radius throughout. The product
$D_0^{\rm RSB}R$ is independent of this choice and a change in the argument
of the logarithm alters the accompanying constant. The calculation
above applies directly to a disk with a sharp edge. The Stokes
traction varies as the inverse square root of the distance from
the edge.
Its resultant is finite and its work is included in $\prj$. No derivative
of the surface normal at the edge and no limiting operation on a family of
smooth bodies are required.

Equation \eql{eq:comparison} also determines a combination of the
coefficients in the far-field expansion of \citet{RSB08}. In their
notation, with $b_0$ as unit of length for both bodies, $D_0^{\rm RSB}=3$.
The coefficient of $(Ub_0/\nu)^2$ apart from the logarithm in their
equation (37) is
\[
 9\left(\frac{\ln 2}{24}+\frac{\gamma_E}{40}-\frac{13}{600}\right)
 +\frac{D_3^{\rm RSB}}{20}+\frac{2D_4^{\rm RSB}}{D_0^{\rm RSB}}.
\]
For the disk this coefficient is $c_2/\kappa^2-(9/40)\ln\kappa$.
It follows that
\[
 \frac{D_3^{\rm RSB}}{20}+\frac{2D_4^{\rm RSB}}{D_0^{\rm RSB}}
 =-\frac{11}{1600}+
 \begin{cases}
  \delta c_2/\kappa^2 & \text{for the disk},\\
  0 & \text{for the sphere}.
 \end{cases}
\]
The drag alone fixes this combination. An angular projection of
the first correction separates the two constants
(appendix~\ref{app:moment}). We revert now to our own notation
and use $a$ as unit of length.

\subsection{The difference of the drags in terms of the moments of the force distribution}
We write $\delta$ for the difference between values for the disk
and the sphere of radius $\kappa$ at the same speed in the common
units. In particular, $\delta\mathcal F=\mathcal F_{\rm d}-\mathcal F_{\sph}$. Where a cut-off is needed we use the same ball
$r<L_0$ for both bodies and let $L_0\rightarrow\infty$ after subtraction.
We shall determine the limit
\begin{equation}
 \delta c_3=\lim_{R\rightarrow0}
 \frac{F(R)-F_{\sph}(\kappa R)-\delta c_2 R^2}{R^3},
 \label{eq:diffdef}
\end{equation}
where $\delta c_2$ is given by \eql{eq:comparison}. We need no
assumption at this stage about the constant of third order for
either body.
Write $\mathcal A_R=I+\sum_{j=1}^3 R^j\mathcal A^{[j]}+o(R^3)$
and let $D_j$
be the coefficient of $R^j$ in $D_{\rm lin}$. Define
\[
 P_1=J(\vc Y;\ww_0,\ww_0),\quad P_2=\|\vz\|^2,\qquad
 Q(\vc f)=2J(\vc f;\ww_0,\ve).
\]
Here and below an integral such as $P_1$ is taken over the common
ball before forming the difference. The separate $P_1$ diverge
logarithmically. Their difference is the difference of the finite parts
only when the same length and the same subtraction are used for both bodies.
In particular, before making a local expansion we use
\[
 \delta\vlin=(1+\lambda R)\delta\ww_0+R\delta\vc Y+R^2\delta\vc h_R
\]
from \eql{eq:diff3}. The first two differences decay as $r^{-3}$
and $r^{-2}$, respectively. The leading Oseenlet has already cancelled. In fact, using the mean
$\overline{\vlin}=(\vlin_{\rm d}+\vlin_{\sph})/2$, we have exactly
\[
 \delta J(\vlin_{\rm o};\vlin,\vlin)
 =J(\delta\vlin_{\rm o};\vlin_{\rm d},\vlin_{\rm d})
  +2J(\vlin_{\sph,\rm o};\overline{\vlin},\delta\vlin).
\]
The resulting contributions from the first integral and the change
in the quadratic forcing are
\[
 \begin{aligned}
 2R\,\delta J(\vlin_{\rm o};\vlin,\vlin)
 &=2R^2\delta P_1+R^3\delta\{6\lambda P_1+
 2J(\vc U_0;\ww_0,\ww_0)+2\lambda Q(\vc Y)\}+o(R^3),\\
 2\delta(\vz,\ZZ_R-\ZZ)&=4\lambda R\,\delta J(\vz;\ww_0,\uu_0)+o(R)\\
 &=R\,\delta\{4\lambda P_2+2\lambda Q(\vz)\}+o(R).
 \end{aligned}
\]
Here the last equality uses $(\vz,\ZZ)=\|\vz\|^2$. Combining terms
in \eql{eq:four} after subtraction gives
\begin{equation}
 \begin{aligned}
 d_0\delta c_2={}&\delta\{D_2+2P_1+P_2\},\\
 d_0\delta c_3={}&\delta\{D_3+6\lambda P_1+2J(\vc U_0;\ww_0,\ww_0)\\
 &\hspace{21mm}+4\lambda P_2+2\lambda Q(\vc Y)+2\lambda Q(\vz)\}.
 \end{aligned}
 \label{eq:sub3}
\end{equation}
The factor $6$ comes from the three occurrences of $\vlin$ in the
first integral of \eql{eq:four}. In the square we must retain
$2(\vz,\ZZ_R-\ZZ)$. It gives both $4\lambda P_2$ and $2\lambda Q(\vz)$
at third order. The products of two changes in the outer region have
the same leading coefficients for the two bodies, since their limiting
fields are determined by the common Stokeslet. These coefficients can
be non-zero. The estimates in appendix~\ref{app:outer3} establish the
existence of the limit in \eql{eq:diffdef}.

Two reciprocal relations simplify \eql{eq:sub3},
\begin{equation}
 \delta Q(\vc Y)=\delta D_2,\qquad \delta Q(\vz)=\delta P_1 .
 \label{eq:Q}
\end{equation}
For either $\vc f=\vc Y$ or $\vz$ put $\vc H=-\Ldr\ww_0$.
On the truncated ball, $\nabla^2\vc H=\partial_x\ww_0$ gives
\[
 Q_{L_0}(\vc f)=(\vc f,\vc H)_{r<L_0}
 +\int_{r=L_0}\{\eta\,\vc f\bcdot\ww_0+f_x w_{0r}
             -\vc f\bcdot\partial_r\vc H\}\dd S .
\]
The subscript on the product denotes the integral of the gradients.
After subtraction $\delta Q(\vc f)=\delta(\vc f,\vc H)$.
For example the difference
of the flux densities $f_x w_{0r}$ on $r=L_0$ is $O(L_0^{-3})$,
since $\delta\ww_0=O(r^{-3})$ and
$\delta\vc Y,\delta\vz=O(r^{-2})$. The surface terms in the
Dirichlet products tend to zero for the same reason. In transferring
the derivatives in $(\vc Y,\ZZ)$, the leading pressure of order
$r^{-2}$ is common to the two bodies by \eql{eq:Zfar}, and the
pressure difference is $O(r^{-3})$.

Since $\prj\vc Y=\prj\vz=0$, the two products reduce to
$\delta\{\|\Ldr\ww_0\|^2-\|\godd\|^2\}$ and
$\delta(\vc Y,\ZZ)=\delta P_1$, respectively. To use the zero
trace of $\vc Y$ in a product with $\prj\ZZ$ or $\godd$, cut
$\vc Y$ off solenoidally between $L_0$ and $2L_0$. The Dirichlet
norm of the cut-off field on this shell is $O(L_0^{1/2})$, whereas
that of either of the other fields is $O(L_0^{-3/2})$. This
justifies the projection even though $\vc Y$ has infinite
dissipation in the whole space.
For one body the corresponding finite parts are
\[
 \FP Q(\vc Y)=D_2-d_0\lambda^2,\qquad
 \FP Q(\vz)=\FP P_1-4\pi h^3/15 .
\]
For the first, the leading surface term is linear in $L_0$ with
no constant, by the absence of an $r^{-1}$ term in $\vc Y$.
For the second, integrating by parts also in $(\vc Y,\ZZ)$ gives
the five surface products $\eta\ZZ_\infty\bcdot\SSS$,
$Z_{\infty,x}S_r$, $\vc A\bcdot\partial_r\ZZ_\infty$,
$-p_{Z,\infty}A_r$ and $-(\vc A\bcdot\SSS)S_r$.
In units of $\pi h^3$ their integrals are $-4/3,-8/5,8/15,8/15,8/5$.
These constants cancel in \eql{eq:Q}.

To calculate the Oseen drag put $B(R)=(\ww_0,\MR\ww_0)$,
$B_j^{\rm lin}=(\ww_0,\mathcal A^{[j]}\ww_0)$ and $\tau=1+\lambda R$.
The Stokes velocity fields representing the loads in the direct and
adjoint problems are $\mathcal A_R^{-1}\ww_0$ and
$(\mathcal A_R^*)^{-1}\ww_0$, respectively. By reflection their
first approximations are
$\vc g_\pm=\tau\ww_0\pm R\godd$, each with error $O(R^2)$.
In the expression
\[
 (\vc g_-,\ww_0)+(\ww_0,\vc g_+)-(\vc g_-,\mathcal A_R\vc g_+)
\]
the terms linear in either error cancel by the direct and adjoint
equations. In fact, if $\vc e_\pm$ are the trial loads minus the
exact loads, the expression differs from $D_{\rm lin}$ by precisely
$-(\vc e_-,\mathcal A_R\vc e_+)=O(R^4)$. By reflection,
\[
 D_{\rm lin}=2\tau d_0-\tau^2 B(R)+2\tau R(\godd,\MR\ww_0)
                      +R^2(\godd,\MR\godd)+O(R^4).
\]
Now $B(R)=d_0(1-\lambda R)+B_2^{\rm lin}R^2+B_3^{\rm lin}R^3+o(R^3)$.
From the local expansion in appendix~\ref{app:outer3},
$(\godd,\MR\ww_0)=-R\|\godd\|^2+R^2(\godd,\prj\vc U)+O(R^3)$.
The term linear in $R$ in $(\godd,\MR\godd)$ vanishes since
the force distribution represented by $\godd$ is odd and has zero
resultant. In particular the last two products contribute
$-R^2\|\godd\|^2+2R^3\{(\godd,\prj\vc U)-\lambda\|\godd\|^2\}
+O(R^4)$. It follows that
\begin{equation}
 D_2=d_0\lambda^2-\|\godd\|^2-B_2^{\rm lin},\qquad
 \delta B_2^{\rm lin}=-\delta\|\Ldr\ww_0\|^2 .
 \label{eq:D2}
\end{equation}
The second equality, justified below, completes the proof of
\eql{eq:Q}. The coefficient of $R^3$ is
\begin{equation}
 D_3=2\lambda D_2-d_0\lambda^3+2(\godd,\prj\vc U)-B_3^{\rm lin} .
 \label{eq:D3}
\end{equation}
On subtracting $4\lambda$ times the first line of \eql{eq:sub3}
from the second, $P_2$ drops out. The remaining terms are
\[
 \begin{aligned}
 d_0(\delta c_3-4\lambda\delta c_2)
 &=\delta\{D_3-4\lambda D_2-2\lambda P_1+2J(\vc U_0;\ww_0,\ww_0)
             +2\lambda Q(\vc Y)+2\lambda Q(\vz)\}\\
 &=\delta\{D_3-2\lambda D_2+2J(\vc U_0;\ww_0,\ww_0)\}
 \end{aligned}
\]
by \eql{eq:Q}. Inserting \eql{eq:D3} and $\vc U_0$ from \eql{eq:strain} gives
\begin{equation}
 d_0(\delta c_3-4\lambda\delta c_2)=\tfrac h3\delta\mathcal M-\delta B_3^{\rm lin},\qquad
 \lambda=h/2,\quad h=2/\pi ,
 \label{eq:transfer}
\end{equation}
where $\vc U_*=\mathsf E\xx$, $\vc W=\prj\vc U_*$ and
\begin{equation}
 \begin{aligned}
 \mathcal M&=(\godd,\vc W)+J(\vc U_*-\vc W;\ww_0,\ww_0)\\
  &=\int\mathsf E:\ww_0\ww_0\vol
       -\int\vc W\bcdot(\uu_0\times\om_0)\vol .
 \end{aligned}
 \label{eq:M3}
\end{equation}
Only $\delta\mathcal M$ is required. For either body separately the
first integral in the second line of \eql{eq:M3} is understood as the
spherical finite part, with the integral of $\mathsf E:\SSS\SSS$
over the same ball subtracted. In each line the integral containing
$\vc U_*$ or its gradient is evaluated with the same cut-off for
the two bodies before the cut-off is removed.
The first product in the first line is the work of the load
represented by $\godd$ on the linear velocity field $\vc U_*$. Indeed
if $\widetilde{\vc U}_*$ is any solenoidal field of compact support
equal to $\vc U_*$ near the body, then
\[
 (\godd,\widetilde{\vc U}_*)=(\godd,\prj\widetilde{\vc U}_*)
 =(\godd,\vc W)=\int\vc W\bcdot\partial_x\ww_0\vol .
\]
The extension is immaterial, since the difference between two such
extensions belongs to $\KK$. The integral of $\nabla\godd:\mathsf E$
over a ball of increasing radius would give only one fifth of this
work (appendix~\ref{app:moment}). 

The gradient $\nabla(|\uu_0|^2/2)$ does no work, since the flux of
$\vc W$ vanishes and $\vc W=O(r^{-2})$ at infinity.
In particular $(\godd,\vc W)-J(\vc W;\ww_0,\ww_0)$ is the work
of $(\uu_0\bcdot\nabla)\uu_0$ on $\vc W$. Writing the acceleration
as $\nabla(|\uu_0|^2/2)-\uu_0\times\om_0$ gives the minus sign in
\eql{eq:M3}.

\subsection{The cubic coefficient for the disk in terms of the first and second moments}
The force per unit area exerted on the fluid in Stokes flow is
$-8\ve/(\pi\sqrt{1-y^2})$ on the disk and is uniform on the sphere.
Write this force as $-d_0\ve\dd\mu_0$ on a surface element, so that
$\mu_0$ has unit mass and $\ww_0=\SSS*\mu_0$. Thus
$\dd\mu_0=\dd A/(2\pi\sqrt{1-y^2})$ on the disk, counting both
faces together, and $\dd\mu_0=\dd A/(4\pi\kappa^2)$ on the sphere.
The annulus exterior to radius $y$ carries a fraction $\sqrt{1-y^2}$
of the disk load. Consequently
\begin{equation}
 \widehat{\ww}_0=-\frac{d_0}{q^2}\Pi\ve\,\frac{\sin(qb_c)}{qb_c},
 \qquad b_c=\sqrt{1-c^2}\quad\hbox{or}\quad b_c=\kappa ,
 \label{eq:sinc}
\end{equation}
in the two cases, respectively. The disk transform follows by
projecting the uniform measure of a unit sphere on to its equatorial
plane. Each hemisphere supplies half the measure. The projection
of a point on this auxiliary sphere onto any diameter is uniform on
$[-1,1]$. Averaging the plane wave therefore gives
$\tfrac12\int_{-1}^1\exp(-\ii qb_ct)\dd t$, with only the transverse
wavevector retained for the disk. In physical space a Taylor expansion of $\SSS(\xx-\vc\xi)$
about $\xx$ gives
\[
 \ww_{0,\rm d}-\ww_{0,\sph}
 =\tfrac16(\nabla_\perp^2-\kappa^2\nabla^2)\SSS+O(r^{-5}),
 \qquad \nabla_\perp^2=\nabla^2-\partial_x^2.
\]
Indeed, the mean square of either transverse coordinate is $1/3$
on the disk, while that of each coordinate on the sphere is
$\kappa^2/3$. All odd moments vanish. The same second moments
determine the force in a quadratic Stokes flow
(\sect{sec:faxen}).

Some care is needed in applying Parseval's relation to
$\delta\|\Ldr\ww_0\|^2$ and $\delta\int\mathsf E:\ww_0\ww_0\vol$.
The separate integrals diverge linearly. Let $K^{[0]}$ be a component
of $\nabla \Ldr\SSS$ or $\SSS$. Each is even and homogeneous of
degree $-1$. For two points $\xx_1,\xx_2$ in the support of $\mu_0$ write
$K^{[i]}=K^{[0]}(\xx-\xx_i)$. On a ball of radius $L_0$ use
$2K^{[1]}K^{[2]}=(K^{[1]})^2+(K^{[2]})^2-(K^{[1]}-K^{[2]})^2$ and average over the two points.
Displacing the ball by a bounded amount changes the integral of
$(K^{[0]})^2$ by $O(L_0^{-1})$, since the first variation vanishes by
symmetry. The common integral thus drops out on subtraction, and
$K^{[1]}-K^{[2]}$ is square integrable. The same argument applies to mixed
products by polarisation. In Fourier space this amounts to
subtracting unity from the square of each form factor in
\eql{eq:sinc} before integration.
The resulting radial numerator is $O(q^2)$ at the origin and
bounded at infinity. After division by $q^2$ it is integrable at
both ends.

In particular, the real part of the multiplier of $\MR$ is
$q^2/(q^2+R^2c^2)$. Thus
the difference of the coefficients of $R^2$ in $B(R)$ is the
integral of $-c^2\,\delta|\widehat{\ww}_0|^2$ with measure
$\dd^3 q/(2\pi)^3$. This proves the second equality in \eql{eq:D2}.
The radial integral of $[(\sin v/v)^2-1]/v^2$ from zero to
infinity is $-\pi/3$, as is seen by writing $(\sin v/v)^2$ as
$2\int_0^1(1-t)\cos(2vt)\dd t$. Hence
\begin{equation}
 \delta\int\mathsf E:\ww_0\ww_0\vol
 =\frac{d_0^2}{12\pi}\int_{-1}^1(1-c^2)(1-\tfrac32c^2)
           (\kappa-\sqrt{1-c^2})\dd c
 =-6+\frac{7168}{135\pi^2}.
 \label{eq:dyad}
\end{equation}
Denote the two finite parts, with the common Stokeslet square
subtracted as in \eql{eq:M3}, by $J_{E,i}$. They are $-6$ and
$-7168/(135\pi^2)$ respectively. In the sphere $\uu_0=0$, hence
$\ww_0=-\ve$ and $\mathsf E:\ww_0\ww_0=1$. The interior therefore
contributes $4\pi\kappa^3/3$ before subtraction. Omitting it would
increase $\delta c_3$ by $\kappa^3/18$, enough to reverse its sign.

The radial integration for $B(R)$ can in fact be carried out before
expansion. With $\alpha_c=R|c|$ we have
\[
 B(R)=\frac{d_0^2}{4\pi^2}\int_{-1}^1(1-c^2)\,I_{\rm rad}(b_c,\alpha_c)\dd c,
 \qquad
 I_{\rm rad}(b_c,\alpha_c)=\int_0^\infty\left(\frac{\sin qb_c}{qb_c}\right)^2
                   \frac{q^2\dd q}{q^2+\alpha_c^2}.
\]
Writing $2\sin^2 qb_c=1-\cos 2qb_c$ gives
\[
 I_{\rm rad}=\frac{\pi(1-\ee^{-2\alpha_c b_c})}{4\alpha_c b_c^2}
  =\frac{\pi}{2b_c}-\frac{\pi\alpha_c}{2}
   +\frac{\pi b_c\alpha_c^2}{3}-\frac{\pi b_c^2\alpha_c^3}{6}
   +O(b_c^3\alpha_c^4).
\]
The first term is integrable with the angular weight and the remainder
is uniform for $0<b_c\leqslant1$. Expansion at fixed $q$ would have
lost both odd powers, which arise from $q$ of order $R|c|$.
For a signed parameter the corresponding powers are $|R|$ and
$|R|^3$. We take $R>0$ throughout. In the order disk, sphere,
\[
 \frac{B_2^{\rm lin}}{d_0}=\left(\frac1{12},\frac{2\kappa^2}{15}\right),\qquad
 \frac{B_3^{\rm lin}}{d_0}=-\frac{h}{36}(1,2\kappa^2),
\]
and hence
\begin{equation}
 \delta B_3^{\rm lin}=-\frac{d_0h}{36}(1-2\kappa^2)
 =\frac{1}{\pi^3}\left(\frac{8(128-9\pi^2)}{81}\right).
 \label{eq:B3}
\end{equation}
Appendix~\ref{app:moment} gives the same result in terms of the
second moment of the Stokes traction.

Let $\Phi$ be the stream function of $\vc W$ and put
$I_{\rm str}=-\int\vc W\bcdot(\uu_0\times\om_0)\vol$.
For the disk seek $\psi[\vc U_*-\vc W]=teG(s)$. Then
$\LL(teG)=te(D_sG''-6G)/H$. Since $\LL(te/H)=0$, it suffices to
take the bracket constant. The solution with $G(0)=G'(0)=0$ and
$G\sim s^3/2$ has $D_sG''-6G=4/\pi$ and gives
\begin{equation}
 \tfrac12 xy^2-\Phi=\frac{te}{\pi}(sD_s\arctan s+s^2).
 \label{eq:strainpsi}
\end{equation}
Equivalently, the right-hand side is $x\psi_0+2s^2te/\pi$.
Its image under $\LL$ is $4te/(\pi H)$, which is annihilated by
$\LL$. Both the function and its normal derivative vanish on the disk.
At the edge it is $O(H^{3/2})$ and its velocity gradient is
$O(H^{-1/2})$. Since $H$ is asymptotic to twice the distance from
the edge, the dissipation in a tube of radius $\epsilon$ about it
is $O(\epsilon)$. The construction in appendix~\ref{app:edge}
therefore applies.
The disturbance decays as $r^{-2}$. For the sphere use $s=r$, $t=\eta$,
$e=1-t^2$ for the moment, so that
\begin{equation}
 \Phi=\tfrac14 te(5\kappa^3-3\kappa^5/s^2),\qquad
 \psi_0=\tfrac12 es^2(1-3\kappa/(2s)+\kappa^3/(2s^3)).
 \label{eq:strainsph}
\end{equation}
With the convention for the stream function in \sect{sec:disk},
$\partial(x,y)/\partial(s,t)$ is $-H/y$ for the disk and $-s^2/y$
for the sphere. The Jacobian from the cross product cancels that
from the volume element, giving
\begin{equation}
 I_{\rm str}=4\pi\int_{s_0}^{\infty}\int_0^1
  (\psi_{0,t}\Phi_s-\psi_{0,s}\Phi_t)
            \frac{-\LL\psi_0}{y^2}\dd t\dd s,\qquad
 I_{\rm str,d}=\frac23,\quad I_{\rm str,\sph}=\frac{896}{45\pi^2}.
 \label{eq:strainintegral}
\end{equation}
Here $s_0=0$ or $\kappa$, respectively, and on the sphere side
$\LL=\partial_s^2+es^{-2}\partial_t^2$. The integration and a second determination of $\delta\mathcal M$
are given in appendix~\ref{app:moment}. Adding $I_{\rm str}$ to
$J_E$ gives $\mathcal M_{\rm d}=-16/3$ and
$\mathcal M_{\sph}=-7\pi\kappa^3/4$. Thus
\begin{equation}
 \delta\mathcal M=\frac{1}{\pi^2}\left(\frac{16(56-9\pi^2)}{27}\right),\qquad
 \delta c_3-4\lambda\delta c_2
 =\frac{h\,\delta\mathcal M/3-\delta B_3^{\rm lin}}{d_0}
 =\frac{1}{\pi^3}\left(\frac{32-9\pi^2}{54}\right).
 \label{eq:difference3}
\end{equation}
After division by $d_0$ the two contributions in \eql{eq:transfer}
are approximately $-0.026141$ and $-0.007799$. Together they
outweigh $4\lambda\delta c_2=0.022109328\ldots$. Even the upper
bound on $\delta c_2$ in \sect{sec:comparison} suffices to give
$\delta c_3<0$. The value is $-0.01183029904\ldots$.

We have thus obtained the difference of the drags at the same speed,
\[
 F(R)-F_{\sph}(\kappa R)=
 \delta c_2R^2+\left\{\frac4\pi\delta c_2+
 \frac{1}{\pi^3}\left(\frac{32-9\pi^2}{54}\right)\right\}R^3+o(R^3).
\]
The right-hand side is fixed by the second-order difference
\eql{eq:comparison} and the two moments in \eql{eq:transfer}. Its
derivation requires neither $c_{3,\sph}$ nor $\Gamma$.

To find the drag on the disk itself we now use the expansion for
the sphere. On returning to the radius of each body as unit of length,
we have
\[
 \delta c_j=\widetilde c_{j,\mathrm d}-\widetilde c_{j,\sph}
 =c_j-\kappa^j(c_{j,\sph}+c_{jL,\sph}\ln\kappa),\quad j=2,3 .
\]
On substitution in \eql{eq:difference3} the two terms containing
$\ln\kappa$ cancel, since
$\kappa^3(27/80)=4\lambda\kappa^2(9/40)$. We obtain
\begin{equation}
 c_3=\kappa^3 c_{3,\sph}
     +\frac4\pi(c_2-\kappa^2 c_{2,\sph})
     +\frac{1}{\pi^3}\left(\frac{32-9\pi^2}{54}\right).
 \label{eq:disk3}
\end{equation}
The constant required from the sphere calculation is
\begin{equation}
 c_{3,\sph}=-\frac{669}{1120}+\frac{27}{64}\ln2
             +\frac{27}{80}\gamma_E+2\Gamma
 \label{eq:sphere3}
\end{equation}
(\citealt{O26}, equations (32)--(35)). Insertion of \eql{eq:c2} and
\eql{eq:sphere3} gives \eql{eq:c3}. The integral denoted by $\Gamma$
is just that in the sphere problem, with precisely the same
subtractions at the origin. It enters solely through $c_{3,\sph}$.
A change $\epsilon$ in $c_{3,\sph}$ changes $c_3$ by
$\kappa^3\epsilon$, so the multiplier of $\Gamma$ is $2\kappa^3$.
We verify the spherical contribution in appendix~\ref{app:checks}.
The term in $\zeta(3)$ in \eql{eq:c3} comes from the same integral
over the disk as in \eql{eq:c2}, multiplied by $4/\pi$.
An algebraic verification, in which $\gamma_E$, $\ln^22$ and
$\zeta(3)$ all drop out, is
\[
 c_3-\frac4\pi c_2=-\frac1{6\pi}
 +\frac1{\pi^3}\left(\frac{1024}{27}\Gamma-\frac{23588}{4725}
                         -\frac83\ln2\right).
\]

The result can also be expressed directly in terms of the vorticity
of the first correction. In the common units, $\VV=\vc Y+\vz$,
$\delta\|\vc Y\|^2=\delta D_2$ and $\delta(\vc Y,\vz)=\delta P_1$.
The first line of \eql{eq:sub3} consequently gives
\[
 d_0\delta c_2=\delta\int|\nabla\VV|^2\vol
              =\delta\int|\om_V|^2\vol .
\]
The surface term in the last equality is $O(L_0^{-1})$ after
subtraction, since $\VV=O(1)$, $\delta\VV=O(r^{-2})$ and their
gradients are $O(r^{-1})$ and $O(r^{-3})$. This recovers the
common-radius integral of \sect{sec:comparison} from the work
relations. In particular $d_0\delta c_2=E-\kappa^3E_{\sph}+2K\ln\kappa$.
Thus, independently of the common outer constant in \eql{eq:universal},
\begin{equation}
 c_3=\kappa^3c_{3,\sph}
    +\frac{4}{\pi d_0}(E-\kappa^3E_{\sph})
    +\frac{1}{\pi^3}\left(\frac{32-9\pi^2}{54}\right).
 \label{eq:enstrophy3}
\end{equation}
Substitution of \eql{eq:Eh}--\eql{eq:values} and \eql{eq:Esph}
gives \eql{eq:c3} without using \eql{eq:c2}.

\subsection{Comparison with the linear Oseen approximation}
\label{sec:linear}
The quantity $B(R)$ is the work calculated with the load fixed
at its Stokes value. To determine $D_{\rm lin}$ we must also adjust
the load to keep the surface velocity fixed. The adjustment at first
order is sufficient by the stationary expression preceding \eql{eq:D2}.
How much of the difference between the two drags is already present
in the linear problem? Expansions of the Oseen drag were studied by
\citet{H59} for a disk and by \citet{VD70} for a sphere. Here the
straining motion used in \eql{eq:M3} suffices to determine the
Oseen drag through third order for both bodies.

With $\er=\xx/r$, equation \eql{eq:A} gives
\[
 -\Ldr\SSS=\vc A=\tfrac h4\{(1-\eta^2)\er-2\eta\ve\}
 =\tfrac h4\{\tfrac13\nabla\partial_x^2 r^3-4\ve\,\partial_x r\}.
\]
Averaging with respect to $\mu_0$ replaces $r^j$ by
$\mathcal P_j=\int|\xx-\vc\xi|^j\dd\mu_0(\vc\xi)$.
On the disk $-\Ldr\ww_0=(h/4)\nabla_\perp\mathcal P_1$, where the
subscript $\perp$ denotes differentiation in the plane of the disk.
Since the axial component of the disturbance velocity in Stokes
flow there is $-1$,
\[
 \nabla_\perp^2\mathcal P_1=\int\frac{\dd\mu_0(\vc\xi)}
 {|\xx-\vc\xi|}=\frac1h,\qquad
 \partial_y\mathcal P_1=\frac{y}{2h}.
\]
Thus $-\Ldr\ww_0=(y/8)\ve_y=-\vc U_*/4$ on the disk, $\ve_y$ being
the radial unit vector in its plane. In the sphere, angular integration
gives
\[
 \mathcal P_1=\kappa+\frac{r^2}{3\kappa},\qquad
 \mathcal P_3=\kappa^3+2\kappa r^2+\frac{r^4}{5\kappa}.
\]
Consequently $-\Ldr\ww_0=-4h\vc U_*/(15\kappa)=-\vc U_*/5$ there.
On applying the respective projections we find, throughout the fluid,
\begin{equation}
 \vc g_{1,\mathrm{o},\mathrm d}=\tfrac14\vc W_{\rm d},\qquad
 \vc g_{1,\mathrm{o},\sph}=\tfrac15\vc W_{\sph}.
 \label{eq:proportional}
\end{equation}

The work of the load represented by $\vc W$ on $\vc U_*$ is
$\|\vc W\|^2$. By the calculation of the first moment in
appendix~\ref{app:moment}, it is $8\pi$ times the coefficient of
$\eta(1-\eta^2)$ in the term of degree zero in $\Phi$. Equations
\eql{eq:strainpsi} and \eql{eq:strainsph} therefore give
$\|\vc W_{\rm d}\|^2=16/3$ and $\|\vc W_{\sph}\|^2=10\pi\kappa^3$.
For the disk there is a direct verification. At fixed $0<y<1$,
\eql{eq:strainpsi} gives transverse velocity
$-4xy/(\pi\sqrt{1-y^2})+O(x^3)$ on the positive side of the
plane for $\vc U_*-\vc W$. The tangential load of $\vc W$ on the
fluid, summed over both faces, is therefore $-16y\ve_y\dd\mu_0$.
Its work on $\vc U_*$ is $8\int y^2\dd\mu_0=16/3$.
In particular $\|\godd\|^2/d_0$ equals $1/48$ for the disk and
$\kappa^2/15$ for the sphere. For $\godd=b_g\vc W$ the mixed
term $2(\godd,\prj\vc U)$ is $h b_g\|\vc W\|^2/3$.
Substituting in \eql{eq:D2} and \eql{eq:D3}, we obtain, in units of
the common Stokes drag,
\begin{equation}
 \begin{aligned}
 F_{{\rm lin},\rm d}(R)&=1+\lambda R+
  (\lambda^2-\tfrac5{48})R^2+
  (\lambda^3-\tfrac7{72}\lambda)R^3+O(R^4),\\
 F_{{\rm lin},\sph}(\kappa R)&=1+\lambda R+
  (\lambda^2-\tfrac15\kappa^2)R^2+
  (\lambda^3-\tfrac1{40}\kappa^3)R^3+O(R^4).
 \end{aligned}
 \label{eq:oseenpair}
\end{equation}
Here $\lambda=1/\pi$. With the radius of the sphere as unit of length
the three coefficients reduce to $3/8$, $-19/320$ and $71/2560$.

For the disk the coefficients of $\Red^2$ and $\Red^3$, with
$\Red=2R$ as in \citet[p.~470, equation (19)]{H59}, are
$-0.00071137\ldots$ and $+0.00016309\ldots$.
The values printed there are $-0.0009$ and $-0.0003$.
In view of the difference in sign at third order we have also
calculated both coefficients directly from his integral equations
(\sect{sec:hocking}). The result agrees with \eql{eq:oseenpair}
and with the numerical solution in table~\ref{tab:checks} of
appendix~\ref{app:checks}.
The change from $R$ to $\Red$ divides the coefficient of $R^j$
by $2^j$ and preserves its sign.

%% file: numerical3.tex
\subsection{Determination of the two third-order coefficients}
\begin{figure}
\centering
\includegraphics[width=\linewidth]{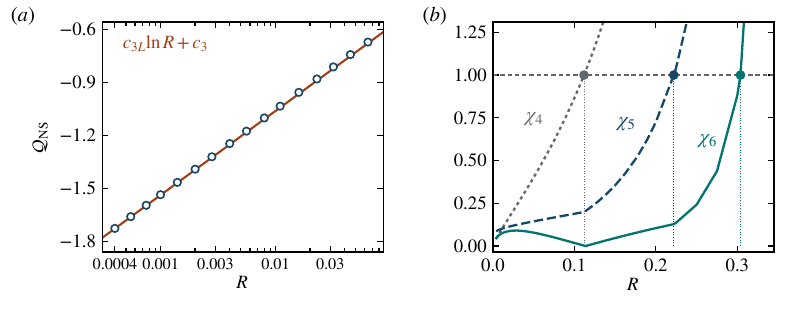}
\caption{(\textit{a}) The numerical remainder $\mathcal Q_{\nsl}$ in \eql{eq:Q3}. Circles show
the numerical solutions on the mesh with 68 intervals in $t$. The
straight line has the analytical slope and intercept. (\textit{b})
For $j=4,5,6$, the absolute error of $S_j$ divided by the least
absolute error among the preceding partial sums. The dots mark the first
crossings of unity. Lines join successive calculated values.
 Drawn with AI-assisted plotting code.}
\label{fig:cubic}
\end{figure}

The first two terms of the exact remainder after subtraction of
$S_4$ follow from \eql{eq:drag}. With $\epsilon_{\rm num}=F_{\rm NS}-F$,
\begin{equation}
 \begin{aligned}
 \mathcal Q(R)&=\frac{\mathcal C(R)-c_2}{R}
   =c_{3L}\ln R+c_3+o(1),\\
 \mathcal Q_{\nsl}(R)&=\frac{\mathcal C_{\nsl}(R)-c_2}{R}
   =\mathcal Q(R)+\frac{\epsilon_{\rm num}(R)}{R^3}.
 \end{aligned}
 \label{eq:Q3}
\end{equation}
The ordinate in figure~\ref{fig:cubic}(\textit{a}) involves division of
a small difference by $R^3$. We have therefore calculated the
increment in drag over the Stokes value before adding the latter.
For each of three meshes we used 16 values of $R$ from $0.0004$ to
$0.064$. We fitted the points up to $R_{\max}$ to the expression
\begin{equation}
 \mathcal Q_{\rm fit}=\frac{\epsilon_1}{R^2}+\frac{\epsilon_2}{R}
        +\widehat c_{3L}\ln R+\widehat c_3+R(\widehat c_{4LL}\ln^2 R+\widehat c_{4L}\ln R+\widehat c_4).
 \label{eq:fit3}
\end{equation}
The coefficients are fitted afresh for each mesh and interval.
The first two terms allow for errors in the coefficients of $R$
and $R^2$ in the calculated drag. The last three allow for the next order, as in the
calculation for a sphere \citep{O26}. The fit is by unweighted least
squares, first with both $\widehat c_{3L}$ and $\widehat c_3$ free and then with
$\widehat c_{3L}=32/(5\pi^3)$. In both fits the lower-order terms have already been
subtracted in forming \eql{eq:Q3}. Only the first fit tests the
coefficient of the term in $R^3\ln R$.

\begin{table}
\centering
\setlength{\tabcolsep}{5pt}
\begin{tabular}{@{}ccrccrrr@{}}
\hline
 & & & & &\multicolumn{2}{c}{$\widehat c_{3L}$ free}
 & $\widehat c_{3L}=c_{3L}$\\
\cline{6-7}\cline{8-8}
Degree & Intervals in $t$ & $\Lambda$ & $R_{\max}$ & Points &
 $\widehat c_{3L}$ & $\widehat c_3$ & $\widehat c_3$\\
\hline
6 & 60 & 1024 & 0.032 & 14 & 0.206403 & $-0.112522$ & $-0.112475$\\
7 & 68 & 1536 & 0.032 & 14 & 0.206434 & $-0.112303$ & $-0.112475$\\
7 & 76 & 3072 & 0.032 & 14 & 0.206428 & $-0.112346$ & $-0.112473$\\
\hline
7 & 76 & 3072 & 0.016 & 12 & 0.206282 & $-0.113435$ & $-0.112481$\\
7 & 76 & 3072 & 0.064 & 16 & 0.206592 & $-0.111170$ & $-0.112406$\\
\hline
\end{tabular}
\caption{Cubic coefficients inferred from the calculated drag for
$0.0004\leqslant R\leqslant R_{\max}$. The first three rows compare
meshes. The last two vary the interval on the finest mesh. The
analytical values are $c_{3L}=0.2064098204\ldots$ and
$c_3=-0.1124656277\ldots$. The last column is conditional on the
analytical value of $c_{3L}$.}
\label{tab:fit3}
\end{table}

To quantify the sensitivity, scale each column of the design matrix
to unit Euclidean norm. For the free fit the ratios of the largest
to the smallest singular value are $1.73\times10^4$, $5.54\times10^3$
and $2.15\times10^3$ for $R_{\max}=0.016,0.032$ and $0.064$.
These ratios concern the extraction of coefficients from the drags.
The discretisation error in each drag is a separate issue.

On the finest mesh, changing $R_{\max}$ by a factor of two on
either side of $0.032$ changes the freely fitted intercept by more
than $10^{-3}$ (table~\ref{tab:fit3}). This exceeds the spread over
the three meshes at fixed $R_{\max}$. A small change in slope is
compensated by a much larger change in intercept since $\ln R$ is
large and negative throughout the interval. With the slope prescribed
the changes in the intercept are less than $10^{-4}$. The fits
support the sign and magnitude of $c_3$, but their scatter gives
no bound on the error in this coefficient. A test which avoids
subtracting the analytical terms of lower order is given in
\sect{sec:two}.

\subsection{Accuracy of the expansion through third order}
For both $S_5$ and $S_6$, the first of the preceding partial sums
to attain the same accuracy is $S_3$ (figure~\ref{fig:cubic}\textit{b}). With
$S_j-S_3=R^2 p_j(R)$, the first equality occurs at
$\mathcal C_{\nsl}=p_j/2$, where
\begin{equation}
 p_5=c_2+c_{3L}R\ln R,\qquad p_6=p_5+c_3 R .
 \label{eq:pj}
\end{equation}
To distinguish the possible crossings, set $p_4=c_2$. For the
exact errors in \eql{eq:errors} one has
\[
 e_j^2-e_3^2=R^4p_j(p_j-2\mathcal C),\qquad j=4,5,6.
\]
The first factor $p_j$ vanishes when the partial sums coincide.
The other factor vanishes when the drag lies midway between them.
For $j=5$ the minimum of $p_5$ is $c_2-c_{3L}/\mathrm e
=0.05026\ldots>0$. For $j=6$ the first zero of $p_6$ is beyond
the first crossing of the errors.
At the crossings observed here the sign of $(S_j+S_3)/2-F_{\rm NS}$
changes. With $R_-$ and $R_+$ denoting consecutive values bracketing
that change, the refined calculation gives
\begin{equation}
 \begin{array}{c|ccc}
  j&4&5&6\\ \hline
  R_-&0.11178&0.22188&0.30373\\
  R_+&0.11179&0.22198&0.30374
 \end{array}
 \label{eq:rstar3}
\end{equation}
These are numerical brackets. For $j=5,6$ the same signs were
obtained with 54, 68 and 72 intervals in $t$ and $\Lambda=1024$,
1536 and 2048 respectively. The large gain in accuracy near $R=0.10$
(table~\ref{tab:gain}) is in part due to a nearby change of sign of
$S_6-F_{\rm NS}$.

A second possibility for equality of the errors is $p_6=0$, in
which case $S_6=S_3$ whatever the actual drag. There are two such
roots for the disk (\sect{sec:radii}).
At the points examined between
these roots $S_6$ is again the most accurate of the six partial sums.
This separate interval does not affect $R_6^*$ as defined in
\eql{eq:errors}. A change of the length in the logarithm leaves the
partial sums through each complete order unchanged, but alters some
of the preceding partial sums used for comparison.

%% file: discussion.tex
\section{Discussion}
\label{sec:discussion}

The comparison with a sphere can be made at equal Stokes resistance
or at equal radii. The first choice isolates the effect of shape on
the inertial corrections. The second allows the ranges of accuracy
of the two expansions to be compared at the same Reynolds number.

\subsection{The effect of shape at equal Stokes resistance}
\citet[pp.~375--376, figure~2]{HB66} plotted the ratio of the drag
to its Stokes value against a Reynolds number based on the Stokes
drag. For the disk of radius $a$ and the sphere of radius
$b_0=\kappa a$ this number is
\[
 \mathcal R=\frac{D_{\rm St}}{6\pi\mu\nu}=\frac{Ub_0}{\nu}=\kappa R,
 \qquad D_{\rm St}=16\mu Ua.
\]
Let $F$ and $F_{\sph}$ denote the ordinates of the two curves.
By \eql{eq:comparison}, \eql{eq:diffdef} and \eql{eq:difference3},
\begin{equation}
 F(R)-F_{\sph}(\kappa R)
 =\frac{D-D_{\sph}}{16\mu Ua}
 =\delta c_2 R^2+\delta c_3 R^3+o(R^3).
 \label{eq:end}
\end{equation}
The first three terms cancel. The fourth gives the first effect
of shape at a prescribed Stokes drag. The disk curve lies above the
sphere curve for sufficiently small $\mathcal R$. The term in
$R^3\ln R$ again cancels. Thus, if the two ordinates are written
as functions of Brenner's variable, their difference is
\[
 A_{\rm B}\mathcal R^2+B_{\rm B}\mathcal R^3+o(\mathcal R^3),\qquad
 A_{\rm B}=\frac{\delta c_2}{\kappa^2},\quad B_{\rm B}=\frac{\delta c_3}{\kappa^3},
 \quad B_{\rm B}-\tfrac32 A_{\rm B}=\frac{32-9\pi^2}{1024}.
\]
This departure from a common curve is within the remainder in
equation (234) of \citet{HB66}.

The difference is more apparent if unity is first subtracted from
each ordinate, as suggested by \citet[p.~375, footnote~36]{HB66}.
Indeed,
\[
 \frac{F(R)-1}{F_{\sph}(\kappa R)-1}-1
 =\pi\,\delta c_2 R+O(R^2|\ln R|).
\]
The logarithm reappears on division because the increment in
the denominator starts with $\lambda R$. In fact the next contribution
is $R^2\{\pi\delta c_3-\pi^2\delta c_2(c_{2L}\ln R+
\widetilde c_{2,\sph})\}$, with remainder $o(R^2)$.
At $R=0.1$ the numerical solutions used in figure~\ref{fig:speeds}
give a relative difference of $0.573\,\%$ between the increments
and $0.0159\,\%$ between the drags, taking the sphere as reference
in each case. The absolute difference to be resolved is the same.

Some correlations for non-spherical particles use separate shape
factors for the Stokes and Newton regimes \citep{G93,L08}. In the
settling problem for prolate spheroids \citep{MDA20}, the Stokes drag
alone sets the length in the argument of an empirical correction for
a sphere. With $d$ the diameter of the volume-equivalent sphere and
$f_{\rm St}=D_{\rm St}/(3\pi\mu Ud)$, this argument is
$f_{\rm St}Ud/\nu=2\mathcal R$ (\citealt{MMC24}, equations (27)--(29)).
The product $f_{\rm St}d$ has a finite limit for a disk even though $d$
vanishes. Equation \eql{eq:end} gives the error for the disk if
one uses the exact drag law of its equivalent sphere.

We extend the second-order argument of \citet{BC63} to third order.
For a body of radius $a_i$, put $R_i=Ua_i/\nu$. Division of the
complete correction of order $j$ by $c_{jL,i}R_i^j$ gives
\begin{equation}
 \ln R_i+\frac{c_{j,i}}{c_{jL,i}}
 =\ln\frac{U\ell_{j,i}}{\nu},\qquad
 \ell_{j,i}=a_i\exp(c_{j,i}/c_{jL,i}),\quad j=2,3 .
 \label{eq:lengths}
\end{equation}
Since $c_{jL}R^j=c_{jL,\sph}(\kappa R)^j$, the difference between
the two expressions in \eql{eq:lengths} is independent of $U$.
It is $\delta c_2/c_{2L}>0$ at second order and
$\delta c_3/c_{3L}<0$ at third order. Thus the length in the first
logarithm increases on passing from the sphere to the disk, while
that in the second decreases. Put $\mathcal J_i=\ln(\ell_{3,i}/\ell_{2,i})$ for
either body, writing $\mathcal J=\mathcal J_{\rm d}$ for the disk. By \eql{eq:log3} and \eql{eq:difference3} the change
in this constant is
\begin{equation}
 \mathcal J-\mathcal J_{\sph}
 =\frac{\delta c_3-(4/\pi)\delta c_2}{c_{3L}}
 =\frac{h\,\delta\mathcal M/3-\delta B_3^{\rm lin}}{d_0c_{3L}}
 =\frac{5(32-9\pi^2)}{1728}.
 \label{eq:shape}
\end{equation}
Replacing $R_i$ by $\alpha_* R_i$ subtracts $\ln\alpha_*$ from both
ratios $c_{j,i}/c_{jL,i}$. Thus \eql{eq:shape} measures the effect
of shape independently of the choice of length. 

The Stokes drag fixes the leading disturbance in the Oseen region
and the first change in its strength. Hence the work due to mutual
convection of the first two Oseen disturbances, including that done
far downstream, drops out of \eql{eq:end}. The force distribution nevertheless affects
the flow in the far field. Even in the linear problem, wavenumbers
of order $R$ give the term in $\delta B_3^{\rm lin}$,
which depends on the second moment of the Stokes traction. The term
in $\delta\mathcal M$ measures the work of a uniform rate of strain on the
first moment of the force distribution. Both contributions to \eql{eq:shape} are
negative. Together they more than offset $(4/\pi)\delta c_2$ in
$\delta c_3$, accounting for the change of sign.

\subsection{Accuracy of the drag expansions at equal radii}
\label{sec:radii}
We now take the \emph{same radius} for the two bodies and use $\ln R$
in both expansions. In this subsection $c_j$, $c_{jL}$ and $S_j$
refer to the body in question in its own units. We use $\Delta$
for the disk value less the sphere value at the same $R$. For either body and each of $j=4,5,6$, the first of the preceding
partial sums to equal $S_j$ in accuracy is $S_3$ (table~\ref{tab:stars}).
In each case the interval of greatest accuracy contracts on passing
from $S_3$ to $S_4$ and increases at each of the next two steps.
In particular $R_6^*/R_5^*$ is greater for the disk.

\begin{table}
\centering
\setlength{\tabcolsep}{5.4pt}
\begin{tabular}{lccccccc}
\hline
Body & $R_3^*$ & $R_4^*$ & $R_5^*$ & $R_6^*$ & $R_0$ & $R_{1/2}$ & $p_6(R_m)$\\
\hline
Disk   & $1$ & $0.1118$ & $0.2219$ & $0.3037$ & $0.3439$ & $0.1117$ & $-0.00474$\\
Sphere & $1$ & $0.1085$ & $0.2350$ & $0.2883$ & $0.3444$ & $0.1100$ & $+0.01632$\\
\hline
\end{tabular}
\caption{First equality of $|S_j-F_{\rm NS}|$ with the least absolute
error among the preceding partial sums, using the radius of each body.
The partial sum attaining this minimum is $S_2$ for $j=3$ and $S_3$ for $j=4,5,6$. Here $R_0$ is the first observed zero of $S_3-F_{\rm NS}$,
$R_{1/2}$ is the first root of $G_6=1/2$ in \eql{eq:G}, and the
last column gives the minimum in \eql{eq:minimum}. The calculations
for the sphere use the method of \citet[\S\,6]{O26}.}
\label{tab:stars}
\end{table}

To see why the two values of $R_4^*$ are so close, put, for either body,
\begin{equation}
 G=\frac{F_{\rm NS}-S_3}{c_2R^2},\qquad
 G_6=\frac{S_6-S_3}{c_2R^2}
     =1+\frac{R}{c_2}(c_{3L}\ln R+c_3).
 \label{eq:G}
\end{equation}
The limiting value of $G$ for the exact drag is unity. By
\eql{eq:midpoint}, $S_4$ is closer than $S_3$ if and only if
$G>\tfrac12$. The equation $G_6=1/2$ thus estimates the crossing from the
coefficients alone. Its first root is close to $R_4^*$ for either
body (table~\ref{tab:stars}). At this speed the two terms of third
order together annul nearly half the term $c_2 R^2$.

\begin{figure}
 \centering
 \includegraphics[width=\linewidth]{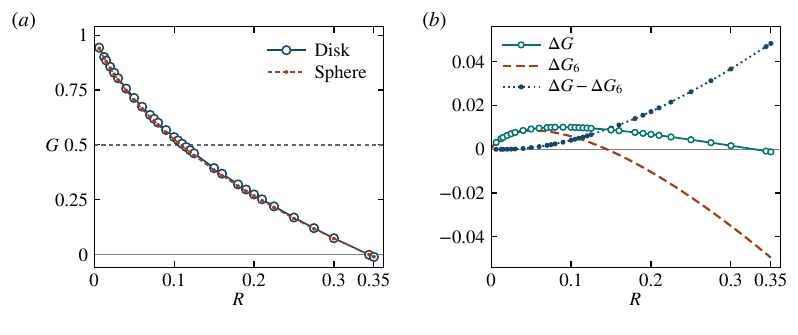}
 \caption{Comparison at equal radii. (\textit{a}) The remainder $G$
 in \eql{eq:G} for the disk and the sphere. The horizontal broken
 line marks equal errors of $S_3$ and $S_4$.
 (\textit{b}) Difference $\Delta G$ (disk less sphere), the part
 $\Delta G_6$ given by the cubic expansions and the remainder
 $\Delta G-\Delta G_6$. Symbols give the results at 31 common
 values of $R$. Lines through symbols join successive values.
 Drawn with AI-assisted plotting code.}
 \label{fig:comparison}
\end{figure}

Figure~\ref{fig:comparison} shows how closely the two remainders
$G$ agree. The cubic approximations are further apart towards the
upper end of the interval. In particular, at $R=0.30$ both values of
$G_6$ are positive, but $2G$ exceeds $G_6$ only for the disk.
Thus $S_6$ is still closer than $S_3$ for the disk, whereas $S_3$
is already closer for the sphere.

The coefficients alone do, however, account for the further
intersections of $S_6$ and $S_3$ for the disk. By \eql{eq:pj},
$p_6=(S_6-S_3)/R^2$ has a single minimum, given by
\begin{equation}
 p_6''=\frac{c_{3L}}{R}>0,\qquad
 R_m=\exp(-1-c_3/c_{3L}),\qquad
 p_6(R_m)=c_2-c_{3L}R_m .
 \label{eq:minimum}
\end{equation}
Since $p_6(0+)>0$ and $p_6$ increases without bound at large $R$,
the signs in table~\ref{tab:stars} imply two intersections for the disk
and none for the sphere. The first equality of the \emph{errors}
depends also on the actual drag.
For the disk $R_m=0.63436\ldots$, and the two zeros of $p_6$
are $0.471499\ldots$ and $0.812563\ldots$. In particular, the first
zero lies appreciably above $R_6^*$. Between the two zeros the order
of $S_6$ and $S_3$ is reversed.

The order of the two limiting speeds depends on the choice of radii.
For equal radii the disk has the higher limiting speed. If the sphere
has radius $\kappa a$, its limiting speed in units of $\nu/a$ is
$R_{6,\sph}^*/\kappa$. Thus
\[
 R_{6,\sph}^* < R_{6,\rm d}^* < R_{6,\sph}^*/\kappa .
\]
Here the partial sums for the sphere retain the logarithm of its own
Reynolds number. Regrouping the terms after changing the argument
of the logarithm would change the comparison.

\subsection{Prediction of the disk drag from the drag on a sphere}
Returning to equal Stokes drags, we may use \eql{eq:end} to
approximate the drag on the disk by
\begin{equation}
 F_{\rm pred}(R)=F_{\sph,\mathrm{NS}}(\kappa R)
               +\delta c_2 R^2+\delta c_3 R^3 .
 \label{eq:prediction}
\end{equation}
If $\varepsilon=S_6-F_{\rm NS}$ for either body, the signed error of
\eql{eq:prediction} is exactly $\varepsilon(R)-\varepsilon_{\sph}(\kappa R)$.
For $\varepsilon(R)\ne0$ the prediction improves on $S_6$ precisely
when $0<\varepsilon_{\sph}(\kappa R)/\varepsilon(R)<2$. In particular
the errors must have the same sign. Substitution of the sixth partial
sum for the numerical drag on the sphere would simply restore $S_6$
for the disk.

We calculated the drag on the sphere at $\kappa R$ for 21 of the
values of $R$ used for the disk, without interpolation.
Table~\ref{tab:gain} gives representative values. The one case in
which \eql{eq:prediction} increased the absolute error of $S_6$ was
at $R=0.10$, close to the zero of that error. Repeating the calculations for both
bodies on finer meshes confirmed the direction of the change at
$R=0.10$ and $0.50$. No coefficient was fitted to the calculated drags.

\begin{table}
\centering
\setlength{\tabcolsep}{4.2pt}
\begin{tabular}{crrrrrr}
\hline
 $R$ & $S_3$ & $S_4$ & $S_5$ & $S_6$ & $F_{\rm pred}$ & $1/\chi_6$\\
\hline
 0.05 & $-0.02219$ & $ 0.00890$ & $0.00128$ & $-0.000101$ & $-0.000017$ & $12.8$\\
 0.10 & $-0.06573$ & $ 0.05694$ & $0.01074$ & $-0.000194$ & $-0.000202$ & $55.4$\\
 0.20 & $-0.13135$ & $ 0.34730$ & $0.09530$ & $ 0.009983$ & $-0.002315$ & $9.55$\\
 0.30 & $-0.07931$ & $ 0.97353$ & $0.35155$ & $ 0.070066$ & $-0.009382$ & $1.13$\\
 0.50 & $ 0.64215$ & $ 3.44943$ & $1.85810$ & $ 0.607199$ & $-0.052787$ & $1.06$\\
 1.00 & $ 7.60626$ & $17.90709$ & $17.90709$ & $ 8.727149$ & $-0.510399$ & $0.872$\\
\hline
\end{tabular}
\caption{Signed errors $100(S/F_{\rm NS}-1)$ for the disk. The
approximation $S$ is a partial sum or the prediction \eql{eq:prediction}
from the numerical drag on a sphere. The last column is the least
absolute error of the five preceding partial sums divided by that of $S_6$.}
\label{tab:gain}
\end{table}

\subsection{Speeds under equal forces and the radius of the equivalent sphere}
\label{sec:force}
Suppose now that the two bodies, of radii $a$ and $\kappa a$, are
towed separately through fluid at rest by the same steady force $D$.
The disk is kept normal to its direction of motion. How much faster
does the sphere move? The common speed in Stokes flow is
$U_0=D/(16\mu a)$. Put
\begin{equation}
 \mathcal T=\frac{aU_0}{\nu}=\frac{D}{16\mu\nu},\qquad
 r_i=\frac{aU_i}{\nu},\qquad
 \mathcal T=r_i\mathcal F_i(r_i),\quad i=\mathrm d,\sph ,
 \label{eq:tow}
\end{equation}
where $\mathcal F_i$ is as in \sect{sec:cubic}. Both $r_i$ refer to
the disk radius. The coefficients of $r_i^2$ and $r_i^3$ apart from
the logarithms are therefore $\widetilde c_{2,i}$ and
$\widetilde c_{3,i}$ as defined in \sect{sec:comparison}.

Successive substitution in \eql{eq:tow} gives
\[
 r_i=\mathcal T-\lambda\mathcal T^2+
 (2\lambda^2-c_{2L}\ln\mathcal T-\widetilde c_{2,i})\mathcal T^3+o(\mathcal T^3).
\]
To find the ratio of the speeds to third order we may now use
$\ln(U_0/U_i)=\ln\mathcal F_i(r_i)$. In particular
$\ln r_i=\ln\mathcal T-\lambda\mathcal T+
O(\mathcal T^2|\ln\mathcal T|)$, which supplies the term
$-\lambda c_{2L}$ in the cubic coefficient. We obtain
\begin{equation}
 \begin{aligned}
 \ln\frac{U_0}{U_i}
 &=\lambda\mathcal T+
   (c_{2L}\ln\mathcal T+\widetilde c_{2,i}-\tfrac32\lambda^2)\mathcal T^2\\
 &\quad+\{(c_{3L}-4\lambda c_{2L})\ln\mathcal T+
 \widetilde c_{3,i}-4\lambda \widetilde c_{2,i}-\lambda c_{2L}+\tfrac{10}3\lambda^3\}\mathcal T^3
 +o(\mathcal T^3).
 \end{aligned}
 \label{eq:logspeed}
\end{equation}
The coefficient of $\mathcal T^3\ln\mathcal T$ vanishes for each
body by \eql{eq:log3}. The terms in $\mathcal T^2\ln\mathcal T$
cancel on subtraction. Put $z(\mathcal T)=U_{\sph}/U_{\rm d}$.
Then
\begin{equation}
 \begin{aligned}
 \ln z(\mathcal T)
   &=\delta c_2\mathcal T^2+K_*\mathcal T^3+o(\mathcal T^3),\\
 K_*&=\delta c_3-4\lambda\delta c_2
     =c_{3L}(\mathcal J-\mathcal J_{\sph})
     =\frac{1}{\pi^3}\left(\frac{32-9\pi^2}{54}\right).
 \end{aligned}
 \label{eq:speeds}
\end{equation}
The same expansion holds for $U_{\sph}/U_{\rm d}-1$, since
$(\ln z)^2=O(\mathcal T^4)$. The sphere moves faster at sufficiently small
forces. The first correction to the leading speed difference is
determined by the two moments in \eql{eq:transfer}. Neither the common integral over the
Oseen region nor the term in $\zeta(3)$ enters $K_*$.

Two measurements, one with twice the force of the other, eliminate
$\delta c_2$ as well, since
\begin{equation}
 K_*=\lim_{\mathcal T\rightarrow 0}
   \frac{\ln z(2\mathcal T)-4\ln z(\mathcal T)}{4\mathcal T^3}.
 \label{eq:twoloads}
\end{equation}
An error of at most $\epsilon$ in each logarithm can produce an error
as large as $5\epsilon/(4\mathcal T^3)$ in the quotient. This places
a severe restriction on the smallest force useful in such an experiment.

One can obtain the ratio directly from the difference of the drags
without using either value of $\widetilde c_{3,i}$. Put $R=r_{\rm d}$.
Then \eql{eq:tow} gives
\[
 \left[x\mathcal F_{\sph}(x)\right]_{R}^{r_{\sph}}
 =R\{\mathcal F_{\rm d}(R)-\mathcal F_{\sph}(R)\}.
\]
Since $r_{\sph}/R\rightarrow1$, the mean value theorem and
\sect{sec:monotone} give
\[
 \frac{U_{\sph}}{U_{\rm d}}-1
 =\frac{\delta c_2R^2+\delta c_3R^3+o(R^3)}
 {1+2\lambda R+o(R)} .
\]
Putting $R=\mathcal T-\lambda\mathcal T^2+o(\mathcal T^2)$ recovers
\eql{eq:speeds}. This derivation shows why an uncertainty in
$c_{3,\sph}$ does not affect either coefficient of the speed ratio.

The ratio of the speeds also gives the change in the radius of the
equivalent sphere. Let $b(U)$ be the radius of a sphere having the
same drag as the disk at the same speed $U$. The drag on a sphere
of radius $b$ depends on $b$ and $U$ only through their product,
since it is $6\pi\mu bU F_{\sph}(bU/\nu)$. Hence on the branch
issuing from Stokes flow, with $U_{\rm d}=U$,
\[
 z=\frac{b(U)}{b_0}=\frac{U_{\sph}}{U_{\rm d}},\qquad
 z F_{\sph}(\kappa Rz)=F(R),\qquad \mathcal T=R F(R).
\]
Substitution in \eql{eq:speeds} gives
\[
 \frac{b(U)}{b_0}
 =1+\delta c_2R^2+(\delta c_3-2\lambda\delta c_2)R^3+o(R^3).
\]
The radius must therefore be increased at small speeds. The factor
$2$ in the cubic correction arises because the term of first order
in $zF_{\sph}(\kappa Rz)$ is $\lambda Rz^2$.

The cubic coefficient in this expansion in $R$ is
$-0.02288496317\ldots$, whereas that in terms of the applied force
is $K_*=-0.03393962729\ldots$. The physical ratio is the same.
The independent variable has changed.

\subsection{The effect of nonlinear convection on the drag and speed differences}
\label{sec:convective}
Subtracting the two Oseen drags in \eql{eq:oseenpair}, we find
\begin{equation}
 \begin{aligned}
 \delta c_{2,{\rm lin}}&=\tfrac15\kappa^2-\tfrac5{48},\qquad
 \delta c_{3,{\rm lin}}=\tfrac1{40}\kappa^3-\tfrac7{72}\lambda,\\
 K_{*,{\rm lin}}&=\delta c_{3,{\rm lin}}-4\lambda\delta c_{2,{\rm lin}}
       =\tfrac{23}{72}\lambda-\tfrac{11}{40}\kappa^3.
 \end{aligned}
 \label{eq:linearshape}
\end{equation}
These are the differences due to the shape of the two bodies when
only convection by the uniform flow is retained. To isolate the
effect of $(\ww\bcdot\nabla)\ww$ in \eql{eq:NS}, we subtract
\eql{eq:linearshape} from the corresponding results for the full
equations. For each of the three coefficients $X_{\nsl}$ in
table~\ref{tab:split}, with $X_{\rm lin}$ its value in the linear problem, we find
\[
 0<X_{\nsl}/X_{\rm lin}<1 .
\]
Thus the linear problem gives the sign of the effect of shape in
both experiments. Convection by the disturbance reduces the magnitude
of each coefficient. It removes more than half the leading difference
at a prescribed speed and nearly half the cubic term at a prescribed
force.

\begin{table}
\centering
\begin{tabular}{lrrr}
\hline
 & $\delta c_2$ & $\delta c_3$ & $K_*$\\
\hline
Linear Oseen equations  & $ 0.03993457$ & $-0.01565718$ & $-0.06650345$\\
Change due to convection by $\ww$ & $-0.02256995$ & $ 0.00382688$ & $ 0.03256383$\\
Navier--Stokes equations & $ 0.01736463$ & $-0.01183030$ & $-0.03393963$\\
$100(1-X_{\nsl}/X_{\rm lin})$ & $56.5$ & $24.4$ & $49.0$\\
\hline
\end{tabular}
\caption{Effect of shape for bodies of equal Stokes resistance.
The first two columns refer to fixed speed and the last to fixed
force. The last row is the percentage reduction in the magnitude of
each coefficient of the difference.}
\label{tab:split}
\end{table}

\subsection{Numerical tests at prescribed speed and at prescribed force}
\label{sec:two}
There is a way of finding $K_*$ from the forces at the same speed
without inverting either drag law. Put
\begin{equation}
 Y_U(R)=\frac{F_{\sph}(\kappa R)^{-3}-F(R)^{-3}}{3R^2},
 \qquad
 Y_D(\mathcal T)=\frac{\ln z(\mathcal T)}{\mathcal T^2}.
 \label{eq:ordinates}
\end{equation}
Factoring the difference of the inverse cubes gives
\[
 Y_U=\frac{\delta\mathcal F}{R^2}
 \frac{\mathcal F_{\rm d}^2+\mathcal F_{\rm d}\mathcal F_{\sph}+
       \mathcal F_{\sph}^2}{3(\mathcal F_{\rm d}\mathcal F_{\sph})^3}
 =\frac{\delta\mathcal F}{R^2}
  \{1-4\lambda R+O(R^2|\ln R|)\}.
\]
The exponent can also be found without guessing the transformation.
For a smooth function $P$ with $P'(1)=-1$, the ordinate
$\{P(\mathcal F_{\sph})-P(\mathcal F_{\rm d})\}/R^2$ has slope
$\delta c_3-\lambda P''(1)\delta c_2$ at zero. Agreement with
\eql{eq:speeds} requires $P''(1)=4$. Among the functions
$P(F)=F^{-p}/p$ this selects $p=3$. Thus the two curves have
a common tangent,
\begin{equation}
 Y_U(x)=\delta c_2+K_*x+o(x),\qquad
 Y_D(x)=\delta c_2+K_*x+o(x).
 \label{eq:tangent}
\end{equation}

\begin{figure}
 \centering
 \includegraphics[width=\linewidth]{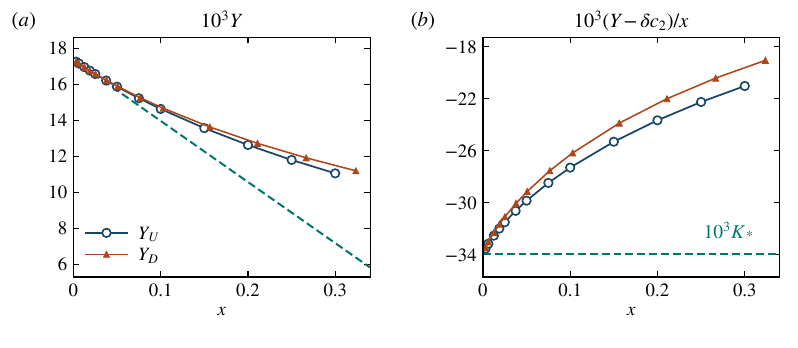}
 \caption{Disk and sphere of equal Stokes resistance.
 (\textit{a}) The quantities in \eql{eq:ordinates} at prescribed
 speed ($x=R$) and prescribed force ($x=\mathcal T$). The broken
 line is the common tangent \eql{eq:tangent}.
 (\textit{b}) Slopes of the secants from $(0,\delta c_2)$.
 The broken line gives the limiting slope $K_*$. Both ordinates
 are multiplied by $10^3$. Symbols denote numerical solutions and
 the solid lines join successive values. For the disk the number of
 intervals in $t$ and $\Lambda$ were increased from $(64,1152)$ to
 $(74,2304)$. For the sphere the numbers of radial nodes and angular
 modes and the outer radius in Oseen units were increased from
 $(480,43,360)$ to $(610,55,512)$. The finer meshes are shown.
 Drawn with AI-assisted plotting code.}
 \label{fig:speeds}
\end{figure}

For each disk calculation we first computed the drag on the sphere
at the same speed. Holding the disk drag fixed, we then solved
\begin{equation}
 z F_{\sph,\rm NS}(\kappa Rz)=F_{\rm NS}(R),\qquad
 z=U_{\sph}/U_{\rm d},\qquad \mathcal T=R F_{\rm NS}(R),
 \label{eq:inverseNS}
\end{equation}
by the secant method, solving the equations for the sphere anew at
each trial speed. The same values of $z$ give $b(U)/b_0$ in
\sect{sec:force}. On refining both meshes the changes in $Y_U$ and
$Y_D$ were less than $10^{-7}$ at all points in figure~\ref{fig:speeds}(\textit{a}). The secants in panel (\textit{b}) still vary
appreciably at small $x$. At larger forces the truncated expansion
for $\ln z$ even changes sign at $\mathcal T=-\delta c_2/K_*$.
The computed speed difference remains positive at the sampled forces
on either side of this value.

To test the subtraction in \sect{sec:cubic} directly we also formed
\[
 Y_{\delta}(R)=\frac{F(R)-F_{\sph}(\kappa R)}{R^2}
             =\delta c_2+\delta c_3R+o(R).
\]
The two ordinates $Y_U$ and $Y_{\delta}$ have the same intercept.
The slope of the latter gives $\delta c_3$ directly. No value of
$c_2$, $c_3$ or $\Gamma$ is needed in forming either ordinate.

For this test we solved both problems with continuously differentiable
Hermite elements, prescribing uniform flow at the same outer value
$768/R$ of the radial coordinate in disk units. We subtracted the
computed increments over Stokes drag before dividing by $R^2$.
A small difference $\epsilon_{\rm pair}$ between the computed linear coefficients
contributes $\epsilon_{\rm pair}/R$ to either ordinate. We therefore fitted each by
unweighted least squares to
\[
 \epsilon_{\rm pair}/R+a_0+a_1R+R^2(a_2\ln R+a_3)+R^3(a_4\ln R+a_5).
\]
All coefficients were free. The last two pairs of terms serve to
test the extrapolation. The two fits use the same calculated drags.

\begin{table}
\centering
\setlength{\tabcolsep}{4.6pt}
\begin{tabular}{@{}ccccrrrr@{}}
\hline
 & & & & \multicolumn{2}{c}{$Y_U$} & \multicolumn{2}{c}{$Y_{\delta}$}\\
\cline{5-6}\cline{7-8}
Degree & $R_{\max}$ & Points & Terms & $a_0$ & $a_1$ & $a_0$ & $a_1$\\
\hline
7 & 0.023 & 20 & 5 & $0.01736462$ & $-0.0339385$ & $0.01736462$ & $-0.0118190$\\
8 & 0.023 & 20 & 5 & $0.01736461$ & $-0.0339380$ & $0.01736461$ & $-0.0118186$\\
7 & 0.060 & 24 & 5 & $0.01736460$ & $-0.0339273$ & $0.01736456$ & $-0.0117891$\\
8 & 0.060 & 24 & 5 & $0.01736459$ & $-0.0339268$ & $0.01736455$ & $-0.0117887$\\
7 & 0.060 & 24 & 7 & $0.01736463$ & $-0.0339409$ & $0.01736463$ & $-0.0118303$\\
8 & 0.060 & 24 & 7 & $0.01736461$ & $-0.0339405$ & $0.01736462$ & $-0.0118299$\\
\hline
\multicolumn{4}{l}{Analytical values} & $0.01736463$ & $-0.0339396$ & $0.01736463$ & $-0.0118303$\\
\hline
\end{tabular}
\caption{Intercepts and slopes obtained from pairs of drags at equal
speed, starting at $R=0.00025$. The predicted slopes are $K_*$ for
$Y_U$ and $\delta c_3$ for $Y_{\delta}$. The five-term fit omits
$a_4$ and $a_5$. Each entry is the mean over three test velocities
used to evaluate the force on the same mesh.}
\label{tab:pair}
\end{table}

The fits in table~\ref{tab:pair} assume cancellation of the two
logarithms. To test the cancellation at third order we added a term
$a_L R\ln R$ to the seven-term fit of $Y_{\delta}$. With all 24 points
we obtained $a_L=4.9\times10^{-6}$ and $5.5\times10^{-6}$ for
degrees seven and eight respectively. The estimates of $a_1$ changed
by less than $4\times10^{-5}$, while their spread over the three
test velocities increased from about $5\times10^{-6}$ to about
$10^{-4}$. Thus the numerical comparison is consistent with the
cancellation, but cannot establish that $a_L$ vanishes.

%% file: limits3.tex
\section{Cancellation of the common outer contributions at third order}
\label{app:outer3}
We give details of two points in \sect{sec:cubic}. The first concerns
the expansion close to the body, where the velocity gradient is
unbounded at the edge. The second is the cancellation of outer
contributions in \eql{eq:sub3}. The latter needs more than convergence
of $\vz_R$ in the Dirichlet norm.

\subsection{Expansion of the linear Oseen flow near each body}
The argument leading to \eql{eq:bounds} gives a Taylor expansion of
$q^2\widehat{\vc g}$ at fixed direction to any finite order, uniformly
on the unit ball of $\KK^\perp$. A coefficient of even degree is real
and one of odd degree imaginary for real fields. In the product
$(\vc f,(\MR-I)\vc g)$ the radial measure after extraction of the two
factors $q^{-2}$ is $\dd q$. For $q<1$ the terms of degrees
$0,1,2$ give, respectively, the following integrals of the real,
imaginary and real parts of the multiplier of $\MR-I$, with
$\epsilon=Rc$ and $a_\epsilon=\arctan(1/|\epsilon|)$,
\[
 -|\epsilon|a_\epsilon,\qquad
 -\epsilon(1-|\epsilon|a_\epsilon),\qquad
 -\epsilon^2(1-|\epsilon|a_\epsilon).
\]
At $\epsilon=0$ the products involving $a_\epsilon$ are understood
by continuity. The Taylor remainder is $O(q^3)$ before multiplication. After subtraction
through degree two in $R$, division of the multiplier remainder by
$R^3$ gives a bound $q^{-3}$. Dominated convergence is uniform by
the Taylor bound and for $q>1$ follows by Schwarz's inequality.
This proves the one-sided expansion of $\mathcal A_R$ through $R^3$
without logarithms. For the Oseen drag in \eql{eq:oseenpair} one
can also bound the remainder by $O(R^4)$. The term of degree three
in $q$ gives $-\epsilon/3+\epsilon^3(1-|\epsilon|a_\epsilon)$
on integrating the imaginary part. The remaining $O(q^4)$ cancels
the factor $q^{-4}$ in the bound for the fourth-order remainder
of the multiplier. The same argument for $\vc f$ representing forces
on a fixed ball containing the body gives the local expansion of
$\MR\vc g$ in $H^1$ there. Indeed projection for this ball preserves
the velocity inside, and the $L^2$ norm on the ball is controlled by
the Dirichlet norm.

The term of degree zero in $q$ at order $R$ gives a uniform velocity
$\lambda\ve$ for $\vc g=\ww_0$. The odd part at order $R$ is
$-\Ldr\ww_0$. Since $\ww_0-\SSS$ has no term of order $q^{-1}$ in its
transform at zero, the odd part at order $R^2$ comes entirely from
$\SSS$. It is $\vc U$ in \eql{eq:strain}, as is seen also by expanding
the stream function
$-hy^2(1-\ee^{-\xi})/(r\xi)$ of \eql{eq:point}.
Using $\prj\ve=-\ww_0$ gives
$\gos=\ww_0+R(\lambda\ww_0+\godd)+O(R^2)$.
In particular $\godd$ is odd and has zero resultant. Its first Oseen
correction is even. The odd boundary correction at order $R^2$ is
therefore $\lambda\godd-\prj\vc U$, proving \eql{eq:linnear}.

The two equal leading contributions to the excess dissipation
in \S\,7.1 have different radial distributions. From the point
force above,
\[
 \omega_{\vc O_R,\varphi}=-\frac{2hn}{r^2}(1+\rho/2)
                                     \ee^{-\rho(1-\eta)/2}.
\]
Put $T=(1+\rho/2)\ee^{-\rho/2}$. On removing $-2hn/r^2$ the
odd velocity contributes $T\sinh(\rho\eta/2)$ to the vorticity
and the even velocity less the Stokeslet contributes
$T\cosh(\rho\eta/2)-1$. These parities refer to Cartesian velocity
components. By the estimates below, replacing $\vlin-\ww_0$ by
$\OR-\SSS$ costs $O(R)$ in norm, hence $O(R^{3/2})$ in either
integral of squared vorticity over any ball. With the leading
integrals divided by $d_0\lambda R/2$, their densities in $\rho$
are, on writing $H_v(x)=4(x\cosh x-\sinh x)/x^3$, $H_v(0)=4/3$,
\[
 \begin{aligned}
 p_{\rm o}(\rho)&=2T^2\{H_v(\rho)-H_v(0)\}/\rho^2,\\
 p_{\rm e}(\rho)&=p_{\rm o}(\rho)
  +4\{(T^2+1)H_v(0)-2T H_v(\rho/2)\}/\rho^2 .
 \end{aligned}
\]
Both have integral one. The radii containing half the respective
integrals are $\rho=2.317$ and $9.764$ to three decimal places.
Thus the even correction extends substantially farther from the body.

\subsection{Subtraction of the work integrals before expansion}
\label{sec:subbefore}
For the calculation of the difference of the drags it is convenient
to leave the Oseenlet unexpanded. Put
\[
 \vc a_0=\ww_0-\SSS,\qquad \vc d_Y=\vc Y-\vc A=\godd-\Ldr\vc a_0,\qquad
 \gos=\ww_0+R(\lambda\ww_0+\godd)+R^2\grest.
\]
Both $\vc a_0$ and $\vc d_Y$ belong to $L^2$. In fact $\vc a_0=O(r^{-3})$
at infinity and the singularity of $\SSS$ at the origin is square
integrable. At small $q$, $\widehat{\vc a}_0=O(1)$ by the symmetry
of the measure $\mu_0$ and $\widehat{\godd}=O(q^{-1})$ by
\eql{eq:bounds}. Hence $\Ldr\vc a_0$ and $\godd$ belong to $L^2$
and $\widehat{\vc d}_Y=O(q^{-1})$. At large $r$,
$\vc d_Y=O(r^{-2})$ and $\nabla\vc d_Y=O(r^{-3})$. Indeed the force distribution represented by $\godd$
has zero resultant, and $-\Ldr\vc a_0$ is the difference between the
average of the translates of $\vc A$ with respect to the even
measure $\mu_0$ and $\vc A$ itself.

Use $\MR-I=-R\MR \Ldr$ on the remainders only. We obtain the
following exact representation,
\begin{equation}
 \begin{aligned}
 \vlin&=(1+\lambda R)(\OR+\vc a_0)+R\vc d_Y+R^2\vc h_R,\\
 \vc h_R&=\MR(\grest-\lambda \Ldr\vc a_0-\Ldr\vc d_Y).
 \end{aligned}
 \label{eq:diff3}
\end{equation}
Since $\grest$ converges in $\KK^\perp$ and
$\|\Ldr\vc d_Y\|\leqslant\|\vc d_Y\|_2$, the preceding Fourier bounds
show that $\vc h_R$ is bounded in $\mathcal X$ and converges in
$\HH$ and $L^4$. Its odd part tends to
$\lambda\vc d_Y-\prj\vc U$, since $\Ldr\vc d_Y$ is even.
Equivalently, $\vlin=\ww_0+R(\AR+\vc C_R)$, where
$\vc C_R=\lambda(\OR+\vc a_0)+\vc d_Y+R\vc h_R$ tends to
$\lambda\ww_0+\vc d_Y$ in $\HH$ and $L^4$. Here we have used
\eql{eq:nA} and
$|\OR-\SSS|\leqslant C\min(R,1/r)$ from \eql{eq:point}.

Comparison with \eql{eq:split}, using $\ww=\vlin+R\vnl$, gives
\[
 \BR=\vc C_R+\vnl,\qquad
 \vc B=\lambda\ww_0+\vc d_Y+\vz .
\]
Since $\vc B=\vc b+\ZZ$ and $\vz=(I-\prj)\ZZ$, it follows that
$\vc b=\lambda\ww_0+\vc d_Y-\prj\ZZ$. The last two terms are odd. Thus
\[
 \vc b_{\oddpart}=\vc d_Y-\prj\ZZ,\qquad
 \VV=\vc A+\vc b_{\oddpart}+\ZZ=\vc Y+\vz,
\]
which identifies the two expressions for the first odd correction
in \eql{eq:V} and \sect{sec:log3}.

Consider first $J(\vlin_{\mathrm{o}};\vlin,\vlin)/R$. Use an overbar for the mean of the values for the two bodies. The difference of these integrals is
\[
 J(\delta\vlin_{\mathrm{o}}/R;\vlin_{\mathrm d},\vlin_{\mathrm d})
 +2J(\vlin_{\sph,\mathrm{o}}/R;\overline{\vlin},\delta\vlin).
\]
In the first term $\delta\vlin_{\mathrm{o}}/R=\delta\vc d_Y+R\delta\vc h_{R,\mathrm{o}}$.
The first variation may be integrated since
$\nabla\delta\vc d_Y\in L^{4/3}\cap L^2$, $\AR$ is bounded uniformly
and $\vc C_R$ converges in $L^4$. In the second term the only
part of $\vlin_{\sph,\mathrm{o}}/R$ to which the same argument does
not apply is $(1+\lambda R)\WR$. By \eql{eq:point} and \eql{eq:W},
\[
 |\nabla\WR|\leqslant C/r,\qquad
 |\nabla(\WR-\vc A)|\leqslant CR,\qquad
 R^{-1}\nabla(\WR-\vc A)\longrightarrow\nabla\vc U .
\]
The last limit is pointwise at fixed $r>0$. These bounds follow by expansion for $Rr\leqslant1$ and direct
differentiation for $Rr>1$. Now
$\overline{\ww}_0\,\delta\ww_0$ and $\delta\ww_0/r$ are integrable.
For instance, in the difference quotient of the first integral,
a factor $\AR$ multiplied by $\vlin_{\mathrm d}-\ww_{0,\mathrm d}$
gives a vanishing contribution, bounded by
$C\|\nabla\delta\vc d_Y\|_{4/3}\|\vlin_{\mathrm d}-\ww_{0,\mathrm d}\|_4$.
This avoids integrating a spatially constant bound on $\AR^2$.
For the terms linear in $R$ in
$\overline{\vlin}\,\delta\vlin$ one may use
$\int|\vc f_1||\vc f_2|r^{-1}\vol\leqslant2\|\vc f_1\|\|\vc f_2\|_2$
by Hardy's inequality, with $\vc f_2=\delta\ww_0$ or $\delta\vc d_Y$.
The part $R^2\delta\vc h_R$ of $\delta\vlin$ gives $O(R^{3/2})$
since $\|\WR\|\leqslant\|\AR\|=O(R^{-1/2})$.

Consequently the first variation of the first argument contributes
$\lambda P_1+J(\vc U_0;\ww_0,\ww_0)$ under the difference sign.
The variations of the other two contribute
$2\lambda J(\vc Y;\ww_0,\uu_0)$, the remaining integral being
odd on every ball. Thus
\begin{equation}
 \delta J(\vlin_{\mathrm{o}};\vlin,\vlin)
 =R\delta P_1+R^2\delta\{3\lambda P_1+J(\vc U_0;\ww_0,\ww_0)
                         +\lambda Q(\vc Y)\}+o(R^2).
 \label{eq:tridiff}
\end{equation}

Next put $\vc f_R=\ZZ_R-\ZZ$. We have
\begin{equation}
 (\vz,\vc f_R)=\int\nabla\vz:(\vlin\vlin-\ww_0\ww_0)\vol .
 \label{eq:cross3}
\end{equation}
After subtraction and division by $R$, the term with
$\nabla\delta\vz$ has a limit by the same argument as for
$\nabla\delta\vc d_Y$, since
$\nabla(\vz-\ZZ_\infty)=O(r^{-3})$ at infinity. In the term
with $\nabla\vz_{\sph}$, the common $\AR$ is multiplied by
$\delta\ww_0\in L^2$, and
$(\delta\vlin-\delta\ww_0)/R$ converges in $L^4$ by \eql{eq:diff3}.
Only the even part $\lambda\uu_0$ of the first change in $\vlin$
survives by parity. Hence
\[
 2\delta(\vz,\vc f_R)=4\lambda R\,\delta J(\vz;\ww_0,\uu_0)+o(R)
 =R\,\delta\{4\lambda P_2+2\lambda Q(\vz)\}+o(R).
\]

To identify the logarithms for either body separately, make the
same subtractions on $r>2$, using $(1+\lambda R)\OR$ in place
of the second linear flow in \eql{eq:tridiff}, and subtracting
$\nabla\ZZ_\infty:(\OR\OR-\SSS\SSS)$ in \eql{eq:cross3}.
The estimates just given apply on this domain. The additional
factor $1+\lambda R$ is unnecessary in \eql{eq:cross3}, since
$\OR\to\SSS$ in $L^4(r>2)$. On the fixed ball the local expansion
suffices. In the two integrals removed, the lower limit in $\rho$
is $2R$. From \eql{eq:point} their radial integrands, apart from
the factors $R(1+\lambda R)^3$ and $R$, respectively, have simple
poles with residues $K$ and $\lambda K$ and are otherwise regular
at zero. In the variable $\rho$ the two radial integrands are
$O(\rho^{-3/2})$ and $O(\rho^{-2})$ at infinity, respectively, by
$|\vc O_1|=O(\rho^{-1})$, $|\nabla\vc O_{1,\mathrm{o}}|=O(\rho^{-3/2})$
and \eql{eq:Zfar}. The first gradient bound follows from
$\rho(1-\eta^2)\exp[-\rho(1-\eta)]\leqslant C$ and its reflected form.
After removal of the poles on $2R<\rho<1$ the integrals thus have
finite limits. For the first integral the regular part at the lower
end must be integrated through its term linear in the lower limit
$2R$, since the prefactor in the drag is of order $R^2$.
This gives the logarithms in \eql{eq:log3} and leaves finite
coefficients for the accompanying powers.

The constant in the second subtraction can also be found explicitly.
Use the functions $u,v$ of \eql{eq:point} and put
\[
 \begin{aligned}
 H_Z(u,v)&=\tfrac12(1-3\eta^2)u^2-2\eta n^2uv+\tfrac12\eta^2n^2v^2,\\
 g_Z(\rho)&=\tfrac12\int_{-1}^1
 \{H_Z(u,v)-H_Z(-2\eta/\rho,1/\rho)\}\dd\eta .
 \end{aligned}
\]
The integral of $\nabla\ZZ_\infty:(\vc O_1\vc O_1-\SSS\SSS)$
over $\rho>\epsilon$ is $4\pi h^4\int_\epsilon^\infty g_Z\dd\rho$.
Integration in angle as in \eql{eq:angular} gives
\[
 \begin{aligned}
 \rho^7g_Z={}&-\rho^5/15-2\rho^4+33\rho^3/2-171\rho^2/2+273\rho-408\\
 &+\ee^{-\rho}(16\rho^2+144\rho+384)
 +\ee^{-2\rho}(\rho^3/2+7\rho^2/2+15\rho+24).
 \end{aligned}
\]
Hence $g_Z=-1/(5\rho)+4/35-\rho/21+O(\rho^2)$.
Integrating by parts with the same lower limit as for
\eql{eq:Io}, the finite part in units of $\pi h^4$ is
$-281/225+4(\gamma_E+\ln2)/5$. In particular the poles cancel in
\[
 \int_0^\infty(g_Z-f_{\rm o}/2)\dd\rho=-17/90-(2/15)\ln2 .
\]
This comparison of radial integrals does not require the value of
the common constant in the third-order drag.

\subsection{The common contribution from the Oseen region, including the wake}
\label{sec:rescaled}
Put $\vc q_R=\vz_R-\vz$. Since $(\vz_R,\ZZ_R)=\|\vz_R\|^2$
and $\vc q_R\in\KK$, we have the identity
\begin{equation}
 \|\vz_R\|^2=\|\vz\|^2+2(\vz,\vc f_R)
                +2(\vc q_R,\vc f_R)-\|\vc q_R\|^2 .
 \label{eq:dilate}
\end{equation}
The last two terms can both contribute at order $R$. To calculate their
difference between the two bodies, set
$\vc f^\sharp(\vc\rho)=R^{-1}\vc f(\vc\rho/R)$, so that
$\|\vc f^\sharp\|^2=R^{-1}\|\vc f\|^2$ and $\OR^\sharp=\vc O_1$.

We first show that the odd part of the Oseen disturbance converges
in the Dirichlet norm in the outer variables. The bound $C\rho^{-3/2}$ on the gradient at large
$\rho$, uniform in direction, would leave the divergent majorant
$C^2\dd\rho/\rho$ for the radial integral of its square. Instead, let $m_R=q/(q+\ii Rc)$
be the multiplier of $\MR$. Since $q|m_R-1|\leqslant R$,
$\|(\MR-I)\vc a_0\|\leqslant R\|\vc a_0\|_2$.
Taking the odd part of
$\vlin-\OR=\vc a_0+(\MR-I)\vc a_0+\MR(\gos-\ww_0)$ removes $\vc a_0$
and gives
\begin{equation}
 \|\vlin_{\mathrm{o}}^\sharp-\vc O_{1,\mathrm{o}}\|
 \leqslant\sqrt R\left(\|\vc a_0\|_2+
                 \|(\gos-\ww_0)/R\|\right)=O(\sqrt R).
 \label{eq:strongodd}
\end{equation}
The limit has finite norm. Indeed the odd part of the multiplier
at $R=1$ is $-\ii cq/(q^2+c^2)$, and the integral in the square
of the norm, apart from a constant, is
\[
 \int_{-1}^1(1-c^2)\int_0^\infty
 \frac{c^2 q^2}{(q^2+c^2)^2}\dd q\dd c
 =\frac\pi4\int_{-1}^1(1-c^2)|c|\dd c .
\]
Thus \eql{eq:strongodd} includes the whole wake.

Next, using $\vlin=\ww_0+R(\AR+\vc C_R)$, we find
\[
 \|\vlin\vlin-\ww_0\ww_0-(\OR\OR-\SSS\SSS)\|_2
 \leqslant 2\|\OR-\SSS\|_\infty\|\vc a_0\|_2+
 R\|\vc C_R\|_4\|\vlin+\ww_0+R\AR\|_4=O(R).
\]
The $L^2$ norm of a product of two velocities is multiplied by
$R^{-1/2}$ on passing to the outer variables. Consequently
$\vc f_R^\sharp$ tends strongly in $\HH$ to
\[
 \vc f_\infty=-(-\nabla^2)^{-1}\Pi\Div
                    (\vc O_1\vc O_1-\SSS\SSS).
\]
The tensor difference is square integrable, being $O(\rho^{-1})$
at zero and $O(\rho^{-2})$ at infinity. The two tensors must be
subtracted before taking the norm.

We estimate the rate at which the effect of the boundary condition
on $\vc q_R$ disappears in the outer variables. Put
$\mathcal S_R\vc f(\xx)=R\vc f(R\xx)$, so that
$\|\mathcal S_R\vc f\|=\sqrt R\|\vc f\|$. By the preceding estimate
$\|\vc f_R-\mathcal S_R\vc f_\infty\|=O(R)$. Now
\[
 \vc q_R=(I-\MR\mathcal A_R^{-1}\prj)
       \{(\MR-I)\vz+\MR\vc f_R\}.
\]
Since $\vz-\ZZ_\infty\in L^2$ and $\MR\mathcal S_R=\mathcal S_R\mathcal L_1$,
the field in braces differs by $O(R)$ in $\HH$ from $\qout=\mathcal S_R\vc\Psi$,
where
\[
 \vc\Psi=(\mathcal L_1-I)\ZZ_\infty+\mathcal L_1\vc f_\infty .
\]
The first term has finite norm since $\widehat{\ZZ}_\infty$ is
homogeneous of degree $-2$ and $m_1-1=O(q^{-1})$ at infinity.

For $q>2$ we have $|\widehat{\vc\Psi}|\leqslant
Cq^{-3}(1+\ln q)$. Indeed the transform of $\vc O_1-\SSS$ is
bounded by $C\min(q^{-2},q^{-3})$. Thus the transform of the tensor
difference above is bounded, apart from a constant, by
\[
 \int_{\RR^3}\frac{\min(k^{-2},k^{-3})}{|\qq-\vc k|^2}\dd^3 k
 \leqslant Cq^{-2}(1+\ln q).
\]
The logarithm comes from $k<q/2$. Each of the ranges $q/2<k<2q$
and $k>2q$ gives $O(q^{-2})$. The operator taking the tensor
to $\vc f_\infty$ contributes a further factor $q^{-1}$.

Write $\Lambda_{\log}=1+\ln^2 R$. From
$\widehat{\qout}(\qq)=R^{-2}\widehat{\vc\Psi}(\qq/R)$ it follows that
\[
 \int_{q<1}|\widehat{\qout}|\dd^3q=O(R\Lambda_{\log}),\qquad
 \left(\int_{q>1}q^2|\widehat{\qout}|^2\dd^3q\right)^{1/2}
       =O(R\sqrt{\Lambda_{\log}}).
\]
For $q<2R$ the first integral is $O(R)$ by Schwarz's inequality.
In taking the product with a unit vector in $\KK^\perp$ we may use
\eql{eq:bounds} below $q=1$ and Schwarz's inequality above it.
Thus $\|\prj\qout\|=O(R\Lambda_{\log})$. Boundedness of $\MR\mathcal A_R^{-1}$
now gives
\begin{equation}
 \|\vc q_R-\qout\|=O(R\Lambda_{\log}),\qquad
 \|\vc q_R^\sharp-\vc\Psi\|=O(\sqrt R \Lambda_{\log}).
 \label{eq:strongresponse}
\end{equation}
In particular $\|\vc q_R\|^2/R\to\|\vc\Psi\|^2$.
This limit is strictly positive. Near $\rho=0$, substituting
$\vc O_1=\SSS+\lambda\ve+\vc A+O(\rho)$ gives a Stokes problem
for $\vc\Psi$ with force $\rho^{-2}\vc b$ plus a locally
square-integrable remainder, where
\[
 \rho^{-2}\vc b=-\partial_x\ZZ_\infty-(\SSS\bcdot\nabla)\vc A
                -(\vc A\bcdot\nabla)\SSS-\lambda\partial_x\SSS .
\]
Here $x$ denotes the axial coordinate in outer units.
The convective derivative of $\vc\Psi$ belongs to the remainder
by its finite Dirichlet integral. In the Stokes convolution the shell
$2\rho<|\vc y|<1$ yields a logarithm, since
\[
 \frac1{8\pi}\int_{S^2}(\ve+\eta\er)\bcdot\vc b\,\ang
 =-h^2/5-h^2/5+0+0 .
\]
The four numbers are in the order of the four forces above.
Replacing the kernel by its value at the centre on this shell
costs $O(\rho\int_{2\rho}^1 r^{-2}\dd r)=O(1)$, and the inner
ball contributes $O(1)$ by scaling. Thus
$\vc\Psi=(2h^2/5)\ve\ln\rho+O(1)$.
The square omitted by an early replacement of $\vz_R$ by $\vz$
would therefore affect the separate drags at cubic order.
In particular, the last two terms of \eql{eq:dilate} have sum
\[
 R\{2(\vc\Psi,\vc f_\infty)-\|\vc\Psi\|^2\}
       +O(R^{3/2}\Lambda_{\log}).
\]

Finally, by parity,
\[
 J(\vlin_{\mathrm{o}};\vlin,\vz_R)=J(\vlin_{\mathrm{o}};\vlin_{\mathrm{o}},\vz)+J(\vlin_{\mathrm{o}};\vlin,\vc q_R).
\]
For the first integral we have, with $\vc O_{R,\mathrm{o}}=R\WR$,
\[
 \|\vlin_{\mathrm{o}}\vz-\vc O_{R,\mathrm{o}}\ZZ_\infty\|_2
 \leqslant R\|\vc C_R\|_4\|\vz\|_4+
 \|\vc O_{R,\mathrm{o}}\|_\infty\|\vz-\ZZ_\infty\|_2=O(R).
\]
For the second use $\vlin=\OR+\vc a_0+R\vc C_R$. The last term times
$\vc q_R$ is $O(R)$ in $L^2$ by the uniform $L^4$ bounds.
Since $|\OR|+|\vc a_0|\leqslant C/r$, Hardy's inequality and
\eql{eq:strongresponse} bound
$\|(\OR+\vc a_0)(\vc q_R-\qout)\|_2$ by $CR\Lambda_{\log}$.
Split $\qout$ at $q=1$. Its low-frequency part has supremum
$O(R\Lambda_{\log})$ and $\vc a_0\in L^2$. For the high-frequency part apply
Hardy's inequality again. This gives $\|\vc a_0\qout\|_2=O(R\Lambda_{\log})$,
and hence $\|\vlin\vc q_R-\OR\qout\|_2=O(R\Lambda_{\log})$. Together with
\eql{eq:strongodd} these estimates give
\[
 J(\vlin_{\mathrm{o}};\vlin,\vz_R)
 =R\{J(\vc O_{1,\mathrm{o}};\vc O_{1,\mathrm{o}},\ZZ_\infty)
      +J(\vc O_{1,\mathrm{o}};\vc O_1,\vc\Psi)\}+O(R^{3/2}\Lambda_{\log}).
\]
The two coefficients of $R$ depend only on the common point force.
They need not vanish separately. In the difference of the drags,
\begin{equation}
 R^2\delta\{2(\vc q_R,\vc f_R)-\|\vc q_R\|^2+
                   4J(\vlin_{\mathrm{o}};\vlin,\vz_R)\}
       =O\{R^{7/2}(1+\ln^2 R)\}=o(R^3).
 \label{eq:outerrate}
\end{equation}
The limit fields $\vc\Psi,\vc f_\infty$ and $\vc O_1$ are the
same for the two bodies. This is the reason for the cancellation in
\eql{eq:outerrate}. In contrast, $\vz$ in $2(\vz,\vc f_R)$ depends
on the boundary condition at the body. Its product with $\vc f_R$
must be treated by \eql{eq:cross3}.

\subsection{The remainder in the difference of the drags}
We can now collect the errors in \eql{eq:sub3}. In the following
display $\operatorname{rem}_j$ denotes the remainder after the
terms through $R^j$ have been subtracted. The differences on the
left are formed at fixed $R$ before expanding.
\[
 \begin{aligned}
 \operatorname{rem}_3\,\delta D_{\rm lin} &= O(R^4),\\
 2R\,\operatorname{rem}_2\,\delta J(\vlin_{\mathrm{o}};\vlin,\vlin)&=2R\,o(R^2),\\
 R^2\,\operatorname{rem}_1\,\delta\{2(\vz,\vc f_R)\}&=R^2o(R).
 \end{aligned}
\]
The second line follows from \eql{eq:tridiff} and the third from
the first variation of \eql{eq:cross3}. Adding \eql{eq:outerrate} and
the two errors of order $R^{7/2}$ in \eql{eq:four} leaves $o(R^3)$
in $d_0\delta\mathcal F$. The stronger bound in \eql{eq:outerrate} applies
only to the products displayed there.

\section{The first and second moments of the force distribution}
\label{app:moment}
\subsection{The first moment and the work on a linear velocity field}
Let $\vc g$ represent an axisymmetric force distribution of zero resultant and
zero torque, with symmetric trace-free first moment $\mathsf P$.
Its work on $\vc U_*=\mathsf E\xx$ is $\mathsf P:\mathsf E$.
An isotropic moment has no effect. Differentiation of the Stokeslet
gives, with $\er=\xx/r$,
\[
 \vc g=\frac{3\er}{8\pi r^2}(\er\bcdot\mathsf P\er)+O(r^{-3}),
 \qquad
 \psi[\vc g]=\frac{\mathsf P:\mathsf E}{8\pi}\eta(1-\eta^2)+O(r^{-1}).
\]
Here $\psi[\vc g]$ vanishes on the axis. By the divergence theorem
and the fourth moment of $\er$ over the unit sphere,
\[
 \lim_{L_0\to\infty}\int_{r<L_0}\nabla\vc g:\mathsf E\vol
 =\frac3{8\pi}\int(\er\bcdot\mathsf P\er)
                  (\er\bcdot\mathsf E\er)\ang
 =\tfrac15\mathsf P:\mathsf E .
\]
If the test velocity agrees with $\vc U_*$ throughout this ball
and is continued solenoidally to vanish outside a larger ball,
the remaining four fifths come from the region between them.
The product with $\vc W$ in \eql{eq:M3} includes the whole work.

In fact the fraction $1/5$ is exact for any sphere enclosing the
support of the load. Use as test field $\vc W_L$ the linear flow
$\mathsf E\xx$ inside $r=L$ and the decaying Stokes solution
\eql{eq:strainsph} with $\kappa$ replaced by $L$ outside it.
The pressures, zero inside and $5L^3(3\eta^2-1)/(2r^3)$ outside,
give the surface force $5\mathsf E\er$ on the fluid by the jump
in traction. By reciprocity,
\[
 (\vc g,\vc W_L)=\mathsf P:\mathsf E
 =5\int_{r=L}\vc g\bcdot\mathsf E\er\dd S
 =5\int_{r<L}\nabla\vc g:\mathsf E\vol .
\]
The restriction on support matters for a distributed volume force.

\subsection{The second moment of the Stokes traction}
\label{sec:faxen}
A direct way of seeing how \eql{eq:B3} arises is to take two points
independently distributed with the measure $\dd\mu_0$ of
\sect{sec:cubic}. Denote an average over the pair by angular brackets
and let $x,y$ be the axial separation and the transverse distance
between them, with $r^2=x^2+y^2$ and $\eta=x/r$. Since
$\ww_0=\SSS*\mu_0$, the work of the force distribution
$-d_0\ve\dd\mu_0$ on $\MR\ww_0$ is
$B(R)=-d_0\langle\ve\bcdot\OR\rangle$. The separation is bounded and the singular term proportional to
$1/r$ has a finite mean by finiteness of the Stokes drag. The
remainder may therefore be expanded under the integral. In the axial
velocity the terms odd in $x$ disappear on averaging. Applying
$y^{-1}\partial_y$ to the stream function in appendix~\ref{app:outer3}
then gives
\[
 B_2^{\rm lin}=\frac{d_0h}{24}\langle r(3+\eta^4)\rangle,\qquad
 B_3^{\rm lin}=-\frac{d_0h}{48}\langle y^2+2x^2\rangle .
\]
The weight in $B_3^{\rm lin}$ has a simple interpretation. Put
$\xx=x\ve+\xx_\perp$, $y=|\xx_\perp|$, and consider the regular
quadratic Stokes flow
\[
 \vc Q=(y^2+2x^2)\ve-2x\xx_\perp,\qquad
 \Div\vc Q=0,\qquad \nabla^2\vc Q=8\ve .
\]
For a prescribed Stokes velocity $\uu^{\rm ext}$ of degree at most two, the
reciprocal theorem applied to the disturbance and the translating
body gives the axial force on the fixed body, in units of the common
Stokes drag, as
\[
 \int u_x^{\rm ext}(\vc\xi)\dd\mu_0(\vc\xi)
 =u_x^{\rm ext}(\vc 0)+\tfrac16(\mathcal D_i^{\rm F} u_x^{\rm ext})(\vc 0),\qquad
 \mathcal D_{\rm d}^{\rm F}=\nabla_\perp^2,\quad
 \mathcal D_{\sph}^{\rm F}=\kappa^2\nabla^2 .
\]
This form of Fax\'en's law follows at once from the second moments
in \eql{eq:sinc} (cf.\ \citealt[pp.~226--227]{HB83}). For two
independent points $\vc\xi,\vc\eta$ the mixed term in
$Q_x(\vc\xi-\vc\eta)$ has zero mean. Hence
\[
 \langle y^2+2x^2\rangle
 =2\int Q_x(\vc\xi)\dd\mu_0(\vc\xi)
 =\begin{cases}
  4/3 & \text{for the disk},\\
  8\kappa^2/3 & \text{for the sphere}.
 \end{cases}
\]
Thus $\delta B_3^{\rm lin}=-d_0h(1-2\kappa^2)/36$, as in \eql{eq:B3}.
Only the regular polynomial field has been used in applying the
reciprocal theorem.

The same pair gives an independent evaluation of the finite part in
\eql{eq:dyad}. For separation $\vc d$ use
$\int_0^\infty\{\cos(q\vc n\bcdot\vc d)-1\}\dd q/q^2
=-\pi|\vc n\bcdot\vc d|/2$, with $\vc n=\qq/q$.
Under the angular measure $|\vc n\bcdot\vc d|\ang/(2\pi r)$,
the second and fourth moments of $c$ are $(1+\eta^2)/4$ and
$1/8+\eta^2/4-\eta^4/24$, by integration about $\vc d$.
Averaging $(1-c^2)(1-3c^2/2)$ therefore gives
\[
 J_E=-\frac{d_0^2}{128\pi}\langle r(9-4\eta^2-\eta^4)\rangle .
\]
A chord between two independent uniform points on the unit sphere
has density $r/2$ on $(0,2)$ and isotropic direction independent
of length. Projection reduces its mean length from $4/3$ to
$(4/3)(\pi/4)=\pi/3$, with $\eta=0$ after projection. For the sphere
of radius $\kappa$ the mean is $4\kappa/3$. These give the two
values of $J_E$ following \eql{eq:dyad}.

This result gives the rate at which the surface term in \eql{eq:JL}
converges. In the convolution for $\ZZ-\ZZ_\infty$ the tensor
$\ww_0\ww_0-\SSS\SSS$ is integrable and its axial moment is $J_E$.
Its isotropic part drops out. Differentiating the point-force
solution gives the leading velocity $J_E(3\eta^2-1)\er/(8\pi r^2)$,
pressure $J_E(3\eta^2-1)/(4\pi r^3)$ and vorticity
$6J_E\eta n\ep/(8\pi r^3)$. The errors are of smaller order by
splitting the convolution as after \eql{eq:Zfar}. Substitution gives
$J_L=J_{\rm s}+2hJ_E/(5L)+o(L^{-1})$, hence the disk correction
is $-24/(5\pi L)$.

\subsection{Evaluation of the first moment by a straining flow}
For the disk write $\psi_0=ef(s)$, $\Phi=te g(s)$, where
\[
 f=(D_s\alpha-s)/\pi,\qquad g=(sD_s\beta-s^2)/\pi .
\]
Since $\LL\psi_0=4se/(\pi H)$, the two angular integrals required
in \eql{eq:strainintegral} are
\[
 \int_0^1\frac{t^2e}{H}\dd t=\frac23-\pi g,\qquad
 \int_0^1\frac{(1-3t^2)e}{H}\dd t=\frac{\pi D_s g'}s .
\]
With $f'=2s\alpha/\pi$ and $s\beta=(\pi g+s^2)/D_s$ we obtain
\begin{equation}
 \frac{I_{\rm str,d}}{16}=\int_0^\infty
 \left\{\frac{2s}3-\frac{8s^2}{3\pi D_s}
          +\left(2-\frac{10}{3D_s}\right)g\right\}g'\dd s .
 \label{eq:momentint}
\end{equation}
One may retain a finite upper limit $L$ in this calculation.
Set $X_g=(f+sg)/D_s$ and denote the resulting integral, including
the factor 16, by $I_{\rm str,d}(L)$. The radial functions satisfy
\[
 X_g'=2g/D_s,\qquad (s^2g')'=4sg'-X_g'.
\]
The integrand on the right of \eql{eq:momentint} reduces to
$2s(2f+3sg)g'/(3D_s)$. The two derivative identities then give
\[
 I_{\rm str,d}(L)=\frac83 X_g(L)\{X_g(L)+2L^2g'(L)\}.
\]
Both sides vanish at zero, while $X_g\to1/2$ and $L^2g'(L)\to0$.
Thus $I_{\rm str,d}=2/3$, in agreement with the surface calculation
in appendix~\ref{app:edge}. The approach to the limit is slow,
\[
 I_{\rm str,d}(L)=\frac23-\frac{128}{45\pi L}
                    +\frac{128}{45\pi^2 L^2}+O(L^{-3}).
\]
Here $s=L$ is a spheroid with semi-axes $L$ and $\sqrt{1+L^2}$.
For the sphere denote the radial factors by $f_{\sph},g_{\sph}$ as
in \eql{eq:strainsph}. Now $-\LL\psi_0/y^2=-3\kappa/(2s^3)$ and the
integrals of $2t^2e$ and $(1-3t^2)e$ from 0 to 1 are both $4/15$.
Thus
\[
 I_{\rm str,\sph}=\frac{8\pi\kappa}{5}
 \int_\kappa^\infty\frac{(f_{\sph}g_{\sph})'}{s^3}\dd s=\frac{21\pi\kappa^3}{20}.
\]
With upper limit $L$ the fraction of the last integral retained is
$1-v(40-15v-7v^3+3v^5)/21$, where $v=\kappa/L$.

\subsection{Evaluation of the first moment from the far-field expansion}
An independent verification is furnished by the term of degree zero in the
stream function of $\VV$. From
\eql{eq:linnear},
\[
 \VV+\Ldr\ww_0=\godd-\prj\ZZ+\ZZ .
\]
The first two fields represent force distributions supported on
the body, each with zero resultant. In the difference of the last fields the source is
$-\Div\delta(\ww_0\ww_0)$, with $\delta(\ww_0\ww_0)=O(r^{-4})$.
The contraction of the first moment of the combined forces with
$\mathsf E$ is just $\delta\mathcal M$ by \eql{eq:M3}. The isotropic part
gives no velocity. Since the stream function of a unit axial point
force is $y^2/(8\pi r)$, its negative axial derivative gives
\begin{equation}
 \delta\psi[\VV+\Ldr\ww_0]=\frac{\delta\mathcal M}{8\pi}\eta(1-\eta^2)+o(1).
 \label{eq:farcheck}
\end{equation}
In deriving this relation the first moment of the force distribution
of compact support is defined by its work on a linear velocity field. For the volume term one
may differentiate the Stokeslet and convolve with the integrable
tensor difference. Its leading coefficient is the integral of this
tensor.

For the disk expand \eql{eq:P} at large $s$. Its constant term divided
by $te$ is $\frac{1}{\pi^3}\left(8-11\pi^2/6\right)$. Conversion of the leading term
from $s,t$ to $r,\eta$ adds $h(1+\eta^2)/8$ to the coefficient of
$\eta(1-\eta^2)$, since $r^2\eta(1-\eta^2)=te\{s^2+(1+t^2)/2+O(s^{-2})\}$.
The part $xG_h$ adds $\int_0^1u\sigma(u)\dd u=(\pi^2-8)/\pi^3$,
by \eql{eq:abel}, while $F_h$ tends to zero. Thus the constant terms
of $\psi[\VV]$ divided by $\eta(1-\eta^2)$ are
$(3\eta^2-7)/(12\pi)$ and $-3\kappa^3/32$ for disk and sphere.
For $-\Ldr\ww_0$ use the quadratic term of \eql{eq:sinc}. Its contribution
to the difference is obtained by applying
$\{\partial_y^2-y^{-1}\partial_y-\kappa^2\LL\}/6$ to
$\psi[\vc A]=-hxy^2/(4r)$. We obtain
\begin{equation}
 \frac{\delta\mathcal M}{8\pi}=\frac{3\eta^2-7}{12\pi}+\frac{3\kappa^3}{32}
                -\frac h{24}(1+3\eta^2-4\kappa^2).
 \label{eq:const3}
\end{equation}
All dependence on $\eta$ cancels and the result agrees with
\eql{eq:difference3}.

\subsection{Two ways of extracting the cubic difference from the first correction}
Define $C(\eta)=\lim_{r\to\infty}\delta\psi[\VV]/\{\eta(1-\eta^2)\}$
for $0<\eta<1$. From the terms preceding \eql{eq:const3},
\[
 C(\eta)=A_c+B_c\eta^2=\frac{3\eta^2-7}{12\pi}+\frac{3\kappa^3}{32}.
\]
In \eql{eq:const3}, setting $\eta^2=1/3$ gives
$\delta\mathcal M/(8\pi)=C(1/\sqrt3)+3\delta B_3^{\rm lin}/d_0$
by \eql{eq:B3}. Consequently
\[
 K_*=\delta c_3-4\lambda\delta c_2
 =\frac{\delta\mathcal M}{24\pi}-\frac{\delta B_3^{\rm lin}}{d_0}
 =\frac13 C(1/\sqrt3)=-\frac1{6\pi}+\frac{\kappa^3}{32}.
\]
Thus the stream function on a single cone suffices. Taking the curl
instead gives $r^3\delta\omega_{V,\varphi}/(\eta n)
=6A_c+(20\eta^2-6)B_c+O(1/r)$, also obtained directly from
appendix~\ref{app:integrals}. Consequently
\[
 K_*=\lim_{r\to\infty}\frac{r^3\delta\omega_{V,\varphi}(r,\eta)}{18\eta n},
 \qquad \eta=\sqrt{2/5}.
\]
Neither limit requires the second velocity correction.

For comparison with \citet{RSB08}, write
$Q_j(\eta)=\int_{-1}^{\eta}P_j(t)\dd t$ with $P_j$ a Legendre
polynomial. The terms of degree zero in $\psi[\VV]$ in disk units are
\[
 \frac{20}{21\pi}Q_2-\frac{2}{7\pi}Q_4\quad\hbox{and}\quad
 \frac{3\kappa^3}{16}Q_2
\]
for disk and sphere, respectively. Thus one must project onto $Q_2$
to identify the coefficient $D_0^{\rm RSB}D_3^{\rm RSB}/8$.
The additional $Q_4$ term cannot be absorbed into that coefficient.
It has zero projection in the axial force integrals since both
$\int_{-1}^1(1+\eta^2)P_4\dd\eta$ and
$\int_{-1}^1\eta Q_4\dd\eta$ vanish. On changing the unit of length
to $b_0$, the constant term of the first stream function correction
is divided by $\kappa^3$ and $D_0^{\rm RSB}=3$. Combining this projection
with the force relation at the end of \sect{sec:log3} gives
\[
 \begin{aligned}
 (D_{3,\rm d}^{\rm RSB},D_{3,\sph}^{\rm RSB})&=(15\pi^2/112,1/2),\\
 (D_{4,\rm d}^{\rm RSB},D_{4,\sph}^{\rm RSB})
 &=\left(\frac32\left\{\frac{\delta c_2}{\kappa^2}
 -\frac{11}{1600}-\frac{3\pi^2}{448}\right\},-\frac{153}{3200}\right).
 \end{aligned}
\]
The second line is inferred from the drag. For the degree-zero
difference $C_2^Q Q_2+C_4^Q Q_4$ in disk units, the first cone
formula reads $K_*=-C_2^Q/6+C_4^Q/36$.

\subsection{Surface terms at finite radius}
The following example illustrates why it is necessary to form
the difference in \eql{eq:Q} on a common sphere. Use the radius
of the sphere itself as unit in this paragraph. Division of the
stream functions of $\vc Y$ and $\vz$ by $\eta(1-\eta^2)$ gives
$-3(r^2-2+r^{-2})/16$ and $(9r-15+3/r+3/r^2)/32$ for $r>1$.
Substitution in the integrals preceding \eql{eq:sub3} gives
\[
 \begin{aligned}
 Q_L(\vc Y)/\pi&=3L/2-6/5-2/(5L)+1/(10L^3),\\
 Q_L(\vz)/\pi&=-(27/40)\ln L-3/10+3/(8L)+O(L^{-2}),\\
 P_1(L)/\pi&=-(27/40)\ln L-3/16+O(L^{-2}),\\
 P_2(L)/\pi&=141/400-999/(640L)+O(L^{-2}),\\
 J_L(\vc U_0;\ww_0,\ww_0)/\pi&=81L/160-15/32+1/(80L)+O(L^{-2}).
 \end{aligned}
\]
Here the subscript on the trilinear form restricts the integration
to $r<L$. In particular the constant in $(Q_L(\vz)-P_1(L))/\pi$
is $-9/80=-4h^3/15$ in these units.

Returning to common units, write $z_0$ for the coefficient of
$\eta(1-\eta^2)$ at degree zero in $\psi[\vz]$. Subtracting the
corresponding term of $\psi[\vc Y]$ from that of $\psi[\VV]$ gives
$z_0=-5/(6\pi)$ for the disk and $-15\kappa^3/32$ for the sphere.
The next term of $\psi[\vz]$ after $h^2r\eta(1-\eta^2)/2$ is
therefore $z_0\eta(1-\eta^2)$. Integration in angle yields
\[
 \begin{aligned}
 Q_L(\vz)-P_1(L)&=-4\pi h^3/15-16\pi h z_0/(15L)+O(L^{-2}),\\
 P_2-P_2(L)&=74\pi h^4/(15L)+64\pi h^2 z_0/(5L^2)+O(L^{-3}).
 \end{aligned}
\]
The first inverse power of $L$ thus cancels in the difference of
the two tails of $P_2$ but survives in the other comparison.

%% file: checks.tex
\section{Verification of the coefficients in the drag expansion}
\label{app:checks}
\subsection{Direct quadratures and solutions of the Oseen equations}
We verify the coefficients in three ways without fitting the drag obtained
from the Navier--Stokes equations. The first dispenses with the
integrals $V_{\rm p},Q_{\rm p},Y_{\rm p}$ in \eql{eq:Ep}. Put
\[
 f_{\rm p}(s,t)=\frac{4\pi H(\LL P)^2}{D_s e},\qquad
 A(t)=\frac{16}{\pi}t^2e .
\]
On subtracting the first two terms of $f_{\rm p}$ at infinity,
\eql{eq:Eh} becomes
\begin{equation}
 E_{\rm p}=\int_0^1\left\{\int_0^1 f_{\rm p}\dd s+
 \int_1^\infty\left[f_{\rm p}-A(t)
 \left(1-\frac{12}{\pi s}\right)\right]\dd s-A(t)\right\}\dd t .
 \label{eq:quadcheck}
\end{equation}
The last term accounts for the lower limit of the subtraction.
We divided the unit square along its diagonal, putting
$(s,t)=(zv,z)$ and $(z,zv)$ in the two triangles, and used $s=1/v$
in the second integral. We integrated $\sigma^2$ in \eql{eq:Eh}
with $u=1-v^2$ and evaluated $I_{\rm o}$ from \eql{eq:density}
with the pole at the origin subtracted. Integration of the three
surface terms in \eql{eq:JL} then completes the calculation of $c_2$
by \eql{eq:balance}.

For the second test we solved the linear Oseen equations for the
disk by omitting convection by the disturbance in the calculation of
\sect{sec:numerics}. At $R=2^{-j}/10$, $0\leqslant j\leqslant5$, we fitted
a quartic in $R$ to $(F_{{\rm lin},\rm d}-1)/R$ with all coefficients free.
The coefficients of $R$ and $R^2$ in the fit give the two corrections
to $1+\lambda R$ in \eql{eq:oseenpair}.

Finally we computed the contribution of the second Oseen disturbance
for the sphere from equation (23) of \citet{O26}, before the second
application of Green's identity. Write $C_{\sph}$ for $C$ of that paper and put
$\omega_{\sph}=\Delta_5 C_{\sph}$, where $\Delta_5$ is the
five-dimensional Laplacian acting on an axisymmetric scalar.
We expanded $\rho C_{\sph}$ and $\rho^3\omega_{\sph}$ in Gegenbauer polynomials of
index $3/2$ and used finite differences in $\ln\rho$, subtracting
$9\eta/32$ and $-27\eta/16$, respectively, before differencing. Equation
(22) of that paper gives, in its notation,
\[
 \begin{aligned}
 c_{3,\sph}&=\tfrac94 K_2-\tfrac{223}{3200}+2\mathcal N_{\sph},\qquad
 K_2=\tfrac9{80}\gamma_E+\tfrac3{16}\ln2-\tfrac{261}{1600},\\
 \mathcal N_{\sph}&=\int_0^1\left(F_T+\tfrac{27}{640}\right)
                 \frac{\dd\rho}{\rho}+
                 \int_1^\infty F_T\frac{\dd\rho}{\rho}.
 \end{aligned}
\]
Here $F_T$ is the angular integral in equation (23) of \citet{O26}.
Eliminating $c_{3,\sph}$ between this expression and \eql{eq:sphere3}
relates the integral to $\Gamma$,
\[
 \mathcal N_{\sph}=\Gamma+\frac{27}{640}\gamma_E-\frac{1439}{17920}.
\]
If the point force is normalised to $8\pi$ instead of $6\pi$, its
cubic contribution must be multiplied by $(3/4)^3=27/64$ to give
$\mathcal N_{\sph}$ with the same radial subtraction.
We use this relation only for comparison after the integrations.
The subtraction at zero is made after angular integration. For a
lower limit $\epsilon$ we integrate the missing interval using the
approximation $F_T+27/640\simeq\rho(A_T\ln\rho+B_T)$, with $A_T,B_T$
determined from the computed density at $\epsilon$ and the node
closest to $\epsilon\exp(0.55)$ on the logarithmic mesh. We also
calculate $K_2$ by the corresponding quadrature for the point force.
This calculation uses no value of $\Gamma$.

\begin{table}
\centering
\setlength{\tabcolsep}{5pt}
\begin{tabular}{lrrr}
\hline
Quantity & First calculation & Second calculation & Analytical value\\
\hline
$c_2$ & $0.1261978610174$ & $0.1261978610174$ & $0.1261978610174$\\
$D_{2,\rm d}/d_0$ & $-0.0028454831$ & $-0.0028454846$ & $-0.0028454830$\\
$D_{3,\rm d}/d_0$ & $0.001304743$ & $0.001304607$ & $0.001304740$\\
$c_{3,\sph}$ & $-0.10923201995$ & $-0.10923201894$ & $-0.10923202236$\\
$\Gamma$ & $0.00042882625374$ & $0.00042882625374$ & $0.00042882625374$\\
\hline
\end{tabular}
\caption{Numerical verification of \eql{eq:c2}, \eql{eq:oseenpair} and \eql{eq:sphere3}.
For $c_2$ we used 28 and 46 Gauss points in each variable.
For the Oseen drag the numbers of intervals in $t$ and the values
of $\Lambda$ were $(64,1024)$ and $(72,2048)$. For $c_{3,\sph}$ the
numbers of radial nodes and angular modes were $(1401,90)$ and
$(1701,98)$ with $2\times10^{-5}$ and $10^{-5}$ as lower limits of
$\rho$ and 1280 as upper limit. For $\Gamma$ the steps in each
transformed variable were $1/32$ and $1/42$ for the double integrals.
The last column uses the one-dimensional quadrature for $\Gamma$.}
\label{tab:checks}
\end{table}

For comparison we evaluated $\Gamma$ by two quadratures. In the
first we used the one-dimensional integrals of dilogarithms following
equation (43) of \citet{O26}. In the second we integrated the three
real double integrals in (43) directly. Their common form is
\[
 \begin{aligned}
 I_{ij}&=\int_0^\infty\!\int_0^\infty
       \frac{\ln(1+P_{ij}/Q_{ij})}{P_{ij}}\dd x\dd y,\qquad
 (i,j)=(1,0),(0,0),(1,1),\\
 P_{ij}&=(1+i-j)x(x+2)+(2-i)(y+j)(y+1),\\
 Q_{ij}&=(x+i)(y+j)(x+y+3).
 \end{aligned}
\]
We used $x=\exp(\pi\sinh t)$ and the same transformation for $y$.
The constants in equation (34) of that paper are
$-I_{10}/2,-I_{00}/4,-I_{11}/4$, in that order.
The two quadratures agree to the figures shown in table~\ref{tab:checks}.
They share the Fourier reduction of the integral. The calculation of
$\mathcal N_{\sph}$ bypasses that reduction and the second use of Green's
identity, but retains the matching conditions and the finite part
in (23). Its two estimates of $c_{3,\sph}$ differ from \eql{eq:sphere3}
by less than $3.5\times10^{-9}$. This comparison tests the evaluation
of the common contribution, independently of the fits to the drag.

\subsection{The Oseen drag on the disk from Hocking's integral equations}
\label{sec:hocking}
In equations (6)--(9) of \citet{H59} write
$K_{\rm H}=R/2=\Red/4$ and put $r_{12}=|\xx-\vc\xi|$, $w=K_{\rm H}r_{12}$.
With $\xx$ in the plane of the unit disk and integration over the
disk, the equations for the two densities $m_{\rm H},M_{\rm H}$ are
\[
 \begin{aligned}
 \int\left\{\frac{\ee^{-w}}{r_{12}}m_{\rm H}
 +2\frac{(1+w+w^2)\ee^{-w}-1}{r_{12}^3}M_{\rm H}\right\}\dd^2\xi&=2,\\
 \int\left\{\frac{1-\ee^{-w}}{2w}m_{\rm H}
 -K_{\rm H}\frac{\ee^{-w}}{r_{12}}M_{\rm H}\right\}\dd^2\xi&=C_{\rm H}(K_{\rm H}),
 \qquad M_{\rm H}(1)=0.
 \end{aligned}
\]
Here $C_{\rm H}$ is constant over the disk. Expand the densities as
$m_{\rm H}=\sum_{j\geqslant0} K_{\rm H}^j f_j$ and
$M_{\rm H}=\sum_{j\geqslant0} K_{\rm H}^j g_j$. Put $r=|\xx|$ and write
$(T_j^{\rm H} f)(\xx)=\int_{|\vc\xi|<1}r_{12}^j f(\vc\xi)\dd^2\xi$.
Let a bar denote the average with respect to the measure
$\dd\mu_0=\dd^2\xi/(2\pi\sqrt{1-|\vc\xi|^2})$. Since the potential
of this measure is $\pi/2$ on the disk and the kernel of $T_{-1}^{\rm H}$ is
symmetric, the coefficient of $K_{\rm H}^j$ in the normalised drag is
\[
 a_j^{\rm H}=\tfrac{\pi}{4}T_0^{\rm H} f_j=\tfrac12\overline{T_{-1}^{\rm H} f_j}.
\]
This projection dispenses with the inversion of $T_{-1}^{\rm H}$ for $f_2$ and $f_3$.

At the first two orders
\[
 f_0=\frac{2}{\pi^2\sqrt{1-r^2}},\qquad T_{-1}^{\rm H}f_0=2,\qquad
 f_1=2\lambda f_0,\qquad \lambda=1/\pi .
\]
Since $\nabla_\perp^2 T_1^{\rm H} f_0=2$, $(T_1^{\rm H} f_0)(0)=1$ and
$\overline{r^2}=2/3$, we have $T_1^{\rm H} f_0=1+r^2/2$ and
$T_2^{\rm H} f_0=4\lambda(r^2+2/3)$. Up to constants independent of $r$,
the second integral equation gives
\[
 T_{-1}^{\rm H}g_0\doteq-\tfrac14 T_1^{\rm H} f_0,\qquad
 T_{-1}^{\rm H}g_1\doteq\tfrac1{12}T_2^{\rm H} f_0-\tfrac14 T_1^{\rm H} f_1 .
\]
The constants are fixed by $g_j(1)=0$. Thus
\[
 g_0=\frac{\sqrt{1-r^2}}{2\pi^2},\qquad T_{-1}^{\rm H}g_0=\tfrac14-\tfrac18 r^2,
 \qquad g_1=-\tfrac23\lambda g_0 .
\]
To verify the potential, write $4g_0(\vc\xi)=(1-|\vc\xi|^2)f_0(\vc\xi)$
and use $4T_{-1}^{\rm H}g_0=(1-r^2)T_{-1}^{\rm H}f_0+2\xx\bcdot\nabla_\perp T_1^{\rm H} f_0-T_1^{\rm H} f_0$.
The kernel multiplying $M_{\rm H}$ in the first equation starts with
$K_{\rm H}^2/r_{12}-4K_{\rm H}^3/3$. Equating coefficients now gives
\[
 \begin{aligned}
 T_{-1}^{\rm H}f_2&=T_0^{\rm H} f_1-\tfrac12 T_1^{\rm H} f_0-T_{-1}^{\rm H}g_0,\\
 T_{-1}^{\rm H}f_3&=T_0^{\rm H} f_2-\tfrac12 T_1^{\rm H} f_1+\tfrac16 T_2^{\rm H} f_0-T_{-1}^{\rm H}g_1+\tfrac43 T_0^{\rm H}g_0 .
 \end{aligned}
\]
Taking the mean and using $T_0^{\rm H}g_0=\lambda/3$, we obtain
\[
 a_1^{\rm H}=2\lambda,\qquad a_2^{\rm H}=4\lambda^2-\tfrac5{12},\qquad
 a_3^{\rm H}=8\lambda^3-\tfrac79\lambda.
\]
For \eql{eq:oseenpair} and equation (19) of \citet{H59}, respectively, we have
\[
 \frac{D_{j,\rm d}}{d_0}=\frac{a_j^{\rm H}}{2^j},\qquad
 [\Red^j]F_{{\rm lin},\rm d}(\Red/2)=\frac{a_j^{\rm H}}{4^j},
 \qquad j=1,2,3.
\]

%% file: references.bib
@article{PP57,
 author = {Proudman, I. and Pearson, J. R. A.}, year = {1957},
 title = {Expansions at small {Reynolds} numbers for the flow past a sphere and a circular cylinder},
 journal = {J. Fluid Mech.}, volume = {2}, pages = {237--262},
 doi = {10.1017/S0022112057000105}
}

@article{B61,
 author = {Breach, D. R.}, year = {1961},
 title = {Slow flow past ellipsoids of revolution},
 journal = {J. Fluid Mech.}, volume = {10}, pages = {306--314},
 doi = {10.1017/S0022112061000251}
}

@article{BC63,
 author = {Brenner, H. and Cox, R. G.}, year = {1963},
 title = {The resistance to a particle of arbitrary shape in translational motion at small {Reynolds} numbers},
 journal = {J. Fluid Mech.}, volume = {17}, pages = {561--595},
 doi = {10.1017/S002211206300152X}
}

@article{C65,
 author = {Cox, R. G.}, year = {1965},
 title = {The steady motion of a particle of arbitrary shape at small {Reynolds} numbers},
 journal = {J. Fluid Mech.}, volume = {23}, pages = {625--643},
 doi = {10.1017/S0022112065001593}
}

@article{CB69,
 author = {Chester, W. and Breach, D. R.}, year = {1969},
 title = {On the flow past a sphere at low {Reynolds} number},
 journal = {J. Fluid Mech.}, volume = {37}, pages = {751--760},
 note = {With an appendix by {I. Proudman}},
 doi = {10.1017/S0022112069000851}
}

@article{N75,
 author = {Naruse, H.}, year = {1975},
 title = {Low {Reynolds} number flow past a body with point symmetry},
 journal = {J. Phys. Soc. Japan}, volume = {38}, pages = {1501--1507},
 doi = {10.1143/JPSJ.38.1501}
}

@article{MK83,
 author = {Miyagi, T. and Kamei, T.}, year = {1983},
 title = {The standing vortex behind a disk normal to uniform flow at small {Reynolds} number},
 journal = {J. Fluid Mech.}, volume = {134}, pages = {221--230},
 doi = {10.1017/S0022112083003328}
}

@misc{O26,
 author = {Osiptsov, A. A.}, year = {2026},
 title = {Low-{Reynolds}-number drag on a sphere to cubic order},
 howpublished = {Preprint, \href{https://arxiv.org/abs/2612.26369v2}{arXiv:2612.26369v2}},
 url = {https://arxiv.org/abs/2612.26369v2},
 doi = {10.48550/arXiv.2612.26369}
}

@book{Bat67,
 author = {Batchelor, G. K.}, year = {1967},
 title = {An Introduction to Fluid Dynamics},
 publisher = {Cambridge University Press}
}

@article{C90,
 author = {Chester, W.}, year = {1990},
 title = {A general theory for the motion of a body through a fluid at low {Reynolds} number},
 journal = {Proc. R. Soc. Lond. A}, volume = {430}, pages = {89--104},
 doi = {10.1098/rspa.1990.0082}
}

@article{M66,
 author = {Michael, P.}, year = {1966},
 title = {Steady motion of a disk in a viscous fluid},
 journal = {Phys. Fluids}, volume = {9}, pages = {466},
 note = {See also {Brookhaven National Laboratory} report {BNL-9595} (1965), equations (11)--(12) and table {I}},
 doi = {10.1063/1.1761699}
}

@article{RW71,
 author = {Roos, F. W. and Willmarth, W. W.}, year = {1971},
 title = {Some experimental results on sphere and disk drag},
 journal = {AIAA J.}, volume = {9}, pages = {285--291},
 doi = {10.2514/3.6164}
}

@article{SK08,
 author = {Shenoy, A. R. and Kleinstreuer, C.}, year = {2008},
 title = {Flow over a thin circular disk at low to moderate {Reynolds} numbers},
 journal = {J. Fluid Mech.}, volume = {605}, pages = {253--262},
 doi = {10.1017/S0022112008001626}
}

@article{S11,
 author = {Sazonov, L. I.}, year = {2011},
 title = {The three-dimensional stationary flow problem at small {Reynolds} numbers},
 journal = {Izv. Math.}, volume = {75}, pages = {1185--1214},
 doi = {10.1070/IM2011v075n06ABEH002569}
}

@article{RSB08,
  author = {Roper, M. and Squires, T. M. and Brenner, M. P.},
  title = {Symmetry unbreaking in the shapes of perfect projectiles},
  journal = {Phys. Fluids},
  volume = {20},
  pages = {093606},
  year = {2008},
  doi = {10.1063/1.2982500}
}

@article{NA93,
  author = {Natarajan, R. and Acrivos, A.},
  title = {The instability of the steady flow past spheres and disks},
  journal = {J. Fluid Mech.},
  volume = {254},
  pages = {323--344},
  year = {1993},
  doi = {10.1017/S0022112093002150}
}

@article{PHD96,
  author = {Pulley, J. W. and Hussey, R. G. and Davis, A. M. J.},
  title = {Low nonzero {Reynolds} number drag of a thin disk settling axisymmetrically within a cylindrical outer boundary},
  journal = {Phys. Fluids},
  volume = {8},
  pages = {2275--2283},
  year = {1996},
  doi = {10.1063/1.869014}
}

@article{DW71,
  author = {Dennis, S. C. R. and Walker, J. D. A.},
  title = {Calculation of the steady flow past a sphere at low and moderate {Reynolds} numbers},
  journal = {J. Fluid Mech.},
  volume = {48},
  pages = {771--789},
  year = {1971},
  doi = {10.1017/S0022112071001848}
}

@article{H59,
 author = {Hocking, L. M.}, year = {1959},
 title = {The {Oseen} flow past a circular disk},
 journal = {Q. J. Mech. Appl. Maths}, volume = {12}, pages = {464--475},
 doi = {10.1093/qjmam/12.4.464}
}

@article{VD70,
 author = {Van Dyke, M.}, year = {1970},
 title = {Extension of {Goldstein}'s series for the {Oseen} drag of a sphere},
 journal = {J. Fluid Mech.}, volume = {44}, pages = {365--372},
 doi = {10.1017/S0022112070001878}
}

@article{R49,
 author = {Roscoe, R.}, year = {1949},
 title = {The flow of viscous fluids round plane obstacles},
 journal = {Phil. Mag.}, volume = {40}, pages = {338--351},
 doi = {10.1080/14786444908561255}
}

@article{A55,
 author = {Aoi, T.}, year = {1955},
 title = {The steady flow of viscous fluid past a fixed spheroidal obstacle at small {Reynolds} numbers},
 journal = {J. Phys. Soc. Japan}, volume = {10}, pages = {119--129},
 doi = {10.1143/JPSJ.10.119}
}

@article{HB66,
 author = {Brenner, H.}, year = {1966},
 title = {Hydrodynamic resistance of particles at small {Reynolds} numbers},
 journal = {Adv. Chem. Engng}, volume = {6}, pages = {287--438},
 doi = {10.1016/S0065-2377(08)60277-X}
}

@book{HB83,
 author = {Happel, J. and Brenner, H.}, year = {1983},
 title = {Low {Reynolds} Number Hydrodynamics, with Special Applications to Particulate Media},
 publisher = {Martinus Nijhoff},
 doi = {10.1007/978-94-009-8352-6}
}

@article{G93,
 author = {Ganser, G. H.}, year = {1993},
 title = {A rational approach to drag prediction of spherical and nonspherical particles},
 journal = {Powder Technol.}, volume = {77}, pages = {143--152},
 doi = {10.1016/0032-5910(93)80051-B}
}

@article{L08,
 author = {Loth, E.}, year = {2008},
 title = {Drag of non-spherical solid particles of regular and irregular shape},
 journal = {Powder Technol.}, volume = {182}, pages = {342--353},
 doi = {10.1016/j.powtec.2007.06.001}
}

@article{MDA20,
 author = {Mallios, S. A. and Drakaki, E. and Amiridis, V.}, year = {2020},
 title = {Effects of dust particle sphericity and orientation on their gravitational settling in the {Earth}'s atmosphere},
 journal = {J. Aerosol Sci.}, volume = {150}, pages = {105634},
 doi = {10.1016/j.jaerosci.2020.105634}
}

@article{MMC24,
 author = {Mailler, S. and Mallios, S. and Cholakian, A. and Amiridis, V. and Menut, L. and Pennel, R.},
 year = {2024},
 title = {New explicit formulae for the settling speed of prolate spheroids in the atmosphere: theoretical background and implementation in {AerSett} v2.0.2},
 journal = {Geosci. Model Dev.}, volume = {17}, pages = {5641--5655},
 doi = {10.5194/gmd-17-5641-2024}
}

@phdthesis{PulleyThesis96,
 author = {Pulley, J. W.},
 title = {Experimental investigation of wall and inertial effects on a disk sedimenting at low {Reynolds} number},
 school = {Louisiana State University},
 year = {1996},
 doi = {10.31390/gradschool_disstheses.6275}
}
